\documentclass[nofootinbib,superscriptaddress,a4paper,twocolumn,longbibliography,dvipsnames,floatfix]{revtex4-2}

\usepackage{graphicx}
\usepackage{dcolumn}
\usepackage{bm}
\usepackage{amsmath}
\usepackage{amssymb}
\usepackage{booktabs}
\usepackage{pifont}
\usepackage{longtable}
\usepackage{tabularx}
\usepackage{colortbl}
\usepackage{xcolor}

\usepackage{url}
\usepackage{xspace}
\usepackage{placeins}
\usepackage{needspace}
\usepackage[hidelinks]{hyperref}
\hypersetup{
  pdftitle={Shoal: Thousands of docked ligands per second on a single GPU},
  pdfauthor={Akshat Kumar Nigam, Jeffry Setiadi, Süleyman Selim Çınaroğlu, Christoph Gorgulla}
}

\newcommand{\shoal}{Shoal\xspace}

\makeatletter
\newcommand{\shoalfigurestyle}{%
  \def\fnum@figure{\textbf{Fig.~\thefigure\ \textbar}}%
  \def\@caption@fignum@sep{\space}%
}
\makeatother

\newcommand{\CasfTimingTrials}{24}
\newcommand{\AstexTimingTrials}{24}

\begin{document}

\title{Shoal: Thousands of docked ligands per second on a single GPU}

\author{Akshat Kumar Nigam}
\affiliation{Independent Researcher}
\author{Jeffry Setiadi}
\affiliation{Center of Excellence for Data Driven Discovery, Department of Structural Biology,\\
  St.\ Jude Children's Research Hospital, Memphis, Tennessee 38105, USA}
\author{Süleyman Selim Çınaroğlu}
\affiliation{Department of Bioengineering, Faculty of Engineering, Ege University, İzmir, Türkiye\\
  \textnormal{Correspondence to:
  \href{mailto:akshatkumarnigam@gmail.com}{akshatkumarnigam@gmail.com},
  \href{mailto:christoph.gorgulla@stjude.org}{christoph.gorgulla@stjude.org}}}

\author{Christoph Gorgulla}
\affiliation{Center of Excellence for Data Driven Discovery, Department of Structural Biology,\\
  St.\ Jude Children's Research Hospital, Memphis, Tennessee 38105, USA}
\date{\today}

\begin{abstract}
Molecular docking predicts how small molecules bind to proteins and
helps prioritize compounds for experimental testing. Screening larger
chemical libraries can improve hit rates and reveal new chemical
scaffolds. Despite advances in graphics processing unit (GPU)
acceleration, screening billions of compounds remains computationally
expensive. Here we introduce Shoal, an open-source docking engine that
can screen more than 6,000 ligands per second on a single NVIDIA
GeForce RTX~4090. Shoal refines thousands of candidate binding poses in
parallel and uses promising, geometrically distinct poses to guide
successive rounds of search. It uses Vina scoring by default and
supports receptor side-chain flexibility. Shoal's standard search
achieved pose recovery and early enrichment comparable to those of
established docking methods. Across three protein targets and three GPU
models, its high-throughput search achieved 31--52 times the throughput
of Uni-Dock, the fastest competing GPU docking engine we evaluated. In
a separate comparison, Shoal's peak GPU memory use was more than 90\%
lower on all three GPU models. On a single NVIDIA~L4, we estimate that
Shoal reduces the time required to screen one billion prepared
compounds from 256~days to 7.5~days. These advances enable researchers
to explore larger chemical libraries and additional receptor
conformations within fixed computational budgets.
\end{abstract}

\maketitle
\begingroup
\renewcommand{\thefootnote}{}
\footnotetext{Source code at \url{https://github.com/QuantumAI4Bio/Shoal}.}
\endgroup

\section{Introduction}
\label{sec:intro}

Make-on-demand libraries have expanded the scope of
structure-based virtual screening from millions to billions of
compounds~\cite{grygorenko2020real,irwin2020zinc20,lyu2023expansion}.
Molecular docking guides experimental testing by predicting
how compounds bind to proteins.
Larger screens can uncover potent ligands with new chemical
scaffolds~\cite{lyu2019ultralarge} and improve experimental hit
rates. In screens against AmpC $\beta$-lactamase, for example,
the hit rate doubled as the library grew from 99 million to
1.7 billion molecules~\cite{liu2025library}. To screen libraries
of this size, V-SYNTHES narrows the search by docking molecular
building blocks (synthons) before assembling complete
molecules~\cite{sadybekov2022vsynthes}, while VirtualFlow distributes
docking across computing clusters~\cite{gorgulla2020virtualflow}.
Even so, billion-compound screens remain costly in the
cloud~\cite{cecchini2026ai}. The challenge is to reduce the work
per ligand and limit idle time while preserving pose recovery
and enrichment of active compounds~\cite{warren2006critical}.

\looseness=-1 Much of this work goes into refining candidate poses.
AutoDock Vina combines a search over ligand positions, orientations
and conformations with local refinement by the
Broyden--Fletcher--Goldfarb--Shanno (BFGS) method~\cite{trott2010vina,eberhardt2021vina12}.
BFGS estimates local curvature from successive score gradients
and can test several step lengths before accepting an
update~\cite{nocedal2006numerical}. QuickVina uses past evaluations
to decide which poses merit
refinement~\cite{handoko2012quickvina,alhossary2015quickvina2}.
DSDP uses predicted binding sites to restrict the search
volume~\cite{huang2023dsdp}. In population-based methods, candidates
collectively guide sampling. PLANTS uses ant colony optimization to favor
promising configurations~\cite{korb2007plants}, while niching preserves
geometrically distinct candidates to maintain alternative
binding modes~\cite{demagalhaes2014niching}.

\looseness=-1 Graphics processing units (GPUs) accelerate docking by running
many searches concurrently, as in Vina-GPU~\cite{tang2022vinagpu}.
Each search requires memory for coordinates, gradients and
optimizer state. Uni-Dock therefore sizes ligand batches to fit
GPU memory~\cite{yu2023unidock,unidock120source}.
In AutoDock Vina and Uni-Dock, full-matrix BFGS stores an entry
for each pair of pose variables~\cite{trott2010vina,unidock120gpu}.
Adding torsions thus increases matrix storage quadratically,
whereas limited-memory BFGS with a fixed update history requires
only linear storage~\cite{liu1989lbfgs}.
Vina-GPU~2.1 and Vina-CUDA improve local refinement and memory
access~\cite{tang2024vinagpu21,li2025vinacuda}. AutoDock-GPU
distributes refinement of each pose across cooperating
threads~\cite{santosmartins2021autodockgpu}, and RIDGE parallelizes
pose generation and scoring~\cite{raush2025ridge}.
At the library scale, LiGen and muDock use CPU workers to supply
ligand batches~\cite{accordi2024ligen,accordi2026mudock}.
Keeping the GPU busy increasingly depends on preparing and
transferring one batch while the GPU processes another.

\looseness=-1 Here we introduce \shoal, an open-source GPU docking engine with
CUDA and OpenCL backends that separates local refinement from
the choice of where to search next. Within each round, cooperating
GPU threads refine thousands of poses independently on precomputed
receptor grids. An Adam-inspired optimizer stores two running
averages per pose variable and takes one step per gradient
evaluation~\cite{kingma2015adam}. By default, \shoal\ refines the
initial poses (starts) for a fixed number of steps, then uses
promising, geometrically distinct poses to seed subsequent rounds.
Final refinement evaluates contacts with individual receptor atoms.
\shoal\ can jointly optimize the ligand and selected receptor side chains. For rigid receptors, our CUDA pipeline keeps
poses on the GPU across rounds, selects custom kernels by ligand atom
and torsion counts, and uses concurrent streams to overlap small
batches that share receptor grids. A high-throughput mode concentrates
sampling on the best-ranked parents and refines fewer new poses
per round.

With 2,048 starts and 120 steps per round, \shoal\ performed
similarly to Uni-Dock's detailed preset in early enrichment across
101 DUD-E targets and crystal-pose recovery on CASF-2016 and
Astex. On DUD-E,
\shoal's high-throughput mode (512 starts and 60 steps) achieved
a higher mean top-1\% enrichment factor than Uni-Dock's fast
preset (7.79 versus 7.30) at approximately $25\times$ the throughput
on one NVIDIA L4. In separate screens across
three targets and three GPU models, this mode yielded a
31.3--52.3$\times$ speedup over the same preset, the fastest
baseline tested. On a single RTX~4090, median throughput was
6,102~ligands~s$^{-1}$ across six runs of a 100,000-ligand screen.
On one L4, the projected time per billion inputs falls from
256~days with Uni-Dock fast to 7.5~days with \shoal, prompting
a reassessment of when to filter compounds before docking.

\section{The Shoal docking engine}
\label{sec:architecture}
\label{sec:overview}
\label{sec:algorithm}
\label{sec:gpu}
\label{sec:staging-method}

\begin{figure*}[!t]
\centering
\includegraphics[width=0.925\textwidth]{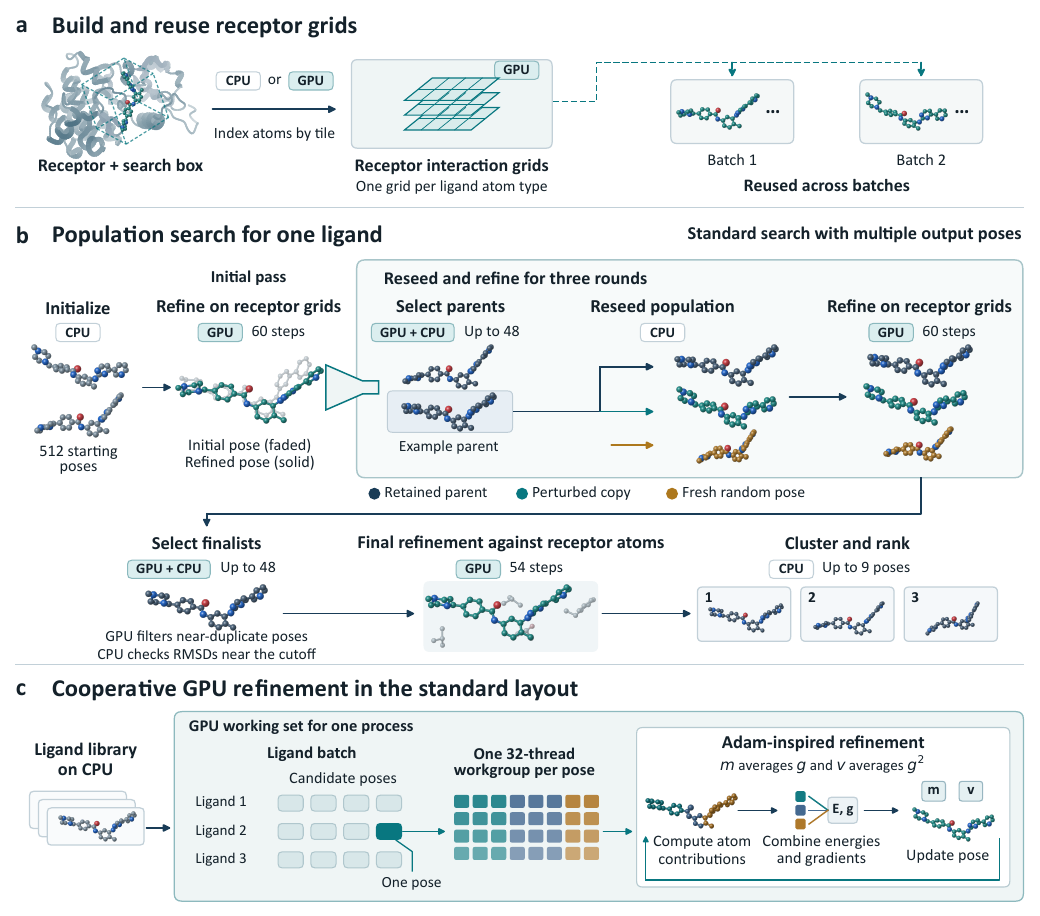}
\shoalfigurestyle
\caption[Architecture of the Shoal GPU docking engine.]{\textbf{Architecture of the \shoal\ GPU docking engine.}
\textbf{a}, Receptor grid precomputation. Before docking begins,
the GPU maps interaction energies between the fixed receptor and
each required ligand atom type onto a three-dimensional grid and
reuses these grids across ligand batches.
\textbf{b}, Multi-round search with diversity-preserving reseeding.
Within each round, candidate poses descend their score gradients
independently on the precomputed grids. At round boundaries,
\shoal\ ranks refined poses and filters near-duplicates by ligand
heavy-atom root-mean-square deviation (RMSD) to select geometrically
distinct, low-scoring parents. These parents are retained for further
refinement alongside perturbed copies that probe nearby geometries
and fresh random poses that explore unsampled regions of the binding
pocket. After the final grid round, geometrically distinct finalists
are refined directly against individual receptor atoms before final
ranking. \textbf{c}, Warp-level parallel pose refinement. Thousands
of poses are refined concurrently on the shared receptor grids.
In the standard execution layout, a cooperative workgroup of 32
threads refines a single pose, holding atomic coordinates and spatial
gradients in on-chip shared memory before combining per-atom gradient
contributions to update ligand translation, orientation and torsion
angles. The Adam-inspired first-order optimizer adjusts the step size
over a fixed number of updates per pass.}
\label{fig:main}
\end{figure*}

The two central design choices in \shoal\ are to reuse precomputed
receptor grids across ligand batches and to alternate independent
local refinement with periodic reseeding
(Fig.~\ref{fig:main}a,b). Before screening begins, the GPU maps
interaction energies between the fixed receptor and each required
ligand atom type onto a three-dimensional grid (Fig.~\ref{fig:main}a).
Within each search round, every candidate pose follows its own score
gradient on these grids without communicating with other poses
(Fig.~\ref{fig:main}b). In classical particle swarm optimization, each
step uses the particle's and swarm's best
positions~\cite{kennedy1995pso}. \shoal\ instead shares information
only between rounds, avoiding the need to synchronize poses at each step.
It ranks refined poses by score and filters
near-duplicates by the root-mean-square deviation (RMSD) of
corresponding ligand heavy atoms, preventing trajectories that
converge on the same binding mode from crowding out alternative
geometries. AutoDock-GPU generates new candidates through genetic
crossover and mutation~\cite{santosmartins2021autodockgpu}.
By contrast, \shoal\ retains geometrically distinct, low-scoring parents, perturbs copies
to probe nearby geometries and adds random poses to explore other
regions of the binding site. After the final grid round, \shoal\
selects distinct finalists and refines them directly against
individual receptor atoms before final ranking (Fig.~\ref{fig:main}b).

Within each round, the GPU refines thousands of poses concurrently on
the shared grids (Fig.~\ref{fig:main}c). In the standard layout, 32
threads cooperate on a single pose, holding atomic coordinates and
spatial gradients in fast on-chip shared memory before combining
atomic contributions to the energy $E$ and its gradient $g$ to update
ligand translation, orientation and torsion angles. The BFGS line
search used in AutoDock Vina and Uni-Dock can test several step
lengths before accepting an
update~\cite{trott2010vina,yu2023unidock,unidock120gpu}, creating
uneven workloads when trajectories run in parallel. \shoal\ instead
uses an Adam-inspired optimizer that adapts the step size while taking
one step per gradient evaluation~\cite{kingma2015adam}, making work
predictable at a fixed step count. Because it stores only two
exponentially weighted averages per variable---one of the gradient
component ($m$) and one of its square ($v$)---optimizer storage grows
linearly with the number of degrees of freedom, compared with
quadratic growth for full-matrix BFGS.

This linear memory scaling is particularly valuable in flexible
docking, where allowing receptor side chains to move can open
otherwise inaccessible binding modes. \shoal\ optimizes selected
side-chain torsions jointly with the ligand on the GPU while keeping
the receptor backbone fixed, adding only two running averages per
mobile torsion. Because the precomputed grids encode only fixed
receptor atoms, they remain valid as side chains move, while contacts
involving mobile side chains are evaluated directly on the GPU. We
tested this flexible-docking framework in Abl1 and CDK2 (Fig.~\ref{fig:flexible-receptor} in Appendix~\ref{sec:flex-results}). All \shoal\ benchmarks use the
default Vina scoring
function~\cite{trott2010vina,eberhardt2021vina12,autodockvina127source},
although \shoal's standard search supports 13 scoring functions in
total, ten of which allow receptor flexibility (Tables~\ref{tab:settings}
and~\ref{tab:scoring-options} in Appendix~\ref{app:operating-guidance}).

The number of starting poses controls the breadth of exploration,
while the number of gradient steps per pass controls the depth of
refinement (Fig.~\ref{fig:refinement-convergence} in Appendix~\ref{app:implementation}).
Neither setting maps directly to Vina's exhaustiveness, but redocking
on CASF-2016 and Astex shows that 128 starts with 60 steps and 2,048
starts with 120 steps achieve pose recovery comparable to
QuickVina~2.1 at exhaustiveness~1 and~10, respectively (Fig.~\ref{fig:qv-guide} in Appendix~\ref{app:redocking-detail}). Alongside standard search, \shoal\ provides
a high-throughput mode designed for large screens. Standard search
samples a parent uniformly at random for each perturbed copy.
High-throughput search concentrates sampling on better-scoring regions
through six-way tournament selection, choosing the highest-ranked
parent from six random draws with replacement. It generates half as
many copies per round and returns only the top-ranked pose. At 512
starts and 60 steps per pass, this reduces perturbed copies from 256
to 128 per round and cuts the maximum number of grid trajectories per
ligand from 1,520 to 1,136 across the initial pass and three reseeding
rounds. For small ligands, specialized CUDA kernels reuse intraligand
gradients across consecutive grid updates and evaluate direct receptor contacts
periodically during final refinement. Only fully evaluated poses can
replace a trajectory's best state (Appendix~\ref{app:implementation}).
Because these shortcuts can change which pose ranks first, we tested
pose recovery and virtual-screening enrichment in both search modes.

To keep the GPU busy, both search modes support CUDA streaming
for rigid-receptor Vina screens that return one pose per ligand.
The CPU groups ligands by atom and torsion counts and assigns
smaller ligands to kernels that require less shared memory.
Independent CUDA streams share receptor grids and overlap
host--device transfers with refinement. Between rounds, CUDA
graphs replay pose ranking, near-duplicate filtering and parent
selection on the GPU. Keeping poses on the device frees the CPU
to prepare the next batch during refinement
(Sec.~\ref{sec:throughput-ablation}).

\clearpage

\section{Shoal achieves comparable accuracy in virtual screening and pose prediction}
\label{sec:dude-screening}
\label{sec:redocking}

\begin{figure}[!t]
\centering
\includegraphics[width=\linewidth]{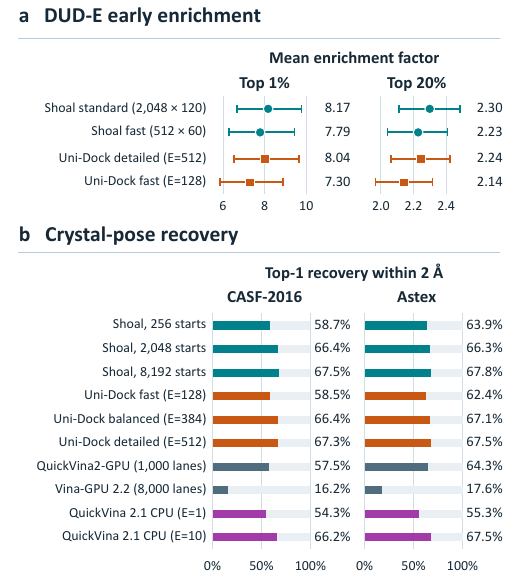}
\shoalfigurestyle
\caption{\textbf{Early enrichment and crystal-pose recovery.}
\textbf{a}, Enrichment at the top 1\% and 20\% of 101 DUD-E
libraries. Points show unweighted means across targets and
whiskers show 95\% confidence intervals from 10,000 bootstrap
resamples of targets. Tables~\ref{tab:dude-fast} and~\ref{tab:dude-metrics}
give paired differences. Appendix~\ref{app:dude-classes}
reports results by target class (Fig.~\ref{fig:dude-classes})
and target (Table~\ref{tab:dude-targets}).
\shoal\ labels give starts $\times$ steps for standard and
high-throughput (fast) CUDA search. $E$ denotes exhaustiveness.
\textbf{b}, Top-1 recovery within 2~\AA\ of the crystal pose
by symmetry-corrected ligand heavy-atom RMSD. Three seeds per
complex gave 852 trials on CASF-2016 (284 complexes) and
255 on Astex (85 complexes). Missing poses count as failures.
\shoal\ used standard OpenCL search with 120 fixed steps per
round. Uni-Dock used 20 steps
(fast) or 40 (balanced and detailed). Vina-GPU~2.2 (8,000
lanes) and QuickVina2-GPU (1,000 lanes) used heuristic depths.}
\label{fig:benchmark-quality}
\end{figure}

A faster screen is useful only if it still ranks active compounds
ahead of decoys. We first tested \shoal\ across 101 DUD-E
targets~\cite{mysinger2012dude} against Uni-Dock, which uses the
same Vina scoring function~\cite{yu2023unidock} and was the
fastest GPU baseline in our comparison (Sec.~\ref{sec:frontier}).
At 2,048 starts and 120 steps, \shoal's standard CUDA search
achieved a mean enrichment factor in the top 1\% (EF$_{1\%}$)
of 8.17, similar to 8.04 for Uni-Dock detailed
(Fig.~\ref{fig:benchmark-quality}a). \shoal\ also showed modest
gains in mean EF$_{20\%}$, ROC-AUC and BEDROC
(Table~\ref{tab:dude-metrics}) while screening $11.7\times$
as many ligands per second on an NVIDIA L4 and $23.1\times$ as
many on an RTX~4090 (Table~\ref{tab:dude-timing}).
We next asked how well each engine retained early enrichment
at the shorter search budgets suited to billion-compound screens.
Mean EF$_{1\%}$ fell for both engines, but the decline was
smaller for \shoal. At 512 starts and 60 steps, \shoal's
high-throughput search outperformed Uni-Dock fast in both
EF$_{1\%}$ (7.79 versus 7.30) and EF$_{20\%}$ (2.23 versus
2.14). On a single L4, \shoal\ screened 685 ligands per second,
$25.1\times$ the rate of Uni-Dock fast (Table~\ref{tab:dude-fast}).

\begin{figure*}[!t]
\centering
\includegraphics[width=\textwidth]{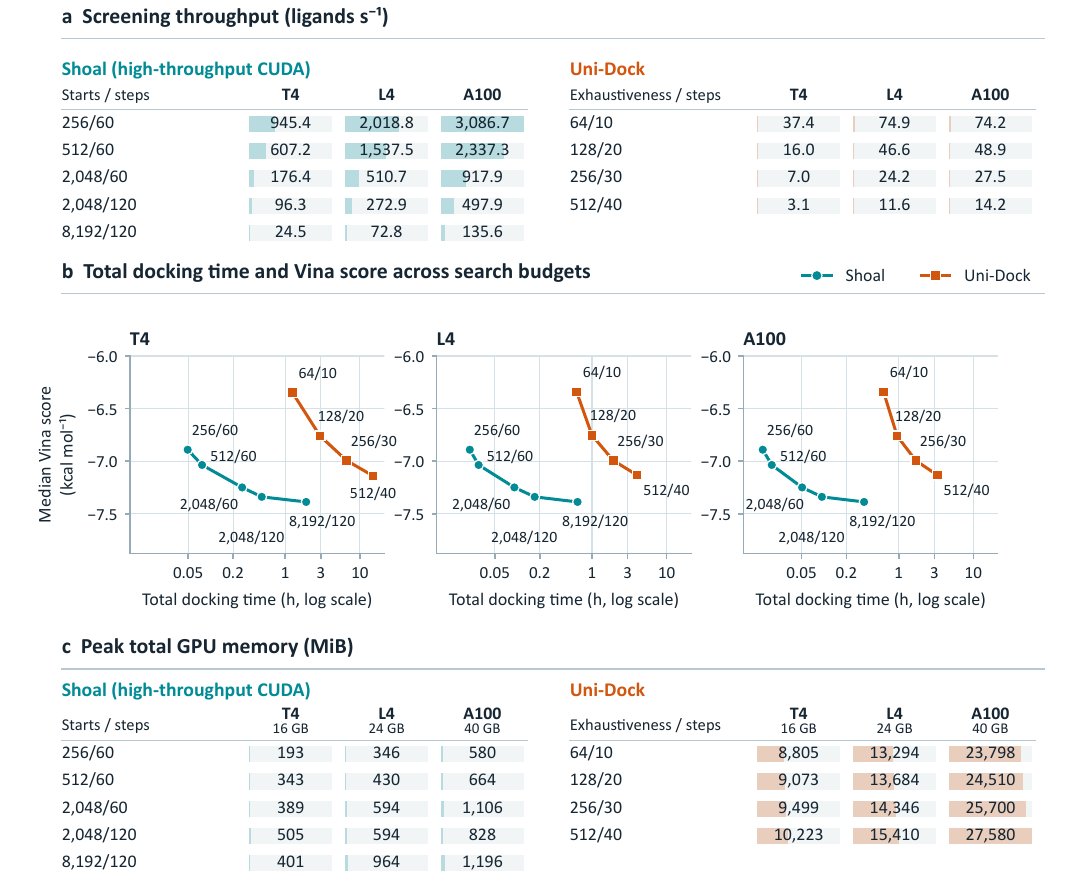}
\shoalfigurestyle
\caption{\textbf{\shoal\ screens faster and achieves lower median Vina scores with less than a tenth of Uni-Dock's peak GPU memory.}
We screened 167,797 prepared ZINC250k ligands against human $\beta$-II tryptase
(PDB 2BM2) using one process per NVIDIA T4 (16~GB), L4 (24~GB) or A100 (40~GB).
Labels show starts/steps for \shoal's high-throughput CUDA search and
exhaustiveness/steps for Uni-Dock~1.2.0.
\textbf{a}, Full-library throughput (usable top poses~s$^{-1}$).
\textbf{b}, Median Vina score (kcal~mol$^{-1}$) versus total docking time
(h, log scale). After rescoring with QuickVina~2.1
(\texttt{--score\_only}), we calculated medians over the 167,756 ligands
with usable poses in all 27 configurations. Lower scores are more favorable.
\textbf{c}, Peak GPU memory use (MiB) and capacity (GB).
We tuned \shoal's batch cap and stream count for each GPU and search budget
(\hyperref[sec:methods-search-budget]{Appendix~\ref*{sec:experiments}}).
Uni-Dock used automatic memory-based batching.
Staging and allocation tests appear in
Appendix~\ref{app:staging} (Fig.~\ref{fig:staged-refinement} and
Table~\ref{tab:staging-screening}) and Appendix~\ref{app:allocation}
(Table~\ref{tab:search-allocation}).}
\label{fig:screening-performance}
\end{figure*}

To determine whether \shoal\ could also recover the experimental
binding geometry, we redocked ligands from
CASF-2016~\cite{su2019casf2016} and the Astex Diverse
Set~\cite{hartshorn2007astex} into their cognate receptors.
We counted a pose as recovered if its symmetry-corrected
heavy-atom RMSD from the crystal pose was at most 2~\AA.
With 2,048 starts and 120 steps, \shoal's top-ranked pose
met this criterion in 66.4\% of CASF-2016 trials and 66.3\%
of Astex trials, comparable to Uni-Dock detailed and
QuickVina~2.1 at exhaustiveness~10
(Fig.~\ref{fig:benchmark-quality}b). Nearly four in five
trials yielded a near-native pose among the top three
predictions (Table~\ref{tab:redocking-detail}(A)). Quadrupling
the starting population to 8,192 raised top-1 recovery only
slightly, to 67.5\% and 67.8\%, respectively. Across five
matched budgets, switching from standard to high-throughput
CUDA search changed top-1 recovery by $-2.0$ to $+1.6$
percentage points, with all 95\% confidence intervals
spanning zero (Table~\ref{tab:redocking-detail}(B)).
On an RTX~4090, both \shoal\ and Uni-Dock detailed took about
0.9~s per ligand including startup and grid construction, whereas
\shoal\ took about 15~ms with grids and kernels already loaded
(Fig.~\ref{fig:redocking-latency} and Appendix~\ref{app:staging}),
illustrating why \shoal's speed advantage emerges in library
screens that spread setup costs across thousands of ligands.

\section{\texorpdfstring{Shoal delivers $31$--$52\times$ the throughput of Uni-Dock fast across three targets and three GPUs}{Shoal delivers 31--52 times the throughput of Uni-Dock fast across three targets and three GPUs}}
\label{sec:gpu-portability}
\label{sec:frontier}

To measure sustained throughput on a common workload, we
screened 167,797 prepared ZINC250k ligands~\cite{gomezbombarelli2018chemicaldesign} against human
$\beta$-II tryptase (PDB 2BM2)~\cite{levell2005tryptase}
on the NVIDIA T4, L4 and A100. With 512 starts and 60 steps,
\shoal's high-throughput CUDA search processed 607 ligands per
second on the T4, 1,538 on the L4 and 2,337 on the A100.
Uni-Dock fast gained speed on the L4 but showed little further
improvement on the A100 (Fig.~\ref{fig:screening-performance}a).
Across these GPUs, \shoal\ achieved $33.0$--$47.8\times$ the
throughput of Uni-Dock fast and a median Vina score
0.28~kcal~mol$^{-1}$ lower after common rescoring.
This advantage held across search budgets. For every Uni-Dock
setting on each GPU, at least one \shoal\ configuration found
poses with a lower median score in less time
(Fig.~\ref{fig:screening-performance}b). At the 2,048 starts and 120 steps used for redocking
(Sec.~\ref{sec:redocking}), \shoal\ still screened $5.9$--$10.2\times$ as many
ligands per second as Uni-Dock fast. Increasing the population
to 8,192 starts nearly quadrupled runtime for a further
improvement of just 0.05~kcal~mol$^{-1}$. Under the batching
policies tested, peak GPU memory use ranged from 0.19 to
1.17~GiB across the 15 \shoal\ screens and from 8.6 to
26.9~GiB for Uni-Dock (Fig.~\ref{fig:screening-performance}c).

\begin{figure}[!t]
\centering
\includegraphics[width=\columnwidth]{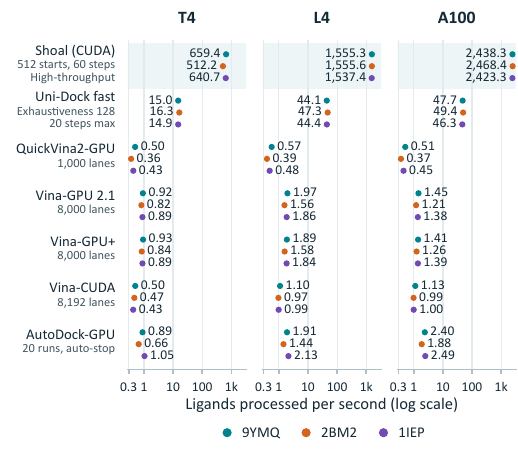}
\shoalfigurestyle
\caption{\textbf{\shoal\ screens faster than six other GPU docking engines across all three targets and GPU models.}
Points show single-GPU throughput (usable top poses~s$^{-1}$, log scale)
for 10,000 prepared ZINC250k ligands docked against KRAS G12V (PDB 9YMQ),
human $\beta$-II tryptase (PDB 2BM2) and mouse c-Abl kinase (PDB 1IEP)
on NVIDIA T4, L4 and A100 GPUs. For \shoal\ (high-throughput CUDA,
512 starts, 60 steps), we calculated throughput from the median time
of two runs after tuning stream counts and batch caps for each target
and GPU (Table~\ref{tab:backend-comparison}(B)). Uni-Dock fast used one
process per GPU (Table~\ref{tab:unidock-concurrency} in
Appendix~\ref{app:unidock-concurrency}). Settings for QuickVina2-GPU,
Vina-GPU~2.1, Vina-GPU+, Vina-CUDA and AutoDock-GPU appear under each
engine name and in \hyperref[sec:methods-gpu-engines]{Appendix~\ref*{sec:experiments}}.
Figure~\ref{fig:frontier-scores} compares the top poses after rescoring
with Vina~1.2.7.}
\label{fig:frontier}
\end{figure}

To test whether the advantage extended to other binding sites
and docking engines, we screened the same 10,000 prepared
ZINC ligands against KRAS G12V (PDB 9YMQ), human $\beta$-II
tryptase (2BM2) and mouse c-Abl kinase (1IEP) on each GPU.
At 512 starts and 60 steps, \shoal\ was the fastest of seven
engines in all nine comparisons (Fig.~\ref{fig:frontier}).
It achieved $31.3$--$52.3\times$ the throughput of Uni-Dock
fast, the fastest baseline, with a geometric mean speedup of
$40.9\times$. It was more than $600\times$ as fast as each of
the other five engines, QuickVina2-GPU, Vina-GPU~2.1,
Vina-GPU+, Vina-CUDA and AutoDock-GPU~\cite{yu2023unidock,quickvina2gpu2022software,tang2024vinagpu21,ding2023vinagpu20,li2025vinacuda,santosmartins2021autodockgpu}.
When we rescored the top poses with Vina~1.2.7, \shoal's
median scores were 0.23--0.31~kcal~mol$^{-1}$ lower than
those of Uni-Dock fast in every comparison and within
about 0.18~kcal~mol$^{-1}$ of Vina-GPU~2.1, which achieved the
lowest medians (Fig.~\ref{fig:frontier-scores} in
Appendix~\ref{sec:experiments}).

\Needspace{5\baselineskip}
To test whether \shoal\ could sustain high throughput over millions
of dockings, we screened 18.4~million stereoisomers against
KRAS G12D (PDB~7RPZ)~\cite{wang2022mrtx1133}. We enumerated these
states from 16.1~million Enamine REAL compounds~\cite{shivanyuk2007real}.
With 512 starts and 60 steps, \shoal\ completed the screen in
1.03~h on one H100 and 0.96~h on one RTX PRO~6000. It processed
4,943 and 5,342 ligand states per second, respectively, or
$89.7\times$ and $94.0\times$ as many per active GPU as Uni-Dock
fast. Uni-Dock fast took 11.47~h on eight RTX PRO~6000
GPUs to complete the same screen (Fig.~\ref{fig:benchmark-h100}
in Appendix~\ref{app:h100-shoal-unidock}).

\begin{table*}[!t]
\centering
\caption{\textbf{Screening 10,000 ligands against 2BM2 on one RTX~4090.}
Each worker had a separate process and receptor grids.
Uni-Dock fast used automatic batching, exhaustiveness 128 and 20 steps.
\shoal\ used 512 starts and 60 steps. Conventional workers processed
one batch at a time. Standard and Fast denote CUDA streams with standard
and high-throughput search, respectively. Figure~\ref{fig:gpu-scheduling}a also
shows the conventional CUDA control at batch cap 64.
We estimated kernel activity every 200~ms for conventional runs and
100~ms for streaming runs. Active and inactive times are separate medians
and may not sum to median wall time. Rates use unrounded wall times
including startup and pose output.}
\label{tab:cuda-feature-ablation}
\small
\setlength{\tabcolsep}{3.2pt}
\renewcommand{\arraystretch}{1.02}
\begin{tabular*}{\linewidth}{@{\extracolsep{\fill}}lcccrrrrr@{}}
\toprule
& & & & \multicolumn{3}{c}{Median time (s)} & \multicolumn{2}{c@{}}{Throughput (ligands~s$^{-1}$)} \\
\cmidrule(lr){5-7}\cmidrule(l){8-9}
Engine or pipeline & Workers & Batch cap & Runs & Active & Inactive & Wall & Median & Range \\
\midrule
Uni-Dock fast & 1 & Auto & 2 & 59.46 & 215.47 & 274.92 & 36.4 & 36.3--36.5 \\
Uni-Dock fast & 2 & Auto & 2 & 104.64 & 88.00 & 192.64 & 52.6 & 46.7--58.4 \\
\addlinespace[3pt]
\shoal\ (OpenCL) & 1 & 1 & 3 & 46.26 & 49.63 & 95.73 & 104.5 & 99.3--105.2 \\
\shoal\ (OpenCL) & 1 & 16 & 3 & 15.24 & 34.89 & 50.05 & 199.8 & 192.7--200.2 \\
\shoal\ (OpenCL) & 4 & 16 & 3 & 26.36 & 9.10 & 35.40 & 282.5 & 278.6--283.8 \\
\addlinespace[3pt]
\shoal\ (CUDA) & 1 & 16 & 3 & 7.52 & 19.84 & 27.37 & 365.4 & 362.8--366.6 \\
\shoal\ (CUDA) & 1 & 64 & 3 & 5.79 & 22.19 & 27.98 & 357.4 & 303.8--362.6 \\
\shoal\ (CUDA) & 4 & 1 & 3 & 61.49 & 6.60 & 67.95 & 147.2 & 140.3--147.2 \\
\shoal\ (CUDA) & 4 & 16 & 3 & 8.53 & 5.21 & 13.74 & 727.6 & 694.9--738.0 \\
\addlinespace[3pt]
Standard, 1 stream & 1 & 64 & 3 & 2.57 & 1.29 & 3.87 & 2,582.2 & 2,560.6--2,590.2 \\
Standard, 8 streams & 1 & 64 & 3 & 2.55 & 1.01 & 3.45 & 2,900.7 & 2,754.3--2,904.2 \\
\addlinespace[3pt]
Fast, 8 streams & 1 & 16 & 6 & 1.65 & 2.96 & 4.70 & 2,130.9 & 1,786.6--3,144.1 \\
Fast, 1 stream & 1 & 64 & 6 & 1.56 & 2.81 & 4.41 & 2,272.1 & 1,955.5--2,948.0 \\
Fast, 8 streams & 1 & 64 & 6 & 1.47 & 1.94 & 3.28 & 3,058.2 & 2,386.8--3,566.3 \\
\bottomrule
\end{tabular*}
\end{table*}

The GPU backend explained only part of \shoal's speedup.
With seven workers on one RTX~4090, switching from OpenCL
to CUDA increased throughput $2.2\times$. Combining the high-throughput search
with larger batches and eight CUDA streams in one process
yielded a further $7.3\times$ gain (Table~\ref{tab:backend-comparison}(A)).
We next examined how the search and GPU scheduling
contributed to this larger gain (Sec.~\ref{sec:throughput-ablation}).

\Needspace{14\baselineskip}
\section{Sources of the screening speedup}
\label{sec:throughput-ablation}
\label{sec:gpu-scheduling}

\shoal\ gains speed by reducing the work per ligand and
overlapping the search with data transfer and file access.
Sharing information only between rounds lets thousands of
poses advance independently while promising poses guide the
next round (Fig.~\ref{fig:main}b,c). In an exploratory
CASF-2016 comparison at similar GPU times, reseeding improved
top-1 recovery by five percentage points over independent
random starts. Selecting parents by score alone gave similar
top-1 recovery. The RMSD filter preserved geometrically
distinct parents, with top-three recovery of 79.6\% versus
78.8\% without the filter (Table~\ref{tab:reseeding}).
To determine where \shoal\ saved time, we screened 10,000
prepared ligands against 2BM2 on one RTX~4090. With 512 starts,
60 steps and a batch cap of 16, one conventional \shoal\ CUDA
worker finished in 27.4~s, compared with 274.9~s for one
Uni-Dock fast process (Table~\ref{tab:cuda-feature-ablation}).
From device-wide activity sampled every 200~ms, we estimated
that intervals without an active GPU kernel accounted for
79\% of the wall-time difference. These intervals can include
CPU work, file access, transfers and synchronization.

\begin{figure*}[!tbp]
\centering
\includegraphics[width=.986\textwidth]{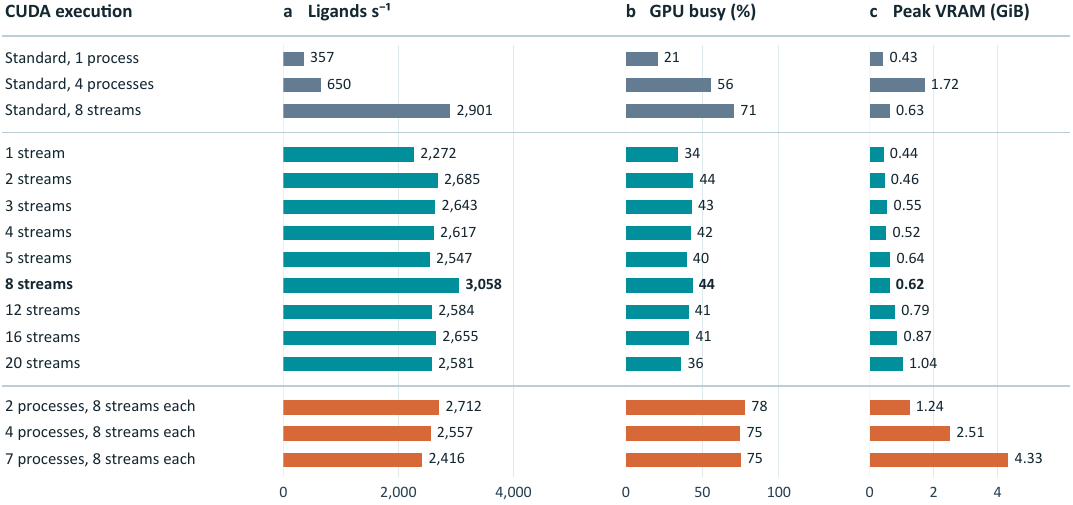}
\shoalfigurestyle
\caption{\textbf{Scheduling batches on a single RTX~4090.}
Each configuration screened 10,000 prepared ligands against 2BM2
with 512 starts, 60 steps and up to 64 ligands per batch.
Gray bars show standard search with one batch at a time per process
(first two rows) or eight streams in one process (third row).
Teal and orange bars show high-throughput search in one or multiple
processes, respectively. Each process received a disjoint set of ligands.
Bars show medians over six runs for each single-process high-throughput
configuration and three runs for each other configuration. \textbf{a}, End-to-end throughput. \textbf{b}, GPU
activity. \textbf{c}, Peak total GPU memory (1~GiB = 1,024~MiB).}
\label{fig:gpu-scheduling}
\end{figure*}

To isolate the cost of the search, we counted evaluations and
timed GPU kernels in separate runs
(\hyperref[sec:grid-work]{Appendix~\ref*{sec:experiments}, grid-search profiling}).
During grid refinement, \shoal\ made more updates per ligand
than Uni-Dock fast but required 56\% fewer score and gradient
evaluations. Uni-Dock's BFGS line search tested an average of
3.5 step lengths per attempted update~\cite{unidock120gpu,unidock120warp},
whereas \shoal's Adam-inspired optimizer takes one step per
gradient evaluation. In a rigid-receptor screen with a fixed evaluation cap,
dense BFGS reduced throughput within \shoal\ by just 1.2\%
relative to the Adam-inspired update
(\hyperref[sec:methods-optimizer-ablation]{Appendix~\ref*{sec:experiments}, optimizer comparison}).
This suggests that in this setting, extra evaluations during
backtracking cost more than the update arithmetic. As flexible
side chains add torsions, the storage requirements diverge.
For $d$ pose variables, the Adam-inspired update stores $2d$
running averages, whereas the size of the dense BFGS matrix
grows quadratically with $d$ (Sec.~\ref{sec:architecture}).
In separate CUDA timings, Uni-Dock used $3.88\times$ as much
GPU time per evaluation, averaged over concurrent searches.
Combined with its higher evaluation count, this accounted for
an 8.73-fold difference in grid-search time (44.08~s for
Uni-Dock versus 5.05~s for \shoal). To identify how \shoal\
reduced that cost, we replayed the same searches with one
change at a time. Computing coordinates on one thread per pose
increased grid time by 55\%, and moving coordinates and
gradients from shared to global memory increased it by 18\%.
In final refinement, processing all finalists in one
kernel launch instead of three cut kernel time by 61\%
(Table~\ref{tab:throughput-ablation}(C,D)).

Faster kernels leave the CPU less time to prepare the next
batch. Raising the batch cap from one ligand to 16 nearly
doubled throughput for a single OpenCL worker. At that cap, going
from one to four conventional CUDA workers cut estimated time
without an active kernel from 19.84 to 5.21~s. Uni-Dock fast
also benefited from a second process (Table~\ref{tab:cuda-feature-ablation}).
Sharing receptor grids among seven OpenCL workers saved
126--134~MiB of peak memory on the RTX~4090 and L4 while
changing throughput by at most 4.3\%
(Table~\ref{tab:process-shared-maps}). A larger batch alone offered little
benefit for a single conventional CUDA worker. It processed
365 ligands per second at a batch cap of 16 and 357 at a cap of
64 (Table~\ref{tab:cuda-feature-ablation}). Overlapping CPU
and GPU work within one process proved more effective. While
the CPU groups ligands by size and prepares inputs, the GPU
ranks poses, filters near-duplicates and updates the population
using CUDA graphs. Packing inputs reduces transfers, and
background threads handle file access. With the batch cap
held at 64, this pipeline raised standard search throughput
from 357 to 2,582 ligands per second on one CUDA stream
(Table~\ref{tab:cuda-feature-ablation}).

The benefit of high-throughput search depended on how many
batches could overlap. On one stream, switching from standard
to high-throughput search reduced throughput to 2,272 ligands
per second. With eight streams, high-throughput search overtook
standard search, processing 3,058 versus 2,901 ligands per
second. Estimated kernel-active time fell by 42\%, from
2.55 to 1.47~s, but inactive time rose from 1.01 to 1.94~s.
As a result, end-to-end throughput rose by only 5.4\%
(Table~\ref{tab:cuda-feature-ablation}). On the larger
ZINC250k screens across the T4, L4 and A100, high-throughput
search processed 54.2--68.7\% more ligands per second than
standard search at the same budget of 512 starts and 60 steps
(\hyperref[sec:methods-search-budget]{Appendix~\ref*{sec:experiments}, full-library screen}).
On the RTX~4090, adding processes kept the GPU busier
but slowed the screen. With eight streams per process,
moving from one process to two, four or seven raised GPU
activity from 44\% to 75--78\% while reducing throughput
from 3,058 to 2,416--2,712 ligands per second
(Fig.~\ref{fig:gpu-scheduling}a,b). With two processes, the
increase in time with an active kernel more than offset the
reduction in idle time. Even when we divided a fixed total
of eight streams among one, two or four processes, the single
process finished first in all five rounds
(\hyperref[sec:methods-scheduling]{Appendix~\ref*{sec:experiments}, batch scheduling}).
GPU activity alone was therefore a poor guide to throughput.
Appendix~\ref{app:operating-guidance} describes how to tune
stream counts and batch sizes using measured screening rates.

We then used one process and eight streams to screen 100,000
additional ZINC250k ligands on the RTX~4090, spreading startup
and grid construction over ten times as many ligands. Across
six runs per build, median throughput reached 4,871 ligands
per second for the Python research build and 6,102 for the
Windows release (\shoal~v1.4.0). The Windows release completed
the screen in a median of 16.39~s, compared with 151.21~s for
four standard CUDA workers (Table~\ref{tab:backend-comparison}(C)).
The Python build committed each batch separately. The Windows
release grouped up to four waiting batches per SQLite transaction
(\hyperref[sec:sqlite-checkpoints]{Appendix~\ref*{app:implementation}, checkpointing}).
At these rates, file access can limit screening speed. In a
separate screen of 249,445 ligands on an RTX PRO~6000 Blackwell,
moving inputs and outputs from shared Lustre storage to local
NVMe raised throughput from 1,535 to 5,970 ligands per second,
including reads and writes. Using RAM in place of NVMe added
only 2\%. The first full NVMe run took 89.79~s, including
47.5~s for docking. Staging inputs, verifying results and
returning them to shared storage took almost as long as docking
(\hyperref[sec:local-storage]{Appendix~\ref*{app:implementation}, local storage}).

\begin{figure*}[!t]
\centering
\includegraphics[width=\textwidth]{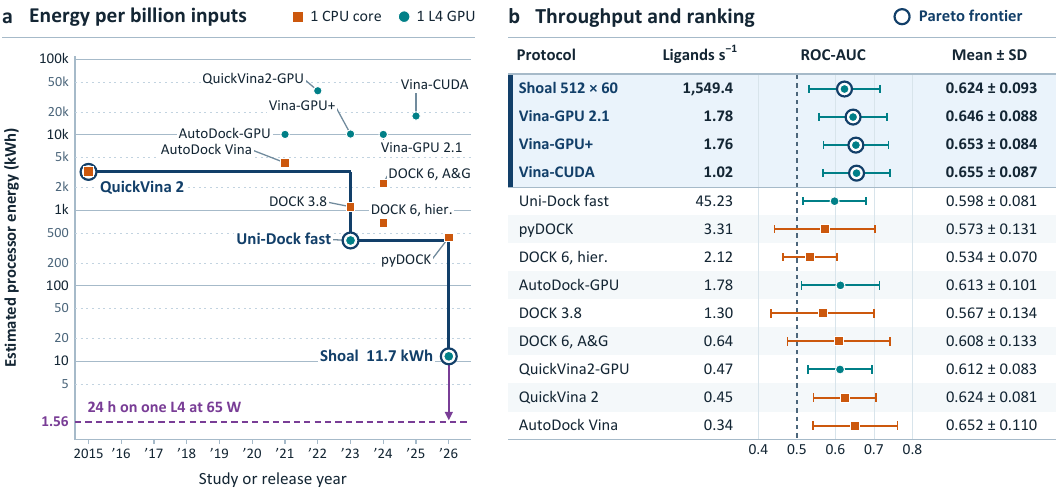}
\shoalfigurestyle
\caption{\textbf{Estimated energy per billion inputs and the trade-off between throughput and ranking accuracy.}
\textbf{a}, Processor energy projected from measured screening times
at reference powers of 5.21~W per CPU core and 65~W per L4 board
(log scale). Squares represent single-core screens of 1,000 ligands
against 2BM2. Circles represent L4 screens of 10,000 ligands
against each of three targets. The step curve follows the lowest
estimate among protocols shown up to each study or release year.
The dashed line marks the energy equivalent of 24~h at 65~W.
Estimates exclude other system components (Appendix~\ref{sec:screening-cost}).
\textbf{b}, Throughput for the same protocols and mean ROC-AUC
($\pm$~one standard deviation) on six DUD-E targets in a
separate ranking test. Unscored compounds tied for last place.
The dashed line marks chance performance (0.5). Rings identify
the throughput--ROC-AUC Pareto frontier.
\shoal\ used 512 starts and 60 steps in high-throughput mode.}
\label{fig:billion}
\end{figure*}

\Needspace{12\baselineskip}
\section{Energy and time to screen a billion compounds}
\label{sec:billion}

Over the past decade, the scale of individual structure-based
screens has increased several hundredfold. Researchers docked
over three million compounds against the $\mu$-opioid receptor
in 2016~\cite{manglik2016structure} and 138~million against
the dopamine D$_4$ receptor in 2019~\cite{lyu2019ultralarge}.
By 2020, the first stage of a VirtualFlow screen had evaluated
1.3~billion compounds with QuickVina~2~\cite{gorgulla2020virtualflow}.
At this scale, saving just 1~ms per ligand frees nearly 12~days
on a single GPU, enough for another 1.5~billion dockings at
\shoal's measured L4 throughput. To compare the energy needed
for such screens, we timed 13 protocols, including QuickVina~2
and DOCK~3.8, the engine behind AWS-DOCK~\cite{tingle2023cloud}.
We converted these timings to a common scale of kilowatt-hours
per billion prepared inputs (Fig.~\ref{fig:billion}a). We used
a reference power of 5.21~W per CPU core based on the processor's
power rating and 65~W per L4 board based on power readings
from 40 separate \shoal\ runs. These estimates cover only the
CPU core or GPU board. Power draw varies with workload
(Appendix~\ref{sec:screening-cost}).

The clearest comparison comes from the three targets in
Fig.~\ref{fig:frontier}. On one L4, \shoal\ returned an individually
optimized pose and a score for all 30,000 ligand--target pairs
at 1,549.4~ligands~s$^{-1}$ with 512 starts and 60 steps.
Sustaining that rate for a billion inputs would take 179~GPU-hours,
compared with 6,141 for Uni-Dock fast. At 65~W, these times translate to
11.7 and 399~kWh of modeled board energy, respectively
(Table~\ref{tab:pricing-history}). At the Google Cloud Spot rate
used in our study, \shoal's projected compute charge was US\$92
including the host. Even at 2,048 starts and 120 steps in a
separate screen against 2BM2, \shoal\ required 83\% fewer L4
GPU-hours than Uni-Dock fast (Table~\ref{tab:screening-cost}).
The fastest GPU need not be the least expensive. In five
repeated screens against 2BM2 at 512 starts and 60 steps, the
RTX PRO~6000 gave the shortest projected runtime (49.3~h per
billion inputs) and the L4 the lowest compute charge (Table~\ref{tab:spot-worker-concurrency}).

To assess whether faster screening compromised ranking
accuracy, we tested all 13 protocols on the same 20 actives
and 80 decoys for each of six
DUD-E targets~\cite{mysinger2012dude}. We measured the area
under the receiver operating characteristic curve (ROC-AUC),
assigning unscored compounds a shared last rank. \shoal\ had
the highest throughput and a mean ROC-AUC of 0.624.
Vina-CUDA achieved the highest mean ROC-AUC at 0.655.
The difference of 0.031 was small relative to the
variation across targets for either engine
(Fig.~\ref{fig:billion}b and Fig.~\ref{fig:pydock} in
Appendix~\ref{sec:pydock}). \shoal\ and Uni-Dock fast each
scored all 600 entries. Compared with an analysis restricted
to scored compounds, ranking unscored compounds last lowered
mean ROC-AUC for DOCK~3.8 and pyDOCK but raised it for
hierarchical DOCK~6 (\mbox{Table~\ref{tab:screen-coverage}}).

As docking becomes faster, the value of filtering a library
depends increasingly on which steps it saves.
\mbox{MolPAL} and Deep
Docking learn from docking scores to prioritize
compounds~\cite{graff2021molpal,gentile2022deepdocking}.
AdaptiveFlow uses active learning to guide
sampling~\cite{cecchini2026ai}, and fingerprint similarity
can guide selection when active ligands are
known~\cite{tan2008integrating}. In combinatorial libraries,
V-SYNTHES and V-SYNTHES2 can also avoid enumerating and
preparing every product by docking molecular building
blocks~\cite{sadybekov2022vsynthes,nazarova2026vsynthes2}.
For a billion compounds already prepared for docking,
skipping 90\% would save an estimated 10.5~kWh on the L4
before accounting for the filter itself. This saving must be
weighed against the risk of excluding novel scaffolds.

Hierarchical screens can score an entire library while
refining poses for only a subset. To make coverage explicit,
we propose the \textbf{billion-in-a-day challenge}
(Fig.~\ref{fig:billion}a). Can a single NVIDIA L4 generate
an individually optimized three-dimensional pose and a score
for each of one billion prepared compounds in 24~hours?
This would require about 11,574~dockings~s$^{-1}$, or
$7.5\times$ the rate we measured. At 65~W, a full day corresponds to
1.56~kWh of GPU energy. With the same search settings,
an engine should also match or exceed \shoal's mean ROC-AUC
of 0.624 on the six DUD-E targets and maintain comparable
pose recovery on CASF-2016 and Astex
(\hyperref[sec:day-challenge]{Appendix~\ref*{sec:screening-cost}}).
\FloatBarrier

\Needspace{9\baselineskip}
\section{Conclusion}
\label{sec:conclusion}

\shoal\ separates the refinement of individual poses from
the decision of where to search next. Within each round,
GPU threads refine thousands of poses independently using
gradients computed on shared receptor grids. Between rounds,
\shoal\ selects low-scoring, geometrically distinct poses to
seed the next population. By reusing the grids across small batches of ligands,
\shoal\ keeps GPU memory use low even as multiple CUDA streams
process batches concurrently. \shoal\ achieved
pose recovery and early enrichment comparable to those of
Uni-Dock's detailed preset. In a separate comparison across
three targets and three GPU models, its high-throughput search
processed 31.3--52.3 times as many ligands per second as
Uni-Dock's fast preset. The three-target L4 timings imply
a 97.1\% reduction in GPU time per billion inputs. At the
same reference power of 65~W, the estimated board energy
falls from 399 to 11.7~kWh (Sec.~\ref{sec:billion}).

Memory use by the Adam-inspired optimizer grows linearly
with the number of search variables, allowing \shoal\ to refine ligand
poses and dozens of receptor side-chain torsions together on
one GPU. In our initial tests on Abl1 and CDK2, \shoal\ found
more favorable Vina scores in less time than QuickVina at high
receptor flexibility (\hyperref[sec:methods-flex]{Appendix~\ref*{sec:experiments}}
and Fig.~\ref{fig:flexible-receptor} in Appendix~\ref{sec:flex-results}).
Yet allowing two more side chains to move in CDK2 improved the
median score while reducing the number of ligands with a
near-native pose among the top ten. Extending these early
tests beyond kinases could help establish which side chains
to treat as flexible and how to distinguish near-native poses
from other geometries with equally favorable scores.

As docking times fall, other steps in the screening workflow
can become the main bottleneck. In our cluster test, staging
inputs, verifying poses and returning results to shared storage
together took almost as long as docking. For new libraries,
ligand preparation and conformer generation could take longer
still. Measuring elapsed time and whole-system energy use at
each step would show how much of the reduction in docking time
translates into energy savings across the complete screen.
The value of searching billions of molecules also depends on
how well scoring functions distinguish plausible poses and
rank active compounds. Faster docking makes it practical to
compare scoring and rescoring strategies at this scale and
to assess the impact of pre-filtering in prospective screens.
By testing equal numbers of top-ranked compounds from full
and filtered screens of the same library, researchers can
determine whether broader screening yields more experimentally
confirmed hits or uncovers active scaffolds that a narrower
screen would have missed.

Making billion-compound docking practical on a single GPU
changes how individual laboratories can use structure-based
virtual screening. On a single H100 or RTX~PRO~6000, \shoal\
screened 18.4~million ligand states against KRAS G12D in
about an hour (Fig.~\ref{fig:benchmark-h100}). From the ZINC
screens in Sec.~\ref{sec:billion}, we project that screening a billion prepared
compounds would take roughly two days on one RTX~PRO~6000
and just over a week on one L4. The L4 projection of
179~GPU-hours corresponds to an estimated 11.7~kWh of board
energy at 65~W (Appendix~\ref{sec:screening-cost}). A laboratory
could also devote the same compute budget to a smaller library and
explore an ensemble of receptor conformations, allow selected
binding-site side chains to move, compare alternative pockets
or repeat a screen as new structures become available.
By bringing these experiments within reach of a laboratory
workstation or shared institutional hardware, open-source
engines such as \shoal\ can make broad exploration of chemical
space a routine part of the search for new bioactive scaffolds.

\section*{Use of generative AI}

The authors used Claude (Anthropic) and Codex (OpenAI) to assist
with software development for \shoal\ and with drafting and
revising the manuscript. The authors reviewed and verified the
final code and manuscript, including the reported results, and
take full responsibility for the work.

\section*{Code availability}

\shoal\ is distributed under the
\href{https://github.com/QuantumAI4Bio/Shoal/blob/main/LICENSE}{GNU General Public License, version~3 (GPLv3)},
with a \href{https://github.com/QuantumAI4Bio/Shoal/blob/main/CUDA-EXCEPTION.txt}{CUDA linking exception}.
The code and usage examples are available at
\url{https://github.com/QuantumAI4Bio/Shoal}.

\FloatBarrier
\clearpage
\bibliography{references}

\clearpage
\appendix
\onecolumngrid
\setlength{\intextsep}{6pt plus 2pt minus 2pt}

\pdfbookmark[0]{Supplementary Information}{supplementary-info}
{\centering\normalfont\large\bfseries Supplementary Information\par}

% Use the REVTeX section numbering, with left-aligned appendix headings.
\makeatletter
\renewcommand{\section}{%
  \@startsection{section}{1}{\z@}%
    {0.8cm \@plus1ex \@minus .2ex}{0.5cm}%
    {\normalfont\small\bfseries\raggedright}%
}
\makeatother

\section{Evaluation methods}
\label{sec:experiments}

\phantomsection
\label{sec:methods-hardware}
\textbf{Hardware and timing.}
Workstation experiments used Windows~11, an NVIDIA GeForce
RTX~4090 and an Intel Core i9-13900K. We measured end-to-end
wall time from the launch of the first docking process to the
exit of the last, including input, grid construction within the
program and pose output. We report session timings separately
for repeated docking calls and kernel timings for work on the
GPU. Cloud projections use the throughput measured on each
VM type. Peak GPU memory is the highest total device memory
use sampled by \texttt{nvidia-smi}. In the Linux ZINC250k sweep,
sampling intervals were 0.5~s for \shoal\ and 0.25~s for
Uni-Dock. Brief peaks can fall between samples. In the 10,000-ligand RTX~4090
comparison (Table~\ref{tab:cuda-feature-ablation}), we sampled GPU
utilization and memory every 200~ms for conventional runs and every
100~ms for streaming runs. In the 100,000-ligand screen, we sampled
every 100~ms for the Python build and every 200~ms for the Windows
executable.

Search mode and execution layout describe different aspects
of a run. A conventional worker processes one batch at a time.
For rigid Vina screens returning one pose per ligand, a single
CUDA process can overlap batches across streams with either
standard or high-throughput search. The Windows executable
in the 100,000-ligand screen and the flexible-receptor tests
used \shoal~v1.4.0. The exploratory optimizer comparisons
used a separate build. Appendix~\ref{app:h100-shoal-unidock}
describes how we compared single- and multi-GPU timings for
the Enamine REAL screen.

\phantomsection
\label{sec:methods-dude}
\textbf{Retrospective enrichment on DUD-E.}
We compared \shoal\ and Uni-Dock detailed on the same active
and decoy libraries for 101 DUD-E targets~\cite{mysinger2012dude}.
We excluded FGFR1 because some of its 3D decoys matched active
structures (Appendix~\ref{app:dude-classes}). We converted ligands
to PDBQT with Open Babel~\cite{oboyle2011openbabel} and assigned
receptor atom types with Uni-Dock's preparation routine, using
Open Babel as a fallback. The original Uni-Dock study used
Hermite for preparation~\cite{yu2023unidock}. We centered the
search box on the heavy-atom centroid of the crystallographic
ligand. Along each axis the box spanned the ligand extent plus
8~\AA, with a minimum length of 18~\AA. Both engines used Vina
scoring, seed 42 and one output pose per ligand. \shoal\ used
standard search with 2,048 starts and 120 fixed steps per
round. Uni-Dock detailed used exhaustiveness 512 and 40 steps.

Each successfully prepared PDBQT record contributed one entry to
its target library. We retained alternative representations and
counted repeated entries across targets separately. For each target,
we ranked ligands by the Vina affinity each engine reported for its
top-ranked pose. In both engines, the affinity calculation divides the
energy by $1+0.05846\,N_{\mathrm{rot}}$, where $N_{\mathrm{rot}}$
is Vina's effective count of ligand rotatable bonds
\cite{trott2010vina,eberhardt2021vina12,unidock120source}.
We placed entries without a pose in a tied last group and averaged
metrics over tied rankings.
Enrichment factor (EF) divides the active fraction in the top
portion of the ranking by the active fraction in the full prepared
library. The area under the receiver operating characteristic
curve (ROC-AUC) summarizes discrimination across score cutoffs.
Boltzmann-enhanced discrimination of receiver operating characteristic
(BEDROC) gives greater weight to the leading ranks. We used
$\alpha=20$~\cite{truchon2007bedroc}. Decoy construction
can affect measured enrichment~\cite{stein2021decoys}, so we interpret
these metrics in the context of the paired DUD-E libraries. Each
target contributed equally to the mean. We calculated 95\%
percentile intervals for the means and paired differences from
10,000 bootstrap resamples of the paired targets.

At each search budget, the engines ran separately on the same
GPU model with matched receptor preparations, boxes, ligand
identifiers, input order and activity labels. In the detailed
comparison, \shoal\ used one process per GPU with a batch cap
of 32 ligands and six CUDA streams on the L4 (80 targets)
or 20 on the RTX~4090 (21 targets). For each GPU cohort,
throughput equals the total number of prepared entries divided
by total wall time. For individual targets, speedup is the
ratio of Uni-Dock to \shoal\ wall time.

\textbf{Stream selection and high-throughput screening on DUD-E.}
We tested 1--20 CUDA streams on \texttt{ampc} for the detailed
RTX~4090 screen and on \texttt{sahh} for each L4 budget.
For each GPU and budget, we timed each layout twice in
opposite orders. Among layouts that reproduced the one-stream
poses and scores in both trials, we selected the one with the
shortest median wall time.
The two pilot targets were screened again with the full cohort.

For the high-throughput comparison, both engines screened all
101 libraries twice on the L4 with Vina scoring, seed 42 and
one output pose per ligand. The prepared archives had identical
checksums for 59 targets. For the other 42, we prepared the two
libraries independently from the same source files.
Appendix~\ref{app:dude-classes} reports a sensitivity analysis
restricted to the 59 matching archives. \shoal\ used 512 starts,
60 fixed steps, four CUDA streams and a batch cap of 32 in one
process. Ligands handled by the Python parser used the same
high-throughput search and the standard Python output formatter.
Both \shoal\ budgets used warp reduction, three reseeding
rounds, up to 48 finalists and 54 final refinement steps.
Uni-Dock~1.2.0 ran in one process with automatic batching and
the fast preset (exhaustiveness 128, 20 steps). We calculated
throughput from the sum of the per-target median wall times.
The first run provided the enrichment estimates, using the
ranking and bootstrap procedures described above.

\begin{table}[!htbp]
\centering
\caption{\textbf{Enrichment and throughput at the faster search budget.}
Both engines screened 101 DUD-E libraries on one L4 in a single process.
\shoal\ used four CUDA streams. EF is the mean enrichment factor across
targets. Each row gives throughput for the full run and the number of
usable top-ranked poses (coverage).}
\label{tab:dude-fast}
\small
\begin{tabular*}{.96\linewidth}{@{\extracolsep{\fill}}rllrrrr@{}}
\toprule
Run & Engine & Search budget & Batch cap & Mean EF at 1\% & Ligands~s$^{-1}$ & Coverage \\
\midrule
1 & \shoal & 512 starts, 60 steps & 32 & 7.79 & 687.6 & 1,452,923 \\
1 & Uni-Dock fast & E=128, 20 steps & Auto & 7.30 & 27.4 & 1,452,062 \\
\addlinespace[2pt]
2 & \shoal & 512 starts, 60 steps & 32 & 7.79 & 682.5 & 1,452,923 \\
2 & Uni-Dock fast & E=128, 20 steps & Auto & 7.43 & 27.3 & 1,452,109 \\
\bottomrule
\end{tabular*}
\par\smallskip
\begin{minipage}{.96\linewidth}
\footnotesize\raggedright
Run~1 provided the paired enrichment estimates. Mean differences
(\shoal\ minus Uni-Dock fast) were $+0.49$ for EF$_{1\%}$
(95\% CI, $+0.07$ to $+0.94$) and $+0.09$ for EF$_{20\%}$
(95\% CI, $+0.02$ to $+0.15$). Using the median time per
target across both runs gave 685.0~ligands~s$^{-1}$ for \shoal\
and 27.3~ligands~s$^{-1}$ for Uni-Dock fast.
\end{minipage}
\end{table}

\FloatBarrier
\phantomsection
\label{sec:methods-redocking}
\textbf{Redocking.}
We docked each crystallographic ligand into its own rigid receptor in
the CASF-2016 core set~\cite{su2019casf2016} and the PoseBusters
distribution~\cite{buttenschoen2024posebusters} of the Astex Diverse
Set~\cite{hartshorn2007astex}. The datasets share four PDB entries.
For each complex, all engines received the same prepared receptor,
ligand, and box centered on the deposited ligand. Side lengths equal
the ligand extent plus 8~\AA, with a minimum of 18~\AA. We requested
up to nine poses at each of three seeds (42, 101, and 7).
The main CASF-2016 analysis uses 284 of 285 complexes because the
prepared ligand of 3AG9 exceeded \shoal's input bounds. The main Astex
analysis includes all 85 complexes. Every engine rejected the prepared
receptor's vanadium atom type for 1YV3, and its three trials count as
failures in that analysis.

For redocking, \shoal\ used OpenCL with 256, 2,048
and 8,192 starts and 120 fixed refinement steps per round. Each
ligand, seed and budget used a fresh process with one worker. Uni-Dock 1.2.0 used Vina scoring with
its fast, balanced, and detailed presets (exhaustiveness and step
pairs of $(128,20)$, $(384,40)$, and $(512,40)$, respectively)
\cite{unidock120source}. Each \shoal\ start initializes a pose, and each
Uni-Dock search lane explores a sequence of poses. We used
QuickVina2-GPU from its standalone OpenCL repository
\cite{quickvina2gpu2022software} and the Vina-GPU~2.2 executable
from the Vina-GPU~2.0 Windows bundle~\cite{ding2023vinagpu20}.
Vina-GPU~2.2 used 8,000 lanes, the setting recommended by the
executable. QuickVina2-GPU used its own default of 1,000 lanes.
Both used their heuristic search depths. QuickVina~2.1 ran on the
CPU at exhaustiveness 1 and 10, with one thread per process and up to
four independent processes for the recovery runs
\cite{alhossary2015quickvina2}.

For the comparison in Fig.~\ref{fig:qv-guide},
we extended the standard search to 128, 192, 256, 512, 1,024
and 2,048 starts with 60 steps. We also ran the high-throughput
search at the five settings shown in the figure using the
same seeds as QuickVina. The standard search and QuickVina
returned up to nine poses per trial, and the high-throughput
search returned one. We compared the first pose across all
settings.

We measured heavy-atom RMSD with RDKit's
\texttt{CalcRMS}~\cite{rdkitsoftware} in the receptor coordinate
frame, allowing chemically equivalent atom assignments from the
deposited ligand graph. Reference coordinates
came from MOL2 files for CASF-2016 and SDF files for Astex.
A top-1 success occurs when the first pose meets the RMSD cutoff.
Top-3 recovery credits a match among the first three poses.
The primary cutoff was 2~\AA. We also report top-1 recovery
within 1~\AA. Trials without a usable pose counted as failures.

For the timing comparison, 114 CASF-2016 and 82 Astex complexes
had measurements at seed 42 for every GPU configuration. From
these we sampled \CasfTimingTrials\ CASF-2016 and
\AstexTimingTrials\ Astex complexes.
Each GPU engine ran alone on the RTX~4090. We timed QuickVina
on one CPU thread for the same complex--seed pairs, running one
job at a time. To estimate confidence intervals for paired differences
in pose recovery, we resampled protein groups for CASF-2016 and
complexes for Astex, keeping trials from all seeds together for
each complex. We used 20,000 bootstrap resamples, except in the
staged Astex analysis, for which we used 10,000.

\phantomsection
\label{sec:methods-search-budget}
\textbf{Full-library search-budget sweep.}
We prepared the ZINC250k library with RDKit and
Meeko~\cite{rdkitsoftware,santosmartins2025meeko}. The protocol
retained uncharged, single-component ligands with supported elements,
at most 128 atoms including hydrogens, up to 32 torsions, and no ring
larger than seven atoms. Preparation also required successful
conformer generation, optimization, and PDBQT export. These criteria
retained 67.3\% of the source records. Both engines docked the same
prepared ligands against rigid 2BM2 in a cube with 25~\AA\ sides centered
at $(40.415, 110.986, 82.673)$~\AA.

Both engines screened the same ligand groups on Linux Spot VMs,
with one process per group on a single GPU. The \shoal\ instances
provided eight vCPUs on the T4 and L4 and twelve on the A100.
The Uni-Dock containers had eight vCPUs each. For each configuration
we divided the number of usable top-ranked poses by the summed
wall times of the completed screens. VM provisioning, data transfer
to the VM, tuning, warm-up, retries and rescoring were separate
from these screens.

We used the high-throughput CUDA search with warp reduction,
fixed refinement and checkpointing at all five budgets. We tested
256, 512 and 2,048 starts at 60 steps, followed by 2,048 and 8,192
starts at 120 steps. To select a batch cap and stream count, we timed
each candidate layout twice, reversing the order on the second pass.
Both passes used the same evenly spaced sample of 512 ligands for the
60-step searches and nested subsets of 256 and 128 ligands for the two
120-step searches, respectively. In increasing order of search budget,
we compared 12, 12, 6, 4 and 3 layouts per GPU. We chose the lowest median time among
layouts with matching poses and scores across both passes. In budget
order, the selected batch caps and stream counts (cap/streams) were
T4 (32/2, 64/3, 32/2, 32/3, 16/1), L4 (64/4, 64/3, 32/3, 32/3, 16/3) and A100 (64/3, 64/3, 64/4, 32/3, 16/3).

In a separate control, we ran the standard search at 512
starts and 60 steps on the same library. We tuned the layout independently
on each GPU, selecting 32/2, 64/4 and 64/3 on the T4, L4 and A100,
respectively. The high-throughput search processed
54.2--68.7\% more ligands per second and lowered the median Vina score
by 0.06~kcal~mol$^{-1}$.

To isolate the effect of the CUDA search policy on pose
recovery, we compared standard and high-throughput searches at all
five budgets on the RTX~4090 (Table~\ref{tab:redocking-detail}(B)).
We used fixed refinement and requested one pose per ligand at
each of three paired seeds (42, 43 and 44). We used the same
complexes and failure criteria as in Fig.~\ref{fig:benchmark-quality}b.
We resampled complexes 20,000 times with all three seeds kept
together. The CASF-2016 trials at 512 starts and 60 steps also
contribute to the ten-seed analysis below.

Uni-Dock~1.2.0~\cite{unidock120source} selected batch sizes
automatically based on available memory under its default policy.
The exhaustiveness/steps pairs were $(64,10)$, $(128,20)$,
$(256,30)$, and $(512,40)$. Both engines used Vina scoring and seed 42 and requested one pose per
ligand. For this sweep, we evaluated top poses with QuickVina~2.1 in
\texttt{--score\_only} mode. Identical poses for the same ligand and
receptor were scored once. Excluding 41 ligands without a usable pose in at
least one condition left 167,756 ligands for the medians and paired
comparisons. At 60 steps, halving the starting population from
512 to 256 raised throughput by 31--56\% and worsened the median
score by 0.14~kcal~mol$^{-1}$. Moving from 512 starts and 60
steps to 2,048 starts and 120 steps improved the median score
by 0.30~kcal~mol$^{-1}$. At this budget, \shoal\ delivered
$23.6$--$35.1\times$ the throughput of Uni-Dock detailed.
Increasing the population to 8,192 starts took $3.7$--$3.9\times$
as long and improved scores for 59.3\% of the matched ligands.

\phantomsection
\label{sec:methods-scheduling}
\textbf{Scheduling batches on one GPU.}
We screened 10,000 randomly selected ZINC250k ligands against
2BM2 with fixed refinement, 512 starts, 60 steps, warp reduction
and one reported pose. We first tested 1--20 streams with one
CUDA process and a batch cap of 64, then ran the five fastest
settings twice more. We chose the layout with the highest
median throughput and evaluated it in independent trials. For
the single-process high-throughput sweep, we tested 1, 2, 3,
4, 5, 8, 12, 16 and 20 streams in two blocks of three runs.
We also tested standard search with one or four conventional
processes and with one streaming process. In the multi-process
high-throughput runs in Fig.~\ref{fig:gpu-scheduling}, each
process used eight streams, its own receptor maps and a
disjoint subset of ligands. GPU activity was measured across the whole device as in
Table~\ref{tab:cuda-feature-ablation}.
With eight streams per process, increasing the process count
from one to two raised the median estimated time with an active
kernel from 1.47 to 2.84~s and reduced the corresponding
inactive time from 1.94 to 0.80~s. These device-wide samples
do not distinguish the causes of the increase in active time.

To separate the effects of process count and stream count,
we compared one process with eight streams, two processes
with four or eight streams each and four processes with two
or eight streams each. We varied the run order across five blocks so that
each configuration appeared once in every position.
All used the same ligands, search settings and batch cap.
We report median throughput and GPU activity across blocks.
With eight streams in total, one, two and
four processes screened 4,139, 3,798 and 3,664 ligands per second,
respectively. GPU activity rose from 61\% for one process to
about 72\% for the other two layouts. With eight streams per
process, two and four processes screened 3,632 and 3,517 ligands
per second, respectively.

For the larger screen, we sampled 100,000 prepared ZINC250k
ligands without replacement (seed 20261227) after removing the
identifiers of both 10,000-ligand development sets. All runs
used 512 starts, 60 steps, seed 42 and a batch cap of 64. We
ran three trials with four conventional CUDA workers. For the
high-throughput search, one process used the eight streams
selected on the smaller library, a prepared ligand index and
checkpointed output. For the Python build we added three trials to the
initial three to characterize variability. We tested the
Windows executable (\shoal~v1.4.0) six times after a warm-up
pass. Each trial read the prepared inputs, built the
2BM2 grids and wrote a score table and one pose file per ligand.
The filesystem and kernel caches were warm. Both implementations
returned the same poses and scores. We calculated median times
and rates separately and estimated the time with an active GPU
kernel from the utilization readings described above.

To compare pose recovery across the two CUDA search modes,
we redocked
the 284 prepared CASF-2016 ligands with seeds 42--51. Both
searches used 512 starts, 60 steps and one reported pose. We
used the same symmetry-corrected RMSD criterion as in the main
redocking experiment. The percentile interval for the
difference in top-1 recovery uses 20,000 bootstrap resamples
of complexes, keeping all ten paired seeds together.

We compared shared and private OpenCL receptor grids on
the RTX~4090 under Windows and the L4 under Linux
(Table~\ref{tab:process-shared-maps}). Seven workers screened
10,000 ligands with a batch cap of 16 at two budgets (512 starts
and 60 steps, or 2,048 starts and 120 steps). With shared maps,
each worker imported a read-only view of grids built by the
parent process. With private maps, each worker built its own
copy. We tested both layouts twice per budget and GPU, reversing
the order on the second pass. We sampled utilization and memory
every 200~ms on the RTX~4090 and every second on the L4.

\phantomsection
\label{sec:methods-ablation}
\textbf{Batching and search ablations.}
The ablation and the separate scheduling experiment used
the same receptor (PDB 2BM2), search box and 10,000 ligands.
The ablation covered six combinations of backend, worker
count and batch cap for conventional workers. After a
160-ligand warm-up per backend, we varied the order of the
six configurations over three blocks. We used the same batching code
even when we limited each batch to one ligand.
Table~\ref{tab:cuda-feature-ablation} also includes the
single-worker CUDA control at a batch cap of 64 from
Fig.~\ref{fig:gpu-scheduling}a and the streaming runs with
standard and high-throughput search. Each \shoal\ search
used fixed refinement with 512 starts, 60 grid steps, three
reseeding rounds, up to 48 finalists and 54 final updates.
High-throughput runs used checkpointing and wrote individual
pose files. Four-worker configurations divided the library
into the same disjoint subsets.
Each worker used private receptor maps. Setting the refinement
mode explicitly enabled the CUDA backend to group ligands
across batches. Uni-Dock~1.2.0 for Windows screened the same
library after a 160-ligand warm-up. Uni-Dock fast used exhaustiveness 128 and 20 search steps.
We ran two trials with one process and two trials with a
pair of concurrent processes limited to 11,000~MiB each.
Throughput for both engines counts all processed inputs.

For Table~\ref{tab:cuda-feature-ablation}, we used the same
device-wide activity measure for both engines. We polled
\texttt{nvidia-smi} every 100~ms for the streaming trials and every 200~ms for the conventional trials,
from the start of each run. Each reading estimates the fraction
of a recent sampling interval during which at least one kernel
executed~\cite{nvidia_smi_gpu_utilization}. We placed the boundary
between successive readings halfway between their timestamps
and extended the first and last intervals to the start and end
of the run. We weighted each reading by the duration of its
interval and summed the contributions to estimate the time with
an active kernel. Subtracting this estimate from wall time gave
time without an active kernel, which can include data transfers,
host computation, synchronization and file operations. We recorded peak device memory as the highest sampled
value in each run. For each trial, we divided active time
by wall time to obtain the active fraction. We took the median
of each quantity separately, so the two estimates
need not sum to the reported median wall time. To identify
sustained pauses, we measured the span from the first to the
last consecutive zero reading in each interval of at least
one second between nonzero readings. The two single-process
Uni-Dock runs had eight batches each and contained 169 and
174~s of such pauses. To estimate the share of the wall-time difference
associated with gaps in GPU activity, we divided the difference
in median inactive times by the difference in median wall times
for one Uni-Dock process and one \shoal\ CUDA worker at batch
cap 16. For the four-worker CUDA configuration with the same
batch cap, median peak memory use was 1.52~GiB.

In single-process runs, Uni-Dock spent a median of
130.5~s processing batches, including 67.1~s on the search and
associated memory operations. A further 144.4~s elapsed outside the batch timers,
including input parsing, grouping and cleanup. Device-wide
sampling provided a common measure of GPU activity across
the two engines. With two Uni-Dock processes, one of
the two runs yielded 9,998 usable poses and the other yielded
10,000. All other configurations in Table~\ref{tab:cuda-feature-ablation} yielded 10,000
usable poses in every run.

\phantomsection
\label{sec:grid-work}
\textbf{Work per ligand in the grid search.}
For kernel profiling, we used conventional single-process CUDA execution in
Table~\ref{tab:cuda-feature-ablation} with seed 42 and one output
pose per ligand. \shoal\ used a batch cap of 16 ligands. We counted one evaluation
whenever a pose was scored on the receptor grids and atomic
gradients were calculated, including intraligand interactions.
The count excludes grid construction, pose selection outside
the search kernels and final refinement against receptor atoms.
We summed CUDA event durations around Uni-Dock's Monte Carlo
kernels and \shoal's grid-refinement kernels. We report the median
of three independently timed \shoal\ runs and the single matched
Uni-Dock timing run. Dividing each
sum by the corresponding count gives the amortized GPU time
per evaluation across concurrent searches. It includes each
kernel's other operations, such as proposing moves, updating
poses and testing acceptance. Individual evaluations overlap
on the GPU, so this ratio does not measure the latency of a
single evaluation.

We instrumented Uni-Dock~1.2.0 to count the first evaluation
of each BFGS search and all subsequent line-search trials,
including rejected steps~\cite{unidock120gpu,unidock120warp}.
Each of the $128\times20$ proposals per ligand triggered a
local search. Accepted poses that improved on the best energy
so far triggered a further 1,005 refinements per ligand on
average. Each ligand thus required 3,565 initial evaluations
on average. The 58,630 attempted BFGS updates added 205,052
line-search evaluations. To exclude the overhead of counting evaluations, we
timed the Uni-Dock kernels without these counters. For these diagnostic runs we set
\texttt{OMP\_NUM\_THREADS=1} to preserve input order.
We measured the wall times in
Table~\ref{tab:cuda-feature-ablation} in separate runs without
instrumentation.

For \shoal, we counted the poses passed to each launch,
excluding padded threads. The initial 512 poses were followed
by three rounds of up to 48 parents, 256 perturbed copies and
32 new random poses per ligand. Each pose received 60 updates
and one evaluation at its final coordinates. The last evaluation
omitted projection of atomic gradients onto pose variables.
All rounds retained 48 parents. Each ligand therefore required
$[512+3(48+256+32)]\times61=92{,}720$ grid evaluations.
Across three runs, grid-search time ranged from 5.04 to 5.06~s. Final refinement of 48 poses per ligand took a further 2.39~s (range 2.39--2.40~s). Uni-Dock performed
final refinement on the CPU~\cite{unidock120post}.

For the 10,000 ligands, \shoal\ and Uni-Dock fast spent
5.05 and 44.08~s in grid-search kernels, respectively. \shoal\
made 91,200 updates per ligand, and Uni-Dock attempted 58,630.
Uni-Dock tested an average of 3.50 step lengths per attempted
update, bringing the mean to 208,617 evaluations per ligand.
The 8.73-fold ratio of grid-search times reflects the number of evaluations (2.25 times as many in Uni-Dock) and the amortized GPU time per evaluation (21.13 versus 5.45~ns, a factor of 3.88).

\textbf{Independent GPU trace.}
We also traced each complete single-process screen with
NVIDIA Nsight Systems 2025.6.3, using the unmodified Uni-Dock
executable. We summed CUDA kernel durations by function and
counted bytes transferred from device to host. For \shoal's
batched refinement kernel we used the launch dimensions to
separate the grid search from final refinement. Grid search took 14.60~s in \shoal\ and 44.72~s in Uni-Dock. Of the 21.90~s of \shoal\ kernel time, 4.42~s went to the initial grid search, 10.17~s to the three subsequent searches, 7.01~s to final refinement and 0.29~s to selection and map generation. Uni-Dock kernels
accounted for 50.24~s. These sums describe the traced processes.
Table~\ref{tab:cuda-feature-ablation} reports device-wide activity
sampled in separate runs. Uni-Dock adapted batch sizes to the available
device memory. Batch boundaries changed slightly under tracing,
so we used the matched event and counter runs for the
per-evaluation comparison.
Uni-Dock constructs tables of interaction energies and
derivatives for ligand atom pairs and copies them back to
the CPU~\cite{unidock120pairs,unidock120gpu}. \shoal\
evaluates intraligand contacts directly at the current
distances. Table construction in Uni-Dock took 5.52~s.
Device-to-host transfers totaled 83.04~GB for Uni-Dock
and 0.36~GB for conventional \shoal. Of the Uni-Dock total,
82.29~GB matched the size of the triangular pair tables (one
transfer per ligand, 24,616~bytes per pair). These transfers occupied the device for 3.27~s in total,
a small fraction of the time between batches.

To compare conventional and streamed execution, we also
traced the standard search in one process with a batch cap of 16. Conventional execution transferred 803~MB to the GPU and 361~MB back to the host in a screen with 18,233 kernel launches. With one CUDA stream the corresponding values were 37~MB, 27~MB and 6,986 launches. With eight streams they were 44~MB, 27~MB and 6,986 launches. We measured end-to-end throughput in separate, uninstrumented runs.

\textbf{Matched tests of GPU execution.}
Uni-Dock constructs coordinates on one thread during a score
evaluation~\cite{unidock120warp}. In \shoal, the 32 threads
divide the atoms among themselves and store coordinates and
atomic gradients in shared memory on the GPU. To test these
two design choices within \shoal, we replayed all 2,500
grid-refinement launches on identical input buffers. We
assigned coordinate construction to a single thread, moved
both temporary arrays to global device memory, or made both
changes together. Each launch included all four variants in
random order in each of three repeats, after a warm-up for
each compiled kernel. We checked the pose variables and scores across
variants on the first repeat of each launch.
Serial coordinate calculations increased grid-search time by 55\%, global memory increased it by 18\% and the combination increased it by 70\% (Table~\ref{tab:throughput-ablation}(C)).
These comparisons isolate choices within \shoal. They cannot
assign a precise share of the difference between engines to
either choice.

For final refinement we kept the same selected poses,
ligand order, kernel shape and 54 updates. In each of 625 batches
we compared one launch for all 768 poses with three launches
of 256 poses. After warming up each kernel shape, we randomized
the order of the two schedules within each of three repeats per
batch. The outcome was the total GPU time spent in final
refinement kernels. The median total
fell from 6.21 to 2.40~s when the GPU processed the entire batch in
one launch (Table~\ref{tab:throughput-ablation}(D)).

In a separate OpenCL scheduling experiment
(Table~\ref{tab:throughput-ablation}(A,B)), we
used the same ligands and receptor as in the single-GPU sweep.
The search used OpenCL with 512 starts, 60 steps of fixed
grid refinement, three reseeding rounds, 48 finalists, and 54
steps of final refinement. Warp reduction was enabled and we
requested one output pose per ligand. We compared one worker at
batch caps 1, 16 and 32 and four workers at caps 16 and 32,
assigning disjoint input subsets to the workers. Each configuration
ran once without profiling and once with profiling in reverse order.
The profiled pass recorded OpenCL event counts and durations
alongside wall time. The portion of
the within-batch wall time outside recorded events includes host
work, synchronization, and unrecorded device operations.

\begin{table}[!htbp]
\centering
\caption{\textbf{How batching and GPU execution affect \shoal's throughput.} Panels A and B show the OpenCL scheduling experiment.
Panels C and D examine grid search and final refinement on CUDA. See Table~\ref{tab:cuda-feature-ablation} for end-to-end performance. (A) Wall times for 10,000 ligands on an RTX~4090.
GPU utilization and peak memory are from the unprofiled pass.
Search launches count grid-refinement kernel launches in the
profiled pass. Batch cap is the maximum number of ligands per
worker batch. (B) Breakdown of profiled time per ligand for one
worker. Other events include ranking, clustering, grid preparation,
and recorded copies. (C) Grid-search time across
2,500 launches with the same pose inputs. (D) Final-refinement
time across 625 batches of 16 ligands each. Both tests varied
only the indicated kernel settings. Values in C and D are medians
and bracketed ranges over three replays. Relative times use
the first row in each panel as the reference.}
\label{tab:throughput-ablation}
\small
\textbf{A. Screening wall time and GPU use}\par\smallskip
\begin{tabular}{rrrrrrr}
\toprule
Workers & Batch cap & Wall time (s) & Profiled wall time (s) &
GPU utilization (\%) & Peak memory (MiB) & Search launches \\
\midrule
1 & 1 & 110.8 & 99.6 & 42 & 362 & 40,000 \\
1 & 16 & 129.8 & 51.8 & 24 & 368 & 2,500 \\
1 & 32 & 77.1 & 53.3 & 23 & 372 & 2,500 \\
4 & 16 & 39.1 & 35.7 & 75 & 1,472 & 2,500 \\
4 & 32 & 40.3 & 38.4 & 76 & 1,486 & 2,500 \\
\bottomrule
\end{tabular}
\par\medskip
\textbf{B. Profiled time per ligand with one worker (ms)}\par\smallskip
\begin{tabular}{lrr}
\toprule
Phase & Batch cap 1 & Batch cap 16 \\
\midrule
Launch, setup and inputs before the first batch & 1.60 & 1.60 \\
Grid-search kernels & 1.88 & 0.57 \\
Final refinement kernels & 2.52 & 0.75 \\
Other recorded OpenCL events & 0.26 & 0.20 \\
Inside batches, outside recorded OpenCL events & 3.62 & 2.04 \\
Between batches and after the last batch & 0.08 & 0.03 \\
Total & 9.96 & 5.18 \\
\bottomrule
\end{tabular}

\par\medskip
\textbf{C. CUDA grid search with identical pose inputs}\par\smallskip
\begin{tabular}{llrr}
\toprule
Coordinate calculation & Positions and gradients & Grid time (s) & Relative time \\
\midrule
32 threads per pose & Shared memory & 5.038 [5.030--5.044] & 1.00$\times$ \\
One thread per pose & Shared memory & 7.823 [7.804--7.832] & 1.55$\times$ \\
32 threads per pose & Global memory & 5.925 [5.916--5.929] & 1.18$\times$ \\
One thread per pose & Global memory & 8.554 [8.540--8.560] & 1.70$\times$ \\
\bottomrule
\end{tabular}
\par\medskip
\textbf{D. CUDA final refinement of 768 poses per batch}\par\smallskip
\begin{tabular}{rrrr}
\toprule
Launches per batch & Poses per launch & Kernel time (s) & Relative time \\
\midrule
1 & 768 & 2.401 [2.399--2.403] & 1.00$\times$ \\
3 & 256 & 6.215 [6.213--6.215] & 2.59$\times$ \\
\bottomrule
\end{tabular}
\end{table}

\FloatBarrier
\phantomsection
\label{sec:methods-optimizer-ablation}
\textbf{Effect of the refinement algorithm on screening throughput.}
To isolate the effect of the optimizer, we compared
three variants of a common CUDA research build at a fixed
evaluation cap. We tested \shoal's Adam-inspired update, dense
BFGS and ADADELTA. All three used the same CUDA scorer, pose transforms,
receptor grids, reseeding, and ranking, with two pose workgroups
per CUDA block and warp reduction enabled. We used 512 starts,
three reseeding rounds, and 48 finalists. Each grid-refinement
pass allowed 60 trials after the initial energy and gradient
evaluation, and final atom refinement allowed 54 trials.
For each pose, the dense BFGS implementation stored one triangle
of the symmetric inverse Hessian approximation in shared memory.
The 32 threads assigned to the pose shared the matrix operations. The inverse Hessian started as
the identity and was scaled on the first accepted curvature
update. Following Uni-Dock's GPU line search, we started with a step length of one and halved it between
successive trials, allowing up to ten trials to satisfy the
Armijo decrease test with coefficient $10^{-4}$~\cite{unidock120gpu}.
Backtracking evaluations counted toward the same evaluation cap
as the first-order trials. BFGS stopped when the line search
could not find an admissible step or when the gradient norm fell
below $10^{-5}$. It also stopped if the computed direction was
non-finite or did not point downhill. We skipped inverse-Hessian updates without
positive curvature. Both grid and atom refinement retained the
lowest-energy pose evaluated under the respective search objective.

In the ADADELTA arm, we replaced only the update rule inside the shared
grid and atom refinement kernel~\cite{zeiler2012adadelta}. For each
variable, we tracked exponentially weighted averages of squared
gradients and squared update directions, both with decay 0.95
and zero initial values. The update direction was the negative
gradient scaled by the ratio of the root-mean-square update and
gradient, adding $\epsilon$ inside both square roots. We then
applied the same step schedule and coordinate weights as in the
Adam-inspired arm, multiplied by an ADADELTA-specific factor.
On a fixed, randomly selected pilot of 16 CASF-2016 and 12 Astex
complexes with two seeds, we tested $\epsilon$ values of $10^{-6}$,
$10^{-4}$, and $10^{-2}$ with factors of 1, 4, 16, and 64.
We selected the configuration by top-1 recovery within 2~\AA,
breaking ties by top-3 recovery and then by median Vina score.
We used $\epsilon=10^{-4}$ and a factor of 16 on the
remaining complexes, which had no role in selecting the
ADADELTA settings.

We timed redocking on 268 CASF-2016 and 72 Astex complexes
with three seeds per complex. We paired the Adam-inspired and
dense BFGS trials and used the same complexes and seeds in the
ADADELTA experiment. The Adam-inspired reference runs gave
the same pose RMSDs at each rank in both experiments. We
calculated paired 95\% intervals by resampling complexes 20,000
times. Summing GPU kernel times for grid and atom refinement
gave median times per redocking trial of 5.95~ms for the Adam-inspired update, 6.59~ms for dense BFGS and 5.96~ms for ADADELTA.

For screening, all three optimizers used the 10,000 ligands
in Table~\ref{tab:cuda-feature-ablation} in the same order,
with one conventional CUDA worker and a batch cap of 16.
We first compared the Adam-inspired and dense BFGS updates
in memory at three paired seeds (42, 101 and 7). We timed each docking call
after loading the inputs, kernels and grids. Timing ended when
pose construction was complete. Throughput was 752 ligands per
second with the Adam-inspired update and 742 with dense BFGS. For the end-to-end comparison we warmed each
optimizer on 160 ligands, then timed three trials per optimizer
in balanced blocks at seed 42. Median throughput was 349.3
ligands per second with the Adam-inspired update (range
321.3--355.7), 345.0 with dense BFGS (340.5--352.9) and
344.8 with ADADELTA (342.8--355.6).

\phantomsection
\label{sec:methods-staging}
\textbf{Staging and search allocation.}
We compared fixed and staged refinement at six budgets on the
284 prepared CASF-2016 and 84 dockable Astex complexes with three
paired seeds. To test automatic staging in screening, we used three
DUD-E libraries containing prepared known binders and 3,000
property-matched decoys per receptor. We held starts (2,048), steps
(120), batch cap (32), input order, and seed fixed and ran each configuration twice.

In the redocking trials, we tested whether late improvements
in score helped identify poses for further refinement. We selected
three-quarters of the poses to retain by score and reserved the
rest for exploration. Among the better-scoring half of the remaining
poses, we chose those whose scores improved most during the final
third of the first pass. We filled up to half the exploratory
places this way, considering only poses that improved, and sampled
the rest evenly across the remaining ranks. We kept the total
number of retained poses and the search budget fixed. This comparison used
five budgets, the same dockable cohorts and seeds, and paired
intervals from 20,000 bootstrap resamples as in the main redocking
analysis.

We compared score-only and progress-aware ligand shortlists on
the same three screening subsets. Both policies ran a shallow search
on all ligands and advanced 15\% to a deeper search. Appendix~\ref{app:allocation} gives the search budgets and shortlist rule.

\phantomsection
\label{sec:methods-flex}
\textbf{Flexible-receptor docking.}
The two human Abl1 receptor preparations share a
269-residue sequence and differ by 1.57~\AA\ C$\alpha$ RMSD after
superposition. We refer to each by the closest deposited model
in the 6XR7 NMR ensemble. The preparations matched models 12
and 1 within 0.27 and 0.29~\AA\ RMSD over 263 C$\alpha$
positions, respectively~\cite{xie2020ablstates}. The model 12
search box measured $24\times28\times18$~\AA\ with center
$(13.889,-5.281,-11.313)$~\AA. The model 1 search box measured
$22\times18\times28$~\AA\ with center $(25.271,3.486,0.934)$~\AA.
Each center is given in the corresponding prepared coordinate
frame. Each preparation used a distinct search region and a
nested series of movable-residue sets. After C$\alpha$
superposition, the box centers were 18.9~\AA\ apart, and the maximal
movable-residue sets were disjoint. Within each scenario, both
engines used the same box at every flexibility level. Both
scenarios used an identical prepared test ligand with ten
\texttt{BRANCH} records. Its isomeric SMILES is
\mbox{\nolinkurl{OC[C@@H]1CCCN1c1ncc(c(n1)NCc1ccc(c(c1)Cl)OC)C(=O)NCc1ncccn1}}.
At each flexibility level, the rigid and flexible input files
together preserved the receptor atoms and initial coordinates.
For 1IEP, we used Meeko~0.8.0~\cite{santosmartins2025meeko} to
prepare nested sets of up to 20 side chains from the imatinib-bound
receptor~\cite{nagar2002abl}. Residues other than alanine, glycine, and proline
were ordered by the closest distance from a distal side-chain heavy
atom (excluding C$\beta$) to a crystal ligand heavy atom. Both
methods used one fixed search box per system, including all selected
residues for 1IEP. We counted flexible receptor torsions as PDBQT
\texttt{BRANCH} records in the flexible-residue file.

The Abl1 comparison used 0, 5,
8, and 11 residues for NMR model 12 (0, 13, 22, and 32 torsions),
0, 5, 8, 11, and 13 for NMR model 1 (0, 17, 25, 35, and 40 torsions),
and 0, 13, and 20 for imatinib redocking (0, 29, and 46 torsions).
Figure~\ref{fig:flexible-receptor} compares QuickVina at
exhaustiveness 8, 20, and 30 with three \shoal\ configurations at
these counts. The two 8,192-start searches used 240 steps of fixed
or staged refinement, three reseeding rounds, up to 48 finalists
and 54 final refinement steps. The 32,768-start staged setting
used 480 steps, six reseeding rounds, 128 finalists, and 256
final refinement steps. To choose this setting, we compared four
configurations at the two highest levels of flexibility in each
system. We allowed 8 or 11 residues to move in NMR model~12,
11 or 13 in model~1 and 13 or 20 in 1IEP. We rescored the poses
with the same Vina implementation and used the paired scores to
select the staged search with 32,768 starts. We used seeds 42 and
101 for the pilot and seeds 7, 29 and 47 for the held-out comparison.
A subsequent budget test
used 65,536 starts, 512 steps, eight rounds, 256 finalists,
and 256 final refinement steps with staged refinement. The full
grid used seeds 7, 29, 42, 47, and 101. The comparison of the
two deepest settings paired scores at each residue count and
seed.

We ran \shoal~v1.4.0 on one RTX~4090 using CUDA with
warp reduction. A fixed 2,048-start, 120-step Abl1 control
used three rounds, 48 finalists and 54 final refinement
steps. Across all settings, including rigid controls, we ran
300 Abl1 and 832 CDK2 dockings with \shoal. At each level of
flexibility, both engines used the same receptor preparation,
ligands, movable residues and seeds.

To compare scores across engines, we evaluated each engine's
top-ranked pose with QuickVina~2.1 in \texttt{--score\_only} mode.
We inserted the predicted ligand and side-chain coordinates into
the prepared PDBQT files to preserve atom types, torsion trees and
the ligand torsion count. For 1IEP, we assessed pose recovery
independently using a symmetry-corrected ligand heavy-atom RMSD
cutoff of 2~\AA\ in the receptor frame.

For the nine held-out Abl1 comparisons at maximum flexibility,
the median paired difference in Vina score (8,192 fixed minus
32,768 staged) was $0.40$~kcal~mol$^{-1}$. For each of the
60 pairs at the two largest budgets, we divided the runtime
of the 65,536-start search by that of the 32,768-start search.
The median ratio was 2.5.

For CDK2, we used the apo structure 4EK3~\cite{pdb4ek3}
and reconstructed the 52 holo ligands from the complexes listed in
the AutoDockFR study~\cite{ravindranath2015autodockfr}. After matching receptor
residues by sequence, we used the matched backbone atoms to
superimpose the holo structures onto the apo receptor. Both
engines used the same prepared, randomized input ligand for
each case, the published 26.6~\AA\ cubic search box, and the
published sets of 0, 4, 10, and 12 movable residues, which add
0, 10, 22, and 27 receptor torsions. The CDK2 experiments used
the three \shoal\ configurations shown in the Abl1 panels plus
a fixed-refinement search with 2,048 starts and 120 steps,
three reseeding rounds, up to 48 finalists and 54 final refinement steps.
QuickVina~2.1 ran on one CPU thread at exhaustiveness 8, 20, and 30.
Both engines used seed 42 and retained up to ten poses.
We rescored the top pose as for Abl1 and measured
symmetry-corrected ligand heavy-atom RMSD in the apo receptor
frame. We assessed recovery within 2~\AA\ at rank one and
among the ten highest-ranked poses.

For both kinases, we measured time per ligand before common
rescoring. \shoal\ timings span each call in a reusable CUDA
session from input preparation through ranking, including
grid construction as needed. QuickVina timings span a
single-threaded process from launch through pose output.
Independent jobs could run concurrently. With twelve movable
CDK2 residues, median times were 0.97~s for \shoal\ at 8,192
starts with fixed refinement, 6.85~s at 32,768 starts with
staged refinement and 92.88~s for QuickVina at exhaustiveness~30.

\phantomsection
\label{sec:methods-gpu-engines}
\textbf{GPU-engine throughput and common scoring.}
The three-target comparison used the same 10,000 ligands for all
engines and devices. We drew the sample uniformly from prepared
ZINC250k entries with atom types supported by Vina and AD4, using
sampling seed 20261129. All engines used the same box for each target
and one GPU per docking process. We analyzed only the top-ranked pose
for each ligand with a prediction. The T4, L4, and A100 instances provided 8, 8,
and 12 vCPUs, respectively. The 9YMQ receptor retained GDP and
magnesium. For \shoal, we used the high-throughput CUDA search
with 512 starts, 60 steps per grid pass, fixed refinement and
warp reduction. Each of three reseeding rounds introduced 128
mutations and 32 random poses alongside up to 48 retained parents.
Final refinement used 54 steps. We requested one pose per ligand.
For each target and GPU, we warmed the kernel cache on 256
ligands. We then tested 1--20 streams in one CUDA process at
batch caps of 16, 32 and 64 on the first 2,048 ligands. We
repeated the three fastest of these 60 layouts twice, reversing
their order between repetitions, and selected the shortest
median time over the three trials. Eligible layouts reproduced the poses and unrounded
scores of the one-stream reference with a batch cap of 32.
The selected layouts used two to six CUDA streams. We ran
each 10,000-ligand screen twice in succession on the same VM
with checkpointing, individual pose files and a final score
table. After confirming agreement of poses and scores, we
divided 10,000 by the median wall time.

Each of the six other engines ran separately. Uni-Dock~1.2.0 used its fast
settings (exhaustiveness~128, maximum 20 steps). QuickVina2-GPU
used 1,000 lanes. Vina-GPU~2.1 and the native Linux
Vina-GPU+ build used 8,000 lanes. Vina-CUDA~1.1 used 8,192 lanes with
device-appropriate box builds. The four lane-based engines used their
default heuristic search depths. AutoDock-GPU~1.6 used 20 runs
with heuristic evaluation limits and automatic stopping.
\shoal\ and the other Vina-family engines used search seed 42.
AutoDock-GPU used its default seed initialization. For engines that processed the library in separate
subsets, we summed the docking times across all subsets.
We divided the number of usable top poses by total docking
time. Map generation in a separate program and common
rescoring were independent of the docking processes.
We sampled device utilization and memory every 0.5~s
during the timed \shoal\ runs. The Uni-Dock process-count pilot is described in
Appendix~\ref{app:unidock-concurrency}. Across targets and GPUs,
the five baselines other than Uni-Dock processed 0.36--2.49
ligands per second. \shoal\ was over $600\times$ faster than
each of these engines in every matched comparison.

For the backend comparison on a Windows RTX~4090
(driver 621.47), we screened 10,000 prepared ZINC ligands against
2BM2. We varied the order of the runs across three blocks, each
of which included both OpenCL and CUDA. Both backends used
seven workers with private grids, a batch cap of 16, Vina scoring,
512 starts, 60 steps, fixed refinement, warp reduction and seed 42.
Each backend processed 160 warm-up ligands
(Table~\ref{tab:backend-comparison}(A)). The third row combines
high-throughput search and checkpointed output with eight CUDA
streams in one process and up to 64 ligands per batch. Only
the first two rows isolate the effect of changing backends.

\begin{figure}[!htbp]
\centering
\includegraphics[width=.98\textwidth]{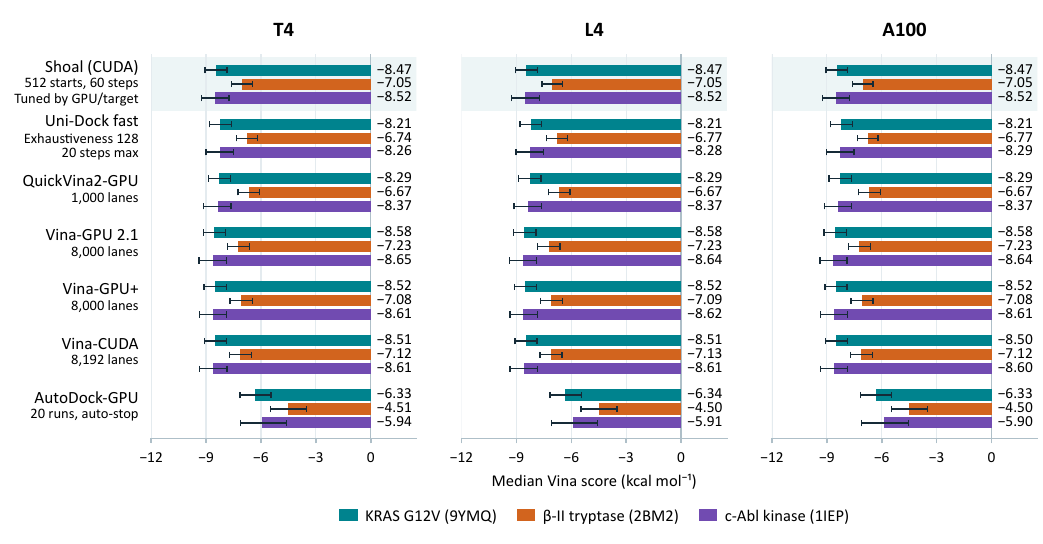}
\shoalfigurestyle
\caption{\textbf{Common Vina scores across the GPU-engine benchmark.}
Bars show median Vina~1.2.7 scores of the top poses from
Fig.~\ref{fig:frontier}. Whiskers span the 25th to 75th
percentiles. The common sets contained 9,678, 9,402 and 8,069 ligands
for 9YMQ, 2BM2 and 1IEP, respectively. Lower scores are more
favorable. AutoDock-GPU ranked poses using AD4 before common
rescoring.}
\label{fig:frontier-scores}
\end{figure}

\Needspace{.55\textheight}
\noindent\textbf{Common Vina rescoring.}
For each \shoal\ run pair we used the top poses from the
first run after verifying agreement between repeats. We matched
atom serial numbers and types and transferred the coordinates
to the original ligand torsion tree. We scored each in-box pose
on the CPU with Vina~1.2.7 without local refinement. For each target, we calculated the median and interquartile range over the same ligands for all seven engines, requiring a finite score in each of the 21 engine and GPU combinations (Fig.~\ref{fig:frontier-scores}).

\begin{table}[!htbp]
\centering
\caption{\textbf{Screening throughput by backend and GPU.}
All configurations used 512 starts and 60 steps.
(A) Three runs per configuration on 10,000 ligands against
2BM2 on the RTX~4090. The conventional OpenCL and CUDA runs
used seven workers with a batch cap of 16. High-throughput
search used one process, eight streams and a cap of 64.
(B) For the high-throughput search in Fig.~\ref{fig:frontier},
layout gives the number of streams (S) in one CUDA process and
the batch cap. Each run screened all 10,000 ligands.
(C) A separate sample of 100,000 ligands against 2BM2. We timed
four conventional CUDA workers and one process with eight streams
at a batch cap of 64. We ran three standard trials and two separate series of six
high-throughput trials, one with the Python research build and one
with the Windows executable (v1.4.0).
GPU-active time is estimated from sampled utilization. Rates use
unrounded times.}
\label{tab:backend-comparison}
\small
\begin{tabular*}{.92\linewidth}{@{\extracolsep{\fill}}lrrrrr@{}}
\toprule
\multicolumn{6}{@{}l}{\textbf{A. Throughput on the RTX 4090 against 2BM2 (ligands~s$^{-1}$)}} \\
\addlinespace[2pt]
Backend & Run 1 & Run 2 & Run 3 & Median & Min--max \\
\midrule
OpenCL & 245.9 & 247.1 & 245.5 & 245.9 & 245.5--247.1 \\
CUDA & 535.6 & 540.2 & 542.3 & 540.2 & 535.6--542.3 \\
CUDA high throughput & 2,929.0 & 4,011.3 & 3,917.5 & 3,917.5 & 2,929.0--4,011.3 \\
\bottomrule
\end{tabular*}

\medskip
\begin{tabular*}{.92\linewidth}{@{\extracolsep{\fill}}lllrrrr@{}}
\toprule
\multicolumn{7}{@{}l}{\textbf{B. CUDA screening times and throughput by target}} \\
\addlinespace[2pt]
GPU & Target & Layout / cap & Run 1 (s) & Run 2 (s) & Median (s) & Ligands~s$^{-1}$ \\
\midrule
T4 & 9YMQ & 4S / 64 & 15.22 & 15.11 & 15.16 & 659.4 \\
 & 2BM2 & 2S / 32 & 19.37 & 19.68 & 19.52 & 512.2 \\
 & 1IEP & 2S / 64 & 15.61 & 15.61 & 15.61 & 640.7 \\
\addlinespace[2pt]
L4 & 9YMQ & 5S / 64 & 6.43 & 6.43 & 6.43 & 1,555.3 \\
 & 2BM2 & 4S / 64 & 6.43 & 6.43 & 6.43 & 1,555.6 \\
 & 1IEP & 6S / 32 & 6.53 & 6.48 & 6.50 & 1,537.4 \\
\addlinespace[2pt]
A100 & 9YMQ & 5S / 64 & 4.08 & 4.13 & 4.10 & 2,438.3 \\
 & 2BM2 & 6S / 64 & 4.03 & 4.08 & 4.05 & 2,468.4 \\
 & 1IEP & 4S / 64 & 4.13 & 4.13 & 4.13 & 2,423.3 \\
\bottomrule
\end{tabular*}
\medskip
\begin{tabular*}{.98\linewidth}{@{\extracolsep{\fill}}lrrrrrrr@{}}
\toprule
\multicolumn{8}{@{}l}{\textbf{C. Screening 100,000 ligands on the RTX 4090}} \\
\addlinespace[2pt]
Measure & Run 1 & Run 2 & Run 3 & Run 4 & Run 5 & Run 6 & Median \\
\midrule
Four workers (s) & 151.210 & 150.523 & 151.743 & --- & --- & --- & 151.210 \\
Four workers (ligands~s$^{-1}$) & 661.3 & 664.4 & 659.0 & --- & --- & --- & 661.3 \\
Python, 8 streams (s) & 41.163 & 21.134 & 19.958 & 30.187 & 19.129 & 19.076 & 20.546 \\
Python, 8 streams (ligands~s$^{-1}$) & 2,429.4 & 4,731.6 & 5,010.5 & 3,312.6 & 5,227.8 & 5,242.2 & 4,871.1 \\
Windows, 8 streams (s) & 16.308 & 16.259 & 17.212 & 16.469 & 16.282 & 17.500 & 16.388 \\
Windows, 8 streams (ligands~s$^{-1}$) & 6,132.0 & 6,150.4 & 5,809.9 & 6,072.0 & 6,141.8 & 5,714.4 & 6,102.0 \\
Python, GPU active (s) & 13.4 & 14.7 & 15.3 & 14.8 & 15.2 & 15.4 & 15.0 \\
Windows, GPU active (s) & 11.5 & 11.7 & 11.8 & 11.7 & 11.7 & 11.9 & 11.7 \\
\bottomrule
\end{tabular*}
\end{table}

\FloatBarrier

\section{Docking methods and GPU implementation}
\label{app:implementation}

The receptor and ligand PDBQT files provide atomic coordinates
and scoring atom types. The ligand torsion tree specifies the
rotatable bonds and the atoms that move with each bond. In both
rigid- and flexible-receptor docking, the ligand can contain up to
128 atoms, including hydrogens present in the file, and 32 torsions.
For each spatial tile around the search box, \shoal\ lists the
receptor atoms within interaction range. The CPU builds these
lists in conventional execution. In streamed CUDA screens, the GPU
builds the lists and packs receptor coordinates and interaction
flags for final refinement. The GPU constructs one receptor grid
per required ligand atom type at a default spacing of 0.375~\AA.
With Vina scoring, each grid combines two Gaussian terms, steric
repulsion, hydrophobic contacts and hydrogen
bonding~\cite{trott2010vina,eberhardt2021vina12}.

For each ligand, the CPU samples $S$ initial poses (2,048 by
default) with positions in the box, random orientations and random
torsion angles. For a fixed search configuration and seed, each
ligand's random draws are independent of its position in the batch.
A pose has $6+N_{\mathrm{tor}}$ degrees of freedom, comprising
three for translation, three for orientation and one for each of
the $N_{\mathrm{tor}}$ torsions. A unit quaternion represents the
orientation. The GPU obtains each atom's interaction energy and
spatial gradient by trilinear interpolation of the receptor grid.
To soften steric clashes in randomly initialized poses, \shoal\
follows AutoDock Vina~\cite{autodockvina127source} in replacing
each positive grid energy $e$ by $10e/(10+e)$ and multiplying
its gradient by $[10/(10+e)]^2$. This transformation leaves
nonpositive energies and their gradients unchanged. The search
objective includes a quadratic penalty for atoms beyond the grid
boundaries and intraligand interactions. A double-sided list of intraligand pairs
lets each atom accumulate its gradient independently, with the
energy of each pair counted once. For a coordinate $j$ with
projected gradient $g_{j,t}$, the optimizer uses
\begin{align}
 m_{j,t} &= 0.85m_{j,t-1}+0.15g_{j,t}, \\
 v_{j,t} &= 0.98v_{j,t-1}+0.02g_{j,t}^{2}, \\
 \Delta q_{j,t} &= -\eta\,\sigma(t)\,w_j
 \frac{m_{j,t}}{\sqrt{v_{j,t}}+10^{-5}},
\end{align}
where $w_j=1$ for translation and $0.52$ for rotation and
torsions. The scale $\sigma(t)=0.035+0.965(1-t/T)^2$ decays
over a pass of $T$ steps. The quaternion update composes the
current orientation with a small rotation.

Here $m$ and $v$ are running averages of the gradient and its
square for each pose variable. At the
combined limit of 96 torsions, the 102 variables require 204
moment values per pose. A symmetric inverse Hessian of the same
dimension has $102\times103/2=5{,}253$ distinct entries. In fixed
refinement, each trajectory receives 60 updates per grid pass by
default and retains the lowest-scoring state among fully evaluated
steps. The standard search uses an initial step scale $\eta$ of
0.38 for the first population, 0.28 for the first reseeded
population and 0.22 for later rounds. The direct-contact pass
uses 0.13.

The initial grid pass precedes three rounds of reseeding and
refinement by default. The GPU ranks candidates by score, breaking
ties by index, and selects up to 48 parents in rank order. Each
parent must differ from every previously selected parent by at
least 1.6~\AA\ in root-mean-square deviation (RMSD) over
corresponding ligand heavy atoms. The CPU checks distances near
the cutoff to limit the effect of roundoff. Each round refines the
retained parents, perturbed copies and fresh random poses.
A per-ligand PCG64 random number generator supplies the draws
for initialization and reseeding. Standard search samples parents
uniformly with replacement for $\lfloor S/2\rfloor$ copies and
adds $\max(1,\lfloor S/16\rfloor)$ fresh poses per round.
The Gaussian translation and rotation perturbation scales
alternate between $(1.8\,\text{\AA},0.65\,\mathrm{rad})$ in
odd-numbered rounds and $(0.9\,\text{\AA},0.36\,\mathrm{rad})$
in even-numbered rounds.

For each of $S/4$ perturbed copies in high-throughput search,
\shoal\ draws six parents with replacement and perturbs the
highest-ranked of the six. Each round also adds $S/16$ fresh
random poses. At 512 starts and 60 steps, this reduces the number
of perturbed copies per round from 256 to 128. With up to 48
parents and 32 fresh poses per round, the initial pass and three
reseeding rounds together refine at most 1,520 grid trajectories
in standard mode and 1,136 in high-throughput mode.
The high-throughput translation and rotation scales decrease from
$(2.0\,\text{\AA},0.75\,\mathrm{rad})$ to
$(1.4\,\text{\AA},0.50\,\mathrm{rad})$ and then
$(1.0\,\text{\AA},0.40\,\mathrm{rad})$. In both modes, each
torsion has a 36\% chance of perturbation with a standard
deviation twice that used for rotation.

After the last grid pass, \shoal\ applies a 1.25~\AA\ ligand
heavy-atom RMSD cutoff to select up to 48 finalists. Each
undergoes a separate 54-step refinement against receptor atoms
by default. For Vina scoring, the final evaluation uses the full
direct-contact repulsion term and retains the search-box penalty.
The reported Vina affinity uses the intraligand energy of the best
pose as its reference and divides the resulting energy by
$1+0.05846\,N_{\mathrm{rot}}$, where $N_{\mathrm{rot}}$ is Vina's
effective count of ligand rotatable bonds~\cite{trott2010vina,eberhardt2021vina12}.
For multiple outputs, the CPU clusters refined poses at 1.0~\AA\
heavy-atom RMSD and writes up to nine poses in score order by
default. In the single-pose CUDA pipeline, the GPU selects the
top-ranked pose and returns its coordinates and score.

In high-throughput CUDA screening, the specialized kernel for
batches with up to 32 atoms and eight torsions per ligand recomputes
the intraligand gradient every fourth grid update and at the
endpoint for complete groups of eight poses. Intermediate updates
combine the most recent intraligand gradient with the current
receptor-grid gradient. In the final pass, the corresponding kernel
evaluates direct contacts and intraligand interactions at steps
$0,6,\ldots,48$ and 50--54. Other steps use the current grid
gradient and the most recent intraligand contribution. Only a full
evaluation of the relevant objective can replace a trajectory's best
pose. Larger kernel layouts use full evaluations throughout.

For flexible docking, complementary PDBQT files specify the fixed
receptor and the movable side chains. Each residue's torsion tree
defines its rotatable bonds and downstream atoms. The backbone and
anchor atoms remain fixed. About half of the starting poses retain
the supplied side-chain conformations and the rest sample their
torsions. Perturbed copies inherit the parent's side-chain angles
and can vary them along with ligand variables. The diversity
filter uses only ligand heavy atoms. The GPU evaluates contacts
between the moving side chains and both the ligand and fixed
receptor, together with variable-distance contacts within and
between flexible residues. The ligand and flexible residues
together can contain up to 256 atoms and 96 torsions. Each
output pose includes the refined side-chain coordinates.

In standard search, optional staged refinement divides a budget
of $T$ grid steps between two passes. All $n$ candidates receive
$T_s=\max(1,\lfloor T/4\rfloor)$ steps in the first pass. The host
ranks their best states and retains $k=\min(n,\max(F,\lceil n/2\rceil))$,
where $F$ is the finalist cap. It keeps the best
$k-\lfloor k/4\rfloor$ states and fills the remaining slots
with evenly spaced ranks below them. The second pass starts
from these states with reset optimizer moments and 0.65 times
the round's initial step scale. It runs for $T-T_s$ steps.
The first pass omits atom-coordinate output. The second
supplies coordinates for geometric selection. This path
applies to grid-based phases with $T\geq2$ and $n>F$.
When $n$ is large compared with $F$, the two stages together
use about five eighths of the gradient updates of fixed refinement.
This saving comes at the cost of ranking and packing the survivors
between stages. Final refinement retains its full step budget
(Appendix~\ref{app:staging}). With \texttt{--auto-stage}, each worker chooses one mode for
all its batches. It uses staging with at least 120 steps and
either at least 4,096 starts or at least 2,048 starts with room
for eight or more ligands in the first batch after memory limits
are applied. We chose these thresholds empirically to balance
pose recovery and screening throughput.

In conventional execution, each worker processes a disjoint set
of ligands with its own command queue and device buffers. Compatible
OpenCL workers can share read-only receptor grids
(Table~\ref{tab:process-shared-maps}). At a fixed search budget,
the batch cap and ligand dimensions determine the temporary
storage needed for the search. The search-box volume and grid
spacing determine the size of each receptor map. \shoal\ can
split a batch to fit the estimated device-memory budget. On NVIDIA
GPUs, each 32-thread workgroup in the standard layout forms one
warp. The standard reduction sums partial energies on one thread.
Warp reduction exchanges partial sums across threads through
registers. This changes the order of summation and can affect
near-ties. Automatic CUDA scheduling enables warp reduction, which
we used in our CUDA screening and flexible-receptor benchmarks.

In \shoal~v1.4.0, the kernel reserves space for the
largest atom count and the largest torsion count in a batch.
It rounds each count up independently to the next supported
capacity. For example, a batch with maxima of 30 atoms
and ten torsions uses a kernel with room for 32 atoms and 12
torsions. For rigid receptors, the atom capacities are 32, 48,
64, 96 and 128, and the torsion capacities are 8, 12, 16, 24
and 32. For flexible docking, the counts include the movable
receptor region. The combined capacities extend to 160, 192,
224 and 256 atoms and to 48, 64, 80 and 96 torsions. On both
CUDA and OpenCL, the flexible kernels group side-chain atoms
by the number of fixed neighbors while preserving the order
in which contacts are summed for each atom.

The CUDA backend compiles kernels for the selected GPU and
caches them for reuse. In streamed Vina searches with a rigid
receptor, the specialized refinement kernels process up to eight
poses of one ligand per thread block. If any ligand in the batch
has more than 64 atoms or 16 torsions, the block handles up to
four poses to limit shared memory use. Separate kernels refine ligands with up to 32 atoms and either
0--8 or 9--12 torsions. In a full block of eight poses with
9--12 torsions, one warp computes translation gradients,
another computes rotation gradients, and each remaining
active warp handles up to four torsions. Each torsion has a
list of the atoms it moves. This avoids scanning the entire
ligand for every rotatable bond. Ligands with 33--40 atoms
and at most 12 torsions can also use a compact layout if at
most 32 atoms contribute to scoring and these include both
ends of every torsion axis. \shoal\ batches these ligands
separately and transforms all atoms for output.

CUDA kernels identify bonded neighbors for receptor atom typing. For direct
scoring, the compact kernels read each atom's coordinates, radius
and interaction flags from one record. For grid scoring, the
high-throughput pipeline packs the eight corner values of each
grid cell into two four-value vectors. All streams share this
table. If it would exceed 256~MiB or the available memory budget,
the kernels read the original grids.

For rigid Vina searches with fixed refinement, conventional CUDA
execution keeps poses on the GPU during parent selection for up
to 2,048 candidates and 256 finalists per ligand. Streamed searches
also support larger populations. At 8,192 starts, GPU kernels
rank four groups of 2,048 poses and merge the rankings before
checking for near duplicates. A check ends when the accumulated squared displacements rule out
a match within the RMSD cutoff and numerical tolerance. Conventional CUDA execution can refine up to 8,192
finalists in one launch, enough for all 48 finalists from each of
16 ligands. In conventional execution, the
command-line interface can group ligands by kernel size across
windows of up to 16 batches. Automatic staging and requests to
preserve input order disable this grouping.

In the streaming path, a native reader prepares up to 512
ligands at a time and passes unsupported records to the standard
parser. The CPU groups ligands by kernel size across successive
windows. While the next window is read, each CUDA stream works
on a different batch with separate temporary buffers. Ligand geometry is packed for transfer,
and page-locked host buffers allow asynchronous copies. CUDA
graphs replay the steps that rank poses, check distances and
gather the selected parents. The GPU applies random draws
generated by the CPU to form the next population. Only the
selection counts and any comparisons requiring a numerical
check need to return to the host between rounds. The GPU selects the top pose for each ligand after final refinement.

\phantomsection
\label{sec:sqlite-checkpoints}
\textbf{SQLite checkpointing.}
The high-throughput search saves the poses and scores for each
completed batch in a SQLite database before background threads
write individual PDBQT files. In the 100,000-ligand screen, the
Python build committed each batch separately. The Windows
release grouped up to four batches already waiting for the
writer into one transaction, keeping a separate recovery record
for each batch. Across six runs, the writer saved 1,565 batches
in 966--1,047 transactions per run.

\phantomsection
\label{sec:local-storage}
\textbf{Local storage.}
We screened 249,445 ligands on one RTX PRO~6000 Blackwell
with eight CPU cores, 16 CUDA streams and a batch cap of 64.
A single run on shared Lustre storage took 162.49~s. Across
three runs per local storage type, median docking time fell to
41.78~s on local NVMe and 40.93~s in RAM. GPU activity was
19.2\% on Lustre and averaged 73.2\% on NVMe and 77.6\% in RAM.
The poses and scores agreed across all three storage media.

We also measured the first complete workflow on each local
storage medium, from copying and unpacking archives through
indexing, docking, verifying the poses and returning the
output archive to shared storage. The NVMe workflow took
89.79~s, of which 47.5~s was spent docking. The corresponding
workflow in RAM took 79.20~s. These tests used manual staging.
The \texttt{--local-scratch} option automates staging and
returns verified ZIP archives for checkpointed CUDA screens.

\begin{figure}[!htbp]
\centering
\includegraphics[width=.96\textwidth]{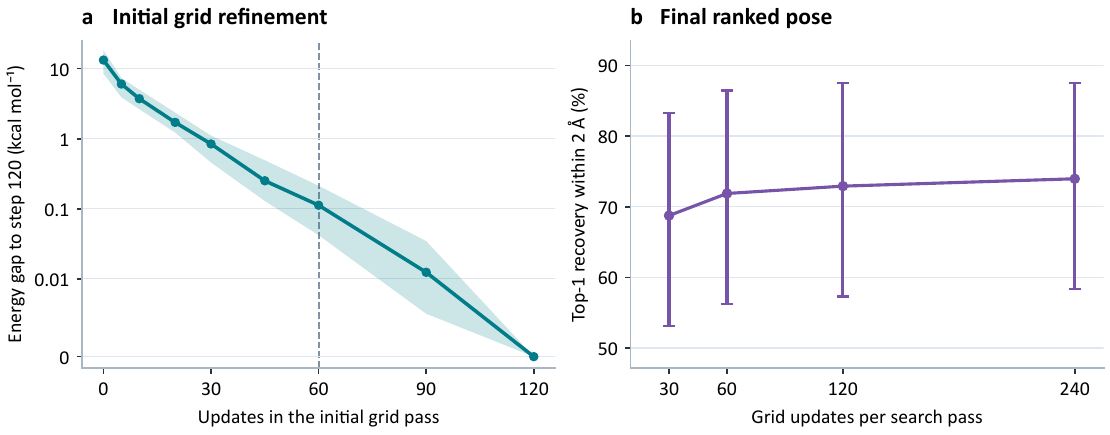}
\shoalfigurestyle
\caption{\textbf{Refinement progress and pose recovery at 2,048 starts.}
\textbf{a}, Gap between the best grid-search energy seen by each
checkpoint and the best seen after 120 updates. The line and band
show the median and interquartile range across complexes after
taking the median of the three seeds for each complex. The dashed
line marks step 60. The energy axis is linear up to 0.01~kcal~mol$^{-1}$
and logarithmic above it. \textbf{b}, Fraction of complete docking runs
with a top-ranked pose within 2~\AA\ of the crystal pose, using
symmetry-corrected ligand heavy-atom RMSD. Whiskers show 95\%
bootstrap intervals from 10,000 resamples of complexes within
each dataset, retaining the paired trials at each step budget.}
\label{fig:refinement-convergence}
\end{figure}

\textbf{Refinement progress.}
To measure how much the best grid score improved after 60
updates, we sampled 16 prepared complexes each from CASF-2016 and Astex and
used the same three random seeds (42, 101, and 7) across conditions.
For every complex and seed, we generated 2,048 initial poses on
the CPU and evaluated the lowest grid-search energy reached by
any pose at successive checkpoints. We held the optimizer's
step-size schedule fixed at 120 updates across all checkpoints.
The median energy gap relative to step 120 was 13.23~kcal~mol$^{-1}$
before refinement, 0.11~kcal~mol$^{-1}$ at step 60 and 0.012~kcal~mol$^{-1}$ at
step 90 (Fig.~\ref{fig:refinement-convergence}a). In 47 of 96 trials,
the best grid energy improved by more than 0.1~kcal~mol$^{-1}$ between steps 60 and 120.

We then compared complete runs at 30, 60, 120, and 240 fixed grid
updates per search pass on one RTX~4090 using OpenCL and Vina
scoring. Each budget used its own step-size schedule. We kept
the 2,048 starts, three reseeding rounds, 48-finalist cap, and
54-step direct-contact refinement budget. The top-ranked pose was within 2~\AA\ of the crystal pose in
66, 69, 70 and 71 of 96 trials, respectively.
With receptor grids already loaded, median docking times at
60 and 240 steps were 12.2 and 19.7~ms. The change in top-1 recovery
was $+2.1$ percentage points (paired 95\% bootstrap interval,
$-3.1$ to $+9.4$ points).

\FloatBarrier

\section{DUD-E enrichment and screening time}
\label{app:dude-classes}

We assessed the sensitivity of the fast-screen comparison
to ligand preparation by restricting the analysis to the 59
targets with identical prepared archives for the two engines. On this subset, mean EF$_{1\%}$
was 9.36 for \shoal\ and 8.57 for Uni-Dock fast. Table~\ref{tab:dude-fast}
reports the full 101-target comparison.

The released FGFR1 library contains 242 active and 494 decoy
records in 3D format. After removing explicit hydrogens, we
compared canonical isomeric SMILES generated with RDKit.
Of the 494 decoys, 242 matched an active structure.
The accompanying SMILES catalog lists 8,700 decoys
(\href{https://dude.docking.org/targets/fgfr1/}{DUD-E FGFR1 files}).
Including FGFR1 as a 102nd target in the detailed comparison changed the mean paired EF$_{1\%}$ difference from $+0.135$ to $+0.125$.

\begin{table}[!htbp]
\centering
\caption{\textbf{DUD-E ranking metrics across 101 paired targets.}
Each target contributes equally. We calculated differences
(\shoal\ minus Uni-Dock detailed) before rounding. The 95\% intervals
use 10,000 paired bootstrap resamples of the targets.}
\label{tab:dude-metrics}
\small
\begin{tabular}{@{}lrrrr@{}}
\toprule
Metric & \shoal & Uni-Dock detailed & Mean paired difference & 95\% interval \\
\midrule
EF$_{1\%}$ & 8.170 & 8.035 & $+0.135$ & $-0.089$ to $0.357$ \\
EF$_{20\%}$ & 2.299 & 2.244 & $+0.055$ & $0.016$ to $0.094$ \\
ROC-AUC & 0.694 & 0.684 & $+0.009$ & $0.005$ to $0.014$ \\
BEDROC ($\alpha=20$) & 0.243 & 0.235 & $+0.008$ & $0.003$ to $0.013$ \\
\bottomrule
\end{tabular}
\end{table}

\begin{table}[!htbp]
\centering
\caption{\textbf{DUD-E screening time by GPU cohort.} Throughput
is the total number of prepared entries in each cohort divided
by the engine's summed wall time. A target's speedup is its Uni-Dock detailed wall
time divided by its \shoal\ wall time. Brackets give the interquartile
range (IQR) across targets. \shoal\ used one process per GPU with 6 CUDA streams on the L4 and 20 CUDA streams on the RTX~4090.}
\label{tab:dude-timing}
\small
\setlength{\tabcolsep}{6pt}
\begin{tabular}{@{}lrrrrrr@{}}
\toprule
GPU & Targets & \shortstack{Prepared\\entries} & \multicolumn{2}{c}{Ligands~s$^{-1}$}
& \shortstack{Ratio of\\summed times} & \shortstack{Median target\\speedup [IQR]} \\
\cmidrule(lr){4-5}
& & & \shoal & Uni-Dock & & \\
\midrule
L4 & 80 & 1,116,902 & 70.6 & 6.0 & 11.72 & 11.83 [11.16, 12.41] \\
RTX~4090 & 21 & 336,021 & 249.4 & 10.8 & 23.07 & 22.34 [21.49, 23.35] \\
\bottomrule
\end{tabular}
\end{table}

\begin{figure}[!htbp]
\centering
\includegraphics[width=.99\textwidth]{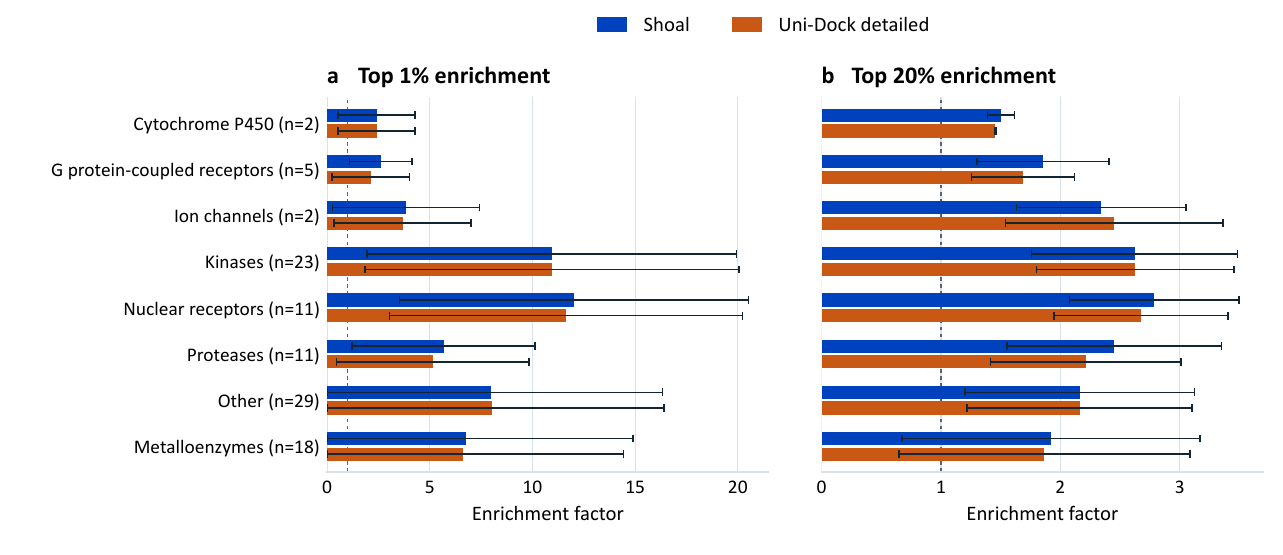}
\shoalfigurestyle
\caption{\textbf{DUD-E enrichment by target class.}
\textbf{a}, Enrichment at the top 1\%. \textbf{b}, Enrichment at
the top 20\%. Bars give unweighted mean enrichment factors.
Whiskers show one between-target standard deviation, truncated at zero. The dashed line marks random
ranking. Classes follow Vieira and Sousa~\cite{vieira2019docking},
with metalloenzymes counted in their own class. The display
follows the Uni-Dock study~\cite{yu2023unidock}.}
\label{fig:dude-classes}
\end{figure}

\FloatBarrier
\clearpage

\begingroup
\footnotesize
\setlength{\tabcolsep}{3.2pt}
\begin{longtable}{@{}llrrrrrrrrrrrrr@{}}
\caption{\textbf{Per-target DUD-E metrics and screening wall times.}
S denotes \shoal, and U denotes Uni-Dock detailed. Prepared entries
include actives and decoys. BEDROC uses $\alpha=20$. Speedup is the
ratio of Uni-Dock to \shoal\ wall time for that target.}
\label{tab:dude-targets} \\
\toprule
Target & GPU & Prepared & Actives
& \multicolumn{2}{c}{EF$_{1\%}$} & \multicolumn{2}{c}{EF$_{20\%}$}
& \multicolumn{2}{c}{ROC-AUC} & \multicolumn{2}{c}{BEDROC}
& \multicolumn{2}{c}{Wall time (s)} & Speedup \\
\cmidrule(lr){5-6} \cmidrule(lr){7-8} \cmidrule(lr){9-10} \cmidrule(lr){11-12} \cmidrule(lr){13-14}
& & & & S & U & S & U & S & U & S & U & S & U & \\
\midrule
\endfirsthead
\caption[]{\textbf{Per-target DUD-E metrics and screening wall times
(continued).} S denotes \shoal, and U denotes Uni-Dock detailed.} \\
\toprule
Target & GPU & Prepared & Actives
& \multicolumn{2}{c}{EF$_{1\%}$} & \multicolumn{2}{c}{EF$_{20\%}$}
& \multicolumn{2}{c}{ROC-AUC} & \multicolumn{2}{c}{BEDROC}
& \multicolumn{2}{c}{Wall time (s)} & Speedup \\
\cmidrule(lr){5-6} \cmidrule(lr){7-8} \cmidrule(lr){9-10} \cmidrule(lr){11-12} \cmidrule(lr){13-14}
& & & & S & U & S & U & S & U & S & U & S & U & \\
\midrule
\endhead
\midrule
\multicolumn{15}{r}{\textit{Continued on the next page}} \\
\endfoot
\bottomrule
\endlastfoot
\texttt{cp3a4} & L4 & 12,180 & 240 & 3.74 & 3.74 & 1.58 & 1.46 & 0.555 & 0.549 & 0.133 & 0.135 & 185.6 & 1,853.9 & 9.99 \\
\texttt{csf1r} & L4 & 12,720 & 286 & 1.75 & 1.75 & 1.24 & 1.33 & 0.594 & 0.569 & 0.091 & 0.098 & 185.6 & 2,188.0 & 11.79 \\
\texttt{cxcr4} & L4 & 3,536 & 122 & 0.00 & 0.00 & 0.98 & 0.94 & 0.614 & 0.636 & 0.056 & 0.040 & 39.9 & 452.7 & 11.34 \\
\texttt{def} & L4 & 5,899 & 161 & 7.45 & 5.59 & 2.58 & 2.52 & 0.751 & 0.743 & 0.236 & 0.223 & 70.0 & 894.9 & 12.79 \\
\texttt{dhi1} & L4 & 20,142 & 519 & 4.44 & 4.44 & 2.77 & 2.85 & 0.771 & 0.774 & 0.220 & 0.228 & 205.8 & 2,402.4 & 11.67 \\
\texttt{dpp4} & L4 & 42,452 & 1,079 & 1.11 & 0.74 & 1.23 & 1.23 & 0.556 & 0.562 & 0.071 & 0.076 & 446.4 & 4,572.4 & 10.24 \\
\texttt{drd3} & L4 & 35,023 & 835 & 2.64 & 1.80 & 2.49 & 2.04 & 0.720 & 0.676 & 0.169 & 0.129 & 445.0 & 5,523.8 & 12.41 \\
\texttt{dyr} & L4 & 17,950 & 566 & 8.46 & 10.22 & 2.35 & 2.32 & 0.728 & 0.711 & 0.259 & 0.266 & 214.1 & 2,536.2 & 11.85 \\
\texttt{egfr} & L4 & 36,274 & 832 & 6.01 & 5.16 & 1.70 & 1.66 & 0.640 & 0.632 & 0.173 & 0.163 & 580.3 & 6,953.4 & 11.98 \\
\texttt{esr1} & L4 & 21,445 & 627 & 14.38 & 14.70 & 2.97 & 3.08 & 0.774 & 0.768 & 0.366 & 0.375 & 280.9 & 3,205.2 & 11.41 \\
\texttt{esr2} & L4 & 20,908 & 595 & 13.11 & 12.78 & 2.97 & 2.97 & 0.779 & 0.770 & 0.367 & 0.375 & 260.6 & 2,902.4 & 11.14 \\
\texttt{fa10} & L4 & 21,209 & 792 & 13.01 & 12.38 & 3.07 & 2.94 & 0.802 & 0.773 & 0.395 & 0.379 & 392.8 & 4,745.1 & 12.08 \\
\texttt{fa7} & L4 & 6,487 & 185 & 11.33 & 11.33 & 4.16 & 3.49 & 0.893 & 0.834 & 0.452 & 0.366 & 108.9 & 1,271.2 & 11.68 \\
\texttt{fabp4} & L4 & 2,912 & 57 & 33.47 & 33.47 & 3.16 & 3.25 & 0.809 & 0.813 & 0.490 & 0.489 & 38.0 & 423.5 & 11.14 \\
\texttt{fak1} & L4 & 5,516 & 114 & 7.92 & 8.80 & 2.37 & 2.54 & 0.733 & 0.744 & 0.195 & 0.228 & 85.4 & 1,145.0 & 13.41 \\
\texttt{fkb1a} & L4 & 6,105 & 273 & 5.50 & 5.87 & 2.20 & 2.27 & 0.750 & 0.746 & 0.248 & 0.259 & 82.8 & 1,033.5 & 12.48 \\
\texttt{fnta} & L4 & 53,741 & 1,692 & 2.84 & 2.78 & 1.60 & 1.57 & 0.589 & 0.597 & 0.133 & 0.135 & 839.9 & 8,652.5 & 10.30 \\
\texttt{fpps} & L4 & 9,228 & 213 & 0.00 & 0.00 & 0.00 & 0.02 & 0.279 & 0.291 & 0.000 & 0.000 & 84.9 & 925.3 & 10.90 \\
\texttt{gcr} & L4 & 15,748 & 563 & 10.33 & 11.05 & 2.01 & 2.01 & 0.551 & 0.553 & 0.269 & 0.270 & 191.1 & 2,068.6 & 10.83 \\
\texttt{glcm} & L4 & 4,150 & 313 & 0.00 & 0.00 & 0.69 & 0.69 & 0.510 & 0.501 & 0.027 & 0.032 & 52.7 & 687.3 & 13.03 \\
\texttt{gria2} & L4 & 12,358 & 297 & 6.38 & 6.04 & 2.84 & 3.10 & 0.705 & 0.715 & 0.243 & 0.268 & 134.4 & 1,536.3 & 11.43 \\
\texttt{grik1} & L4 & 6,769 & 152 & 1.31 & 1.31 & 1.84 & 1.81 & 0.585 & 0.594 & 0.121 & 0.144 & 64.1 & 683.8 & 10.67 \\
\texttt{hdac2} & L4 & 10,604 & 238 & 7.99 & 7.57 & 3.38 & 3.09 & 0.807 & 0.709 & 0.334 & 0.297 & 135.8 & 1,836.7 & 13.53 \\
\texttt{hdac8} & L4 & 10,748 & 234 & 18.46 & 15.88 & 3.27 & 3.35 & 0.828 & 0.806 & 0.445 & 0.414 & 125.9 & 1,655.0 & 13.14 \\
\texttt{hivint} & L4 & 6,967 & 211 & 0.94 & 2.36 & 1.45 & 1.37 & 0.644 & 0.640 & 0.093 & 0.093 & 75.9 & 908.2 & 11.97 \\
\texttt{hivpr} & L4 & 37,673 & 1,395 & 2.29 & 1.79 & 2.24 & 2.18 & 0.710 & 0.704 & 0.163 & 0.155 & 700.7 & 7,960.7 & 11.36 \\
\texttt{hivrt} & L4 & 19,234 & 100 & 0.00 & 1.00 & 1.40 & 1.35 & 0.575 & 0.567 & 0.072 & 0.075 & 186.9 & 2,058.1 & 11.01 \\
\texttt{hmdh} & L4 & 9,183 & 299 & 4.01 & 3.34 & 2.36 & 2.64 & 0.746 & 0.762 & 0.191 & 0.200 & 151.0 & 1,796.2 & 11.90 \\
\texttt{hs90a} & L4 & 5,067 & 125 & 0.00 & 0.00 & 0.16 & 0.20 & 0.306 & 0.332 & 0.003 & 0.004 & 73.4 & 910.0 & 12.39 \\
\texttt{hxk4} & L4 & 4,930 & 127 & 7.13 & 7.13 & 0.98 & 1.02 & 0.611 & 0.607 & 0.127 & 0.126 & 64.6 & 884.5 & 13.69 \\
\texttt{igf1r} & L4 & 9,633 & 226 & 15.54 & 12.88 & 3.41 & 3.27 & 0.826 & 0.799 & 0.397 & 0.351 & 175.1 & 2,092.9 & 11.95 \\
\texttt{inha} & L4 & 2,389 & 71 & 18.23 & 18.23 & 2.32 & 2.32 & 0.736 & 0.727 & 0.353 & 0.349 & 21.6 & 261.1 & 12.08 \\
\texttt{ital} & L4 & 8,923 & 233 & 0.00 & 0.43 & 1.03 & 0.94 & 0.575 & 0.589 & 0.043 & 0.046 & 158.8 & 1,800.9 & 11.34 \\
\texttt{jak2} & L4 & 6,743 & 153 & 11.18 & 11.84 & 2.09 & 2.12 & 0.675 & 0.672 & 0.255 & 0.261 & 90.0 & 1,059.9 & 11.78 \\
\texttt{kif11} & L4 & 7,109 & 197 & 21.35 & 20.84 & 4.03 & 3.98 & 0.886 & 0.888 & 0.565 & 0.562 & 79.3 & 949.9 & 11.98 \\
\texttt{kit} & L4 & 10,861 & 252 & 4.74 & 2.77 & 2.20 & 2.38 & 0.691 & 0.642 & 0.165 & 0.158 & 175.9 & 2,315.7 & 13.16 \\
\texttt{kith} & L4 & 2,998 & 132 & 17.41 & 18.93 & 2.01 & 2.54 & 0.652 & 0.744 & 0.359 & 0.379 & 39.8 & 547.3 & 13.75 \\
\texttt{kpcb} & L4 & 9,092 & 248 & 20.55 & 20.95 & 2.46 & 2.60 & 0.722 & 0.738 & 0.397 & 0.410 & 133.5 & 1,595.4 & 11.95 \\
\texttt{lck} & L4 & 28,539 & 683 & 9.09 & 8.06 & 3.12 & 2.76 & 0.789 & 0.740 & 0.292 & 0.269 & 464.8 & 5,648.5 & 12.15 \\
\texttt{lkha4} & L4 & 9,721 & 244 & 13.14 & 14.38 & 4.43 & 4.34 & 0.916 & 0.907 & 0.561 & 0.545 & 113.6 & 1,463.4 & 12.88 \\
\texttt{mapk2} & L4 & 6,450 & 206 & 15.17 & 14.68 & 2.82 & 2.84 & 0.784 & 0.791 & 0.409 & 0.403 & 65.5 & 726.6 & 11.09 \\
\texttt{mcr} & L4 & 5,433 & 193 & 7.82 & 7.82 & 1.76 & 1.76 & 0.583 & 0.583 & 0.191 & 0.189 & 58.1 & 726.5 & 12.50 \\
\texttt{met} & L4 & 11,677 & 244 & 13.50 & 13.91 & 3.63 & 3.58 & 0.841 & 0.841 & 0.404 & 0.393 & 197.8 & 2,127.8 & 10.76 \\
\texttt{mk01} & L4 & 4,767 & 139 & 2.14 & 5.00 & 3.24 & 3.20 & 0.790 & 0.770 & 0.286 & 0.313 & 63.7 & 747.7 & 11.73 \\
\texttt{mk10} & L4 & 6,900 & 186 & 2.69 & 3.76 & 1.45 & 1.37 & 0.622 & 0.638 & 0.116 & 0.127 & 87.6 & 1,071.4 & 12.23 \\
\texttt{mk14} & L4 & 37,347 & 915 & 6.35 & 5.61 & 2.27 & 2.24 & 0.705 & 0.696 & 0.207 & 0.205 & 538.5 & 5,845.2 & 10.85 \\
\texttt{mmp13} & L4 & 39,046 & 1,038 & 2.80 & 2.41 & 1.69 & 1.66 & 0.618 & 0.612 & 0.130 & 0.117 & 643.1 & 8,593.9 & 13.36 \\
\texttt{mp2k1} & L4 & 8,483 & 242 & 0.00 & 0.00 & 0.56 & 0.54 & 0.469 & 0.461 & 0.021 & 0.020 & 138.6 & 1,775.7 & 12.81 \\
\texttt{nos1} & L4 & 8,307 & 234 & 0.43 & 0.43 & 1.42 & 1.28 & 0.608 & 0.583 & 0.081 & 0.084 & 71.8 & 810.0 & 11.29 \\
\texttt{nram} & L4 & 6,449 & 222 & 0.00 & 0.00 & 0.59 & 0.88 & 0.600 & 0.611 & 0.017 & 0.022 & 66.0 & 727.5 & 11.03 \\
\texttt{pa2ga} & L4 & 5,343 & 127 & 0.00 & 0.00 & 0.94 & 1.34 & 0.543 & 0.563 & 0.032 & 0.050 & 83.2 & 1,117.8 & 13.43 \\
\texttt{parp1} & L4 & 31,171 & 742 & 11.71 & 11.58 & 3.57 & 3.64 & 0.849 & 0.856 & 0.371 & 0.361 & 309.7 & 3,250.7 & 10.50 \\
\texttt{pde5a} & L4 & 28,532 & 706 & 13.05 & 12.48 & 2.27 & 2.24 & 0.700 & 0.693 & 0.300 & 0.285 & 448.9 & 5,237.5 & 11.67 \\
\texttt{pgh1} & L4 & 11,193 & 251 & 4.78 & 4.38 & 1.77 & 1.61 & 0.616 & 0.612 & 0.151 & 0.153 & 97.7 & 1,026.3 & 10.51 \\
\texttt{pgh2} & L4 & 23,936 & 531 & 20.56 & 21.12 & 2.74 & 2.78 & 0.732 & 0.736 & 0.414 & 0.417 & 231.8 & 2,579.5 & 11.13 \\
\texttt{plk1} & L4 & 7,034 & 155 & 3.89 & 5.19 & 1.64 & 1.45 & 0.585 & 0.572 & 0.131 & 0.128 & 115.9 & 1,397.2 & 12.06 \\
\texttt{pnph} & L4 & 7,249 & 233 & 11.02 & 11.67 & 3.65 & 3.67 & 0.865 & 0.870 & 0.368 & 0.380 & 56.1 & 579.9 & 10.34 \\
\texttt{ppara} & L4 & 20,375 & 544 & 4.77 & 4.41 & 3.95 & 3.73 & 0.875 & 0.863 & 0.324 & 0.303 & 367.8 & 4,566.5 & 12.42 \\
\texttt{ppard} & L4 & 13,520 & 288 & 1.04 & 0.00 & 2.52 & 1.93 & 0.780 & 0.723 & 0.113 & 0.078 & 246.6 & 3,099.2 & 12.57 \\
\texttt{pparg} & L4 & 26,590 & 723 & 3.25 & 1.94 & 2.80 & 2.36 & 0.782 & 0.751 & 0.195 & 0.145 & 450.0 & 5,751.4 & 12.78 \\
\texttt{prgr} & L4 & 16,258 & 444 & 10.33 & 10.11 & 2.38 & 2.36 & 0.652 & 0.653 & 0.272 & 0.274 & 143.0 & 1,486.1 & 10.39 \\
\texttt{ptn1} & L4 & 7,658 & 225 & 22.54 & 22.10 & 3.40 & 3.20 & 0.821 & 0.785 & 0.503 & 0.465 & 123.5 & 1,717.2 & 13.91 \\
\texttt{pur2} & L4 & 2,926 & 201 & 3.01 & 0.00 & 2.51 & 1.94 & 0.806 & 0.728 & 0.229 & 0.146 & 47.1 & 595.1 & 12.63 \\
\texttt{pygm} & L4 & 4,159 & 114 & 0.87 & 0.87 & 1.45 & 1.53 & 0.549 & 0.529 & 0.099 & 0.069 & 51.7 & 665.5 & 12.88 \\
\texttt{pyrd} & L4 & 6,782 & 134 & 19.35 & 20.10 & 2.91 & 3.02 & 0.787 & 0.786 & 0.367 & 0.364 & 67.5 & 777.0 & 11.51 \\
\texttt{reni} & L4 & 7,371 & 387 & 1.80 & 1.54 & 1.21 & 0.97 & 0.551 & 0.516 & 0.108 & 0.090 & 165.0 & 1,986.7 & 12.04 \\
\texttt{rock1} & L4 & 6,580 & 203 & 3.19 & 3.44 & 1.80 & 1.94 & 0.726 & 0.730 & 0.180 & 0.178 & 70.2 & 753.0 & 10.73 \\
\texttt{rxra} & L4 & 7,869 & 162 & 28.90 & 28.28 & 3.64 & 3.61 & 0.826 & 0.824 & 0.511 & 0.511 & 92.5 & 1,110.3 & 12.00 \\
\texttt{sahh} & L4 & 3,673 & 190 & 10.97 & 10.97 & 2.97 & 3.02 & 0.779 & 0.778 & 0.410 & 0.406 & 27.3 & 296.0 & 10.85 \\
\texttt{src} & L4 & 35,790 & 831 & 2.05 & 1.80 & 1.25 & 1.20 & 0.583 & 0.563 & 0.090 & 0.083 & 633.0 & 7,069.1 & 11.17 \\
\texttt{tgfr1} & L4 & 8,958 & 281 & 6.38 & 9.21 & 3.82 & 3.77 & 0.867 & 0.864 & 0.377 & 0.410 & 93.1 & 1,098.4 & 11.80 \\
\texttt{thb} & L4 & 7,821 & 168 & 24.47 & 23.87 & 3.54 & 3.51 & 0.844 & 0.845 & 0.546 & 0.548 & 123.2 & 1,437.0 & 11.66 \\
\texttt{thrb} & L4 & 28,182 & 861 & 3.48 & 2.67 & 2.74 & 2.35 & 0.759 & 0.711 & 0.224 & 0.177 & 480.1 & 5,666.0 & 11.80 \\
\texttt{try1} & L4 & 26,977 & 758 & 4.22 & 2.77 & 2.56 & 2.34 & 0.764 & 0.736 & 0.219 & 0.191 & 446.3 & 5,102.8 & 11.43 \\
\texttt{tryb1} & L4 & 7,884 & 171 & 6.42 & 3.50 & 2.84 & 1.99 & 0.751 & 0.649 & 0.251 & 0.138 & 140.8 & 1,722.5 & 12.24 \\
\texttt{tysy} & L4 & 7,194 & 311 & 11.24 & 11.89 & 3.41 & 3.47 & 0.814 & 0.815 & 0.352 & 0.339 & 102.3 & 1,194.2 & 11.67 \\
\texttt{urok} & L4 & 10,239 & 306 & 11.81 & 12.47 & 3.17 & 3.20 & 0.818 & 0.812 & 0.400 & 0.407 & 132.3 & 1,606.4 & 12.14 \\
\texttt{vgfr2} & L4 & 25,900 & 620 & 14.84 & 13.23 & 2.81 & 2.69 & 0.745 & 0.732 & 0.349 & 0.334 & 390.5 & 4,634.0 & 11.87 \\
\texttt{wee1} & L4 & 6,371 & 137 & 42.87 & 44.32 & 4.49 & 4.56 & 0.952 & 0.952 & 0.838 & 0.838 & 103.5 & 1,190.4 & 11.50 \\
\texttt{xiap} & L4 & 5,342 & 129 & 12.50 & 12.50 & 2.33 & 2.11 & 0.693 & 0.695 & 0.269 & 0.277 & 93.2 & 1,105.7 & 11.86 \\
\texttt{aa2ar} & RTX~4090 & 32,908 & 844 & 3.56 & 3.32 & 1.86 & 1.83 & 0.669 & 0.661 & 0.167 & 0.154 & 122.6 & 2,774.8 & 22.63 \\
\texttt{abl1} & RTX~4090 & 11,180 & 295 & 7.78 & 6.77 & 2.97 & 2.82 & 0.770 & 0.749 & 0.336 & 0.269 & 53.4 & 1,150.8 & 21.55 \\
\texttt{ace} & RTX~4090 & 17,189 & 45 & 0.00 & 2.22 & 0.33 & 0.44 & 0.368 & 0.389 & 0.005 & 0.043 & 62.2 & 1,529.2 & 24.59 \\
\texttt{aces} & RTX~4090 & 27,037 & 664 & 7.69 & 4.98 & 2.46 & 1.94 & 0.735 & 0.676 & 0.259 & 0.177 & 112.0 & 2,615.9 & 23.35 \\
\texttt{ada} & RTX~4090 & 5,734 & 262 & 0.38 & 0.77 & 0.82 & 0.78 & 0.404 & 0.412 & 0.047 & 0.057 & 15.8 & 340.5 & 21.49 \\
\texttt{ada17} & RTX~4090 & 37,606 & 959 & 25.76 & 25.24 & 2.40 & 2.48 & 0.680 & 0.691 & 0.410 & 0.411 & 178.5 & 4,341.4 & 24.32 \\
\texttt{adrb1} & RTX~4090 & 16,416 & 458 & 3.06 & 0.87 & 1.85 & 1.74 & 0.678 & 0.662 & 0.145 & 0.111 & 75.7 & 1,738.2 & 22.96 \\
\texttt{adrb2} & RTX~4090 & 15,702 & 447 & 3.80 & 4.70 & 2.10 & 1.89 & 0.696 & 0.669 & 0.167 & 0.174 & 75.5 & 1,686.2 & 22.34 \\
\texttt{akt1} & RTX~4090 & 16,999 & 423 & 2.25 & 1.42 & 1.83 & 1.58 & 0.600 & 0.587 & 0.127 & 0.097 & 75.8 & 1,718.8 & 22.67 \\
\texttt{akt2} & RTX~4090 & 7,142 & 190 & 19.06 & 15.35 & 3.08 & 2.97 & 0.806 & 0.793 & 0.403 & 0.394 & 33.5 & 700.6 & 20.93 \\
\texttt{aldr} & RTX~4090 & 9,356 & 220 & 7.24 & 7.69 & 2.68 & 2.59 & 0.704 & 0.706 & 0.242 & 0.234 & 23.7 & 531.2 & 22.37 \\
\texttt{ampc} & RTX~4090 & 2,964 & 62 & 0.00 & 1.59 & 1.77 & 1.85 & 0.646 & 0.637 & 0.121 & 0.124 & 8.0 & 121.9 & 15.23 \\
\texttt{andr} & RTX~4090 & 15,026 & 523 & 13.79 & 13.02 & 2.13 & 2.11 & 0.610 & 0.613 & 0.305 & 0.300 & 40.0 & 793.6 & 19.82 \\
\texttt{aofb} & RTX~4090 & 7,099 & 168 & 5.36 & 4.76 & 2.77 & 2.68 & 0.731 & 0.727 & 0.253 & 0.241 & 15.8 & 263.6 & 16.64 \\
\texttt{bace1} & RTX~4090 & 18,706 & 485 & 5.78 & 6.29 & 2.24 & 2.24 & 0.714 & 0.695 & 0.204 & 0.204 & 101.6 & 2,185.8 & 21.52 \\
\texttt{braf} & RTX~4090 & 10,349 & 251 & 12.41 & 15.21 & 3.65 & 3.59 & 0.843 & 0.843 & 0.397 & 0.403 & 49.4 & 1,030.4 & 20.87 \\
\texttt{cah2} & RTX~4090 & 32,545 & 835 & 0.12 & 0.00 & 1.05 & 1.10 & 0.522 & 0.505 & 0.040 & 0.050 & 115.0 & 2,983.1 & 25.94 \\
\texttt{casp3} & RTX~4090 & 11,168 & 346 & 1.15 & 1.15 & 1.50 & 1.40 & 0.605 & 0.583 & 0.088 & 0.081 & 52.0 & 1,239.8 & 23.85 \\
\texttt{cdk2} & RTX~4090 & 29,126 & 798 & 9.16 & 8.47 & 2.42 & 2.45 & 0.717 & 0.717 & 0.242 & 0.245 & 97.4 & 2,464.2 & 25.29 \\
\texttt{comt} & RTX~4090 & 4,012 & 86 & 2.33 & 2.33 & 1.22 & 1.28 & 0.543 & 0.541 & 0.075 & 0.094 & 8.9 & 191.8 & 21.57 \\
\texttt{cp2c9} & RTX~4090 & 7,757 & 183 & 1.09 & 1.09 & 1.42 & 1.45 & 0.606 & 0.609 & 0.100 & 0.096 & 30.6 & 681.8 & 22.30 \\
\end{longtable}
\endgroup

\FloatBarrier

\Needspace{.45\textheight}
\section{Detailed redocking results}
\label{app:redocking-detail}

\begin{figure}[!htbp]
\centering
\includegraphics[width=\textwidth]{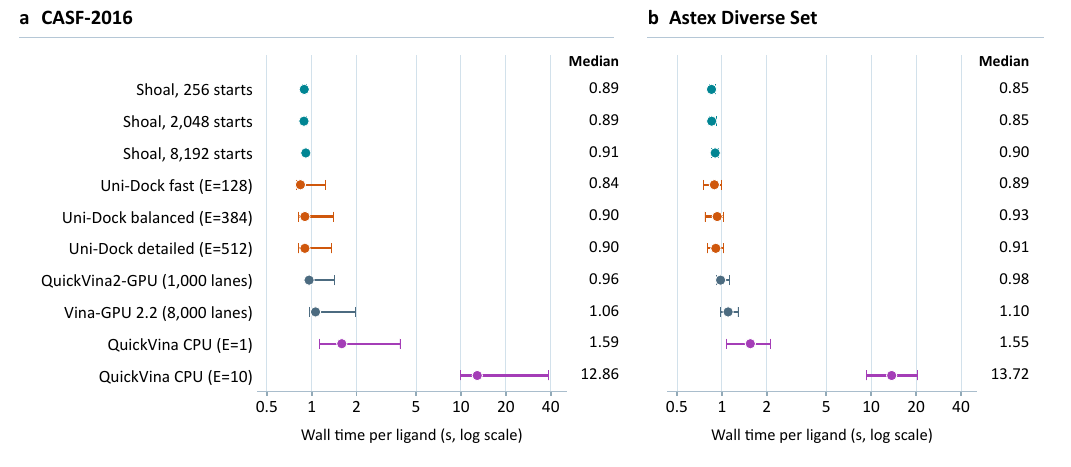}
\shoalfigurestyle
\caption{\textbf{Wall time for single-ligand redocking.}
\textbf{a}, CASF-2016 (\CasfTimingTrials\ trials per setting).
\textbf{b}, Astex (\AstexTimingTrials\ trials per setting).
Points and whiskers show median wall times and interquartile
ranges on logarithmic axes. All settings used the same complexes
within each dataset and seed 42. Each trial ran in a separate
process. GPU engines ran individually on one RTX~4090.
\shoal\ used OpenCL and Vina-GPU~2.2 used 8,000 lanes.
QuickVina used one CPU thread. $E$ denotes exhaustiveness.}
\label{fig:redocking-latency}
\end{figure}

We used the full set of eligible trials to estimate pose
recovery and a matched subset to compare the time required
to dock one ligand (Fig.~\ref{fig:redocking-latency}).
Table~\ref{tab:redocking-detail}(A) reports both measures for
the settings in Fig.~\ref{fig:benchmark-quality}b, including
Vina-GPU~2.2 at 8,000 lanes.
Panel B compares the two CUDA search modes at matched
numbers of starts and steps. At 512 starts and 60 steps,
the paired intervals for the difference in top-1 recovery
spanned zero on both datasets.

\def\CasfCohort{284}
\def\CasfTrials{852}
\def\CasfResultRows{%
\shoal, 256 starts & 852/852 & 1.28 & 42.6\% & 58.7\% & 71.5\% & 0.89 [0.87--0.92] \\
\shoal, 2{,}048 starts & 852/852 & 1.02 & 48.4\% & 66.4\% & 79.3\% & 0.89 [0.87--0.93] \\
\shoal, 8{,}192 starts & 852/852 & 1.01 & 49.6\% & 67.5\% & 81.1\% & 0.91 [0.89--0.94] \\
Uni-Dock fast & 852/852 & 1.26 & 43.2\% & 58.5\% & 67.0\% & 0.84 [0.79--1.24] \\
Uni-Dock balanced & 852/852 & 1.01 & 48.9\% & 66.4\% & 77.0\% & 0.90 [0.81--1.39] \\
Uni-Dock detailed & 852/852 & 1.01 & 49.1\% & 67.3\% & 77.7\% & 0.90 [0.81--1.36] \\
QuickVina2-GPU & 852/852 & 1.42 & 42.0\% & 57.5\% & 72.3\% & 0.96 [0.93--1.41] \\
Vina-GPU 2.2 (8,000 lanes) & 852/852 & 5.02 & 8.3\% & 16.2\% & 20.7\% & 1.06 [0.97--1.97] \\
QuickVina 2.1 CPU, $E=1$ & 852/852 & 1.53 & 39.4\% & 54.3\% & 62.7\% & 1.59 [1.12--3.90] \\
QuickVina 2.1 CPU, $E=10$ & 852/852 & 1.01 & 49.3\% & 66.2\% & 79.3\% & 12.86 [9.88--38.35] \\
}
\def\AstexCohort{85}
\def\AstexTrials{255}
\def\AstexResultRows{%
\shoal, 256 starts & 252/255 & 1.07 & 48.6\% & 63.9\% & 76.5\% & 0.85 [0.82--0.91] \\
\shoal, 2{,}048 starts & 252/255 & 0.92 & 53.3\% & 66.3\% & 78.8\% & 0.85 [0.82--0.91] \\
\shoal, 8{,}192 starts & 252/255 & 0.90 & 54.5\% & 67.8\% & 80.4\% & 0.90 [0.85--0.94] \\
Uni-Dock fast & 252/255 & 1.21 & 43.1\% & 62.4\% & 74.9\% & 0.89 [0.75--0.99] \\
Uni-Dock balanced & 252/255 & 0.97 & 51.4\% & 67.1\% & 82.0\% & 0.93 [0.77--1.03] \\
Uni-Dock detailed & 252/255 & 0.92 & 54.9\% & 67.5\% & 82.4\% & 0.91 [0.80--1.03] \\
QuickVina2-GPU & 252/255 & 1.23 & 43.9\% & 64.3\% & 76.5\% & 0.98 [0.92--1.12] \\
Vina-GPU 2.2 (8,000 lanes) & 252/255 & 5.50 & 9.4\% & 17.6\% & 21.2\% & 1.10 [0.98--1.28] \\
QuickVina 2.1 CPU, $E=1$ & 252/255 & 1.42 & 45.5\% & 55.3\% & 63.5\% & 1.55 [1.07--2.12] \\
QuickVina 2.1 CPU, $E=10$ & 252/255 & 0.92 & 54.5\% & 67.5\% & 83.9\% & 13.72 [9.26--20.47] \\
}
\begin{table}[!htbp]
\centering
\caption{\textbf{Redocking accuracy and time per ligand.}
(A) Coverage counts trials with a usable top-ranked pose. Median RMSD
uses those trials, whereas recovery includes all 852 CASF-2016 and
255 Astex trials (three seeds per complex). Timing entries give
medians and interquartile ranges for the matched subset of
\CasfTimingTrials\ CASF-2016 and \AstexTimingTrials\ Astex trials
with timings for every setting.
(B) Each CUDA search returned one pose per successful trial. Recovery
is given in percent. $\Delta$ is the paired difference in percentage
points (high-throughput search, labeled Fast, minus standard search).
Brackets in B give 95\% bootstrap confidence intervals.}
\label{tab:redocking-detail}
\renewcommand{\arraystretch}{.94}
\footnotesize
\setlength{\tabcolsep}{7pt}
\begin{tabular}{@{}lrrrrrr@{}}
\toprule
 & & & \multicolumn{2}{c}{Top-1 recovery} & Top-3 recovery \\
\cmidrule(lr){4-5}\cmidrule(lr){6-6}
\textbf{A.} Configuration & Coverage & Median RMSD (\AA) & $\leq 1$~\AA &
$\leq 2$~\AA & $\leq 2$~\AA & Time [IQR] (s) \\
\midrule
\multicolumn{7}{@{}l}{\textbf{CASF-2016}} \\
\addlinespace[2pt]
\CasfResultRows
\midrule
\multicolumn{7}{@{}l}{\textbf{Astex Diverse Set}} \\
\addlinespace[2pt]
\AstexResultRows
\bottomrule
\end{tabular}
\par\smallskip
\begin{tabular*}{.90\linewidth}{@{\extracolsep{\fill}}lrrcrrc@{}}
\toprule
\multicolumn{7}{@{}l}{\textbf{B. Top-1 recovery within 2~\AA\ with fixed CUDA refinement (\%)}} \\
\addlinespace[1pt]
 & \multicolumn{3}{c}{CASF-2016} & \multicolumn{3}{c}{Astex Diverse Set} \\
\cmidrule(lr){2-4}\cmidrule(lr){5-7}
Starts $\times$ steps & Standard & Fast & $\Delta$ [95\% CI] & Standard & Fast & $\Delta$ [95\% CI] \\
\midrule
256 $\times$ 60 & 56.9 & 56.9 & $0.0$ [$-2.3$, $2.3$] & 56.1 & 57.6 & $+1.6$ [$-3.1$, $6.7$] \\
512 $\times$ 60 & 61.5 & 61.4 & $-0.1$ [$-2.3$, $2.1$] & 64.3 & 65.9 & $+1.6$ [$-3.5$, $6.3$] \\
2,048 $\times$ 60 & 66.0 & 64.8 & $-1.2$ [$-2.7$, $0.4$] & 69.0 & 67.1 & $-2.0$ [$-4.7$, $0.8$] \\
2,048 $\times$ 120 & 65.8 & 66.5 & $+0.7$ [$-0.7$, $2.1$] & 67.5 & 67.1 & $-0.4$ [$-3.5$, $3.1$] \\
8,192 $\times$ 120 & 67.4 & 67.8 & $+0.5$ [$-0.5$, $1.4$] & 68.2 & 68.6 & $+0.4$ [$-2.0$, $3.5$] \\
\bottomrule
\end{tabular*}
\par\smallskip
\begin{minipage}{.90\linewidth}\raggedright
\footnotesize
In an exploratory extension of panel B to ten seeds on CASF-2016
at 512 starts and 60 steps, top-1 recovery was 60.9\% for
high-throughput search and 60.5\% for standard search.
The paired difference was $+0.4$ percentage points
(95\% CI, $-0.9$ to $+1.7$). The ten seeds include the three
in panel B. These complexes also contributed to the development
of the search procedure.
\end{minipage}
\end{table}

\begin{figure}[!htbp]
\centering
\includegraphics[width=\textwidth]{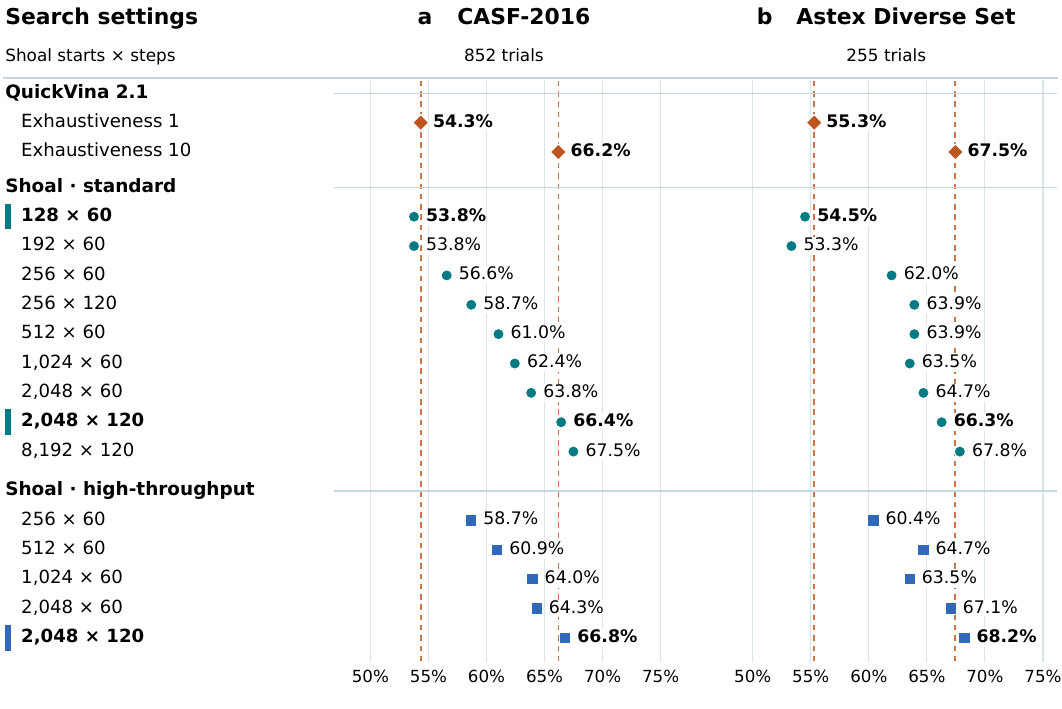}
\shoalfigurestyle
\caption{\textbf{Pose recovery across \shoal and QuickVina~2.1
search settings.} \textbf{a}, CASF-2016 (284 complexes).
\textbf{b}, Astex (85 complexes). Points show the percentage
of trials in which the top-ranked pose was within 2~\AA\ of
the crystal pose by symmetry-corrected heavy-atom RMSD.
Each complex contributed three trials. Missing poses counted
as failures. Diamonds and dashed lines mark QuickVina at
exhaustiveness~1 and~10. Circles and squares show the standard
and high-throughput \shoal\ searches, respectively. Bold
settings mark the two \shoal\ search budgets that gave similar
recovery to QuickVina at the indicated exhaustiveness levels.}
\label{fig:qv-guide}
\end{figure}

\FloatBarrier
To help users choose a search budget, we compared
\shoal\ with QuickVina~2.1 at exhaustiveness~1 and~10 using
the same complexes, search boxes and seeds (42, 101 and 7)
as in Table~\ref{tab:redocking-detail}(A). We selected the
settings highlighted in Fig.~\ref{fig:qv-guide} by comparing
top-ranked pose recovery across both datasets. We suggest 128
starts and 60 steps as a starting point for users of QuickVina
at exhaustiveness~1, and 2,048 starts and 120 steps for those
using exhaustiveness~10. For these two standard search settings, top-1 recovery differed
from the corresponding QuickVina rate by at most 1.2 percentage
points on either dataset.
Similar overall recovery can mask differences on individual
complexes. At 128 starts and 60 steps, \shoal\ recovered
a near-native pose in 116 CASF-2016 trials in which QuickVina
at exhaustiveness~1 did not. The reverse occurred in 121 trials.

\FloatBarrier
We compared three search strategies to examine whether using
promising poses to seed later rounds improved crystal-pose recovery
at a fixed computational budget (Table~\ref{tab:reseeding}).
The standard \shoal\ search used 2,048 starts, 120 steps per pass,
three reseeding rounds, up to 48 finalists and 54 final refinement
steps. One control refined a single pool of independent random
starts without reseeding. The other selected parents by score alone,
omitting the separation threshold between rounds. Both controls
retained the standard final selection and refinement procedure.

We measured OpenCL kernel time for search, refinement, ranking and
clustering on one RTX~4090 with receptor maps already loaded.
For each complex, we calibrated the number of starts in each control
to match \shoal's GPU time using a separate seed (1729). We then ran
the three strategies in random order at each of three paired seeds
(42, 101 and 7). For 282 of the 284 eligible CASF-2016 complexes,
the median kernel time for each control was within 10\% of
\shoal's. We calculated paired 95\% bootstrap intervals from
10,000 resamples of these complexes, keeping all three seeds
and strategies together.

At matched GPU time, the difference in top-1 recovery between
\shoal\ and independent starts was $+5.0$ percentage points
(95\% interval $+2.4$ to $+7.6$). Relative to score-only reseeding,
the difference was $-0.1$ points (95\% interval $-1.8$ to $+1.5$). The reseeding comparison was exploratory, with CASF-2016
selected for reporting after the results were examined.

\begin{table}[!htbp]
\centering
\caption{\textbf{Reseeding and pose recovery on CASF-2016 at matched GPU time.}
Each strategy contributed 846 trials (282 complexes, three seeds each).
Recovery counts trials in which the first pose (top-1) or any of
the first three poses (top-3) fell within 2~\AA\ of the crystal
pose by symmetry-corrected heavy-atom RMSD. Times are medians per trial.}
\label{tab:reseeding}
\small
\renewcommand{\arraystretch}{1.10}
\begin{tabular*}{.94\linewidth}{@{\extracolsep{\fill}}lrrr@{}}
\toprule
Search strategy & GPU kernel time (ms) & Top-1 recovery & Top-3 recovery \\
\midrule
Independent random starts & 7.85 & 521 (61.6\%) & 627 (74.1\%) \\
Score-only reseeding & 7.88 & 564 (66.7\%) & 667 (78.8\%) \\
\shoal\ with diverse parents & 8.03 & 563 (66.5\%) & 673 (79.6\%) \\
\bottomrule
\end{tabular*}
\end{table}

\FloatBarrier

\Needspace{.22\textheight}
\section{Staged refinement and search allocation}
\label{app:staging}

\begin{figure}[!htbp]
\centering
\includegraphics[width=\textwidth]{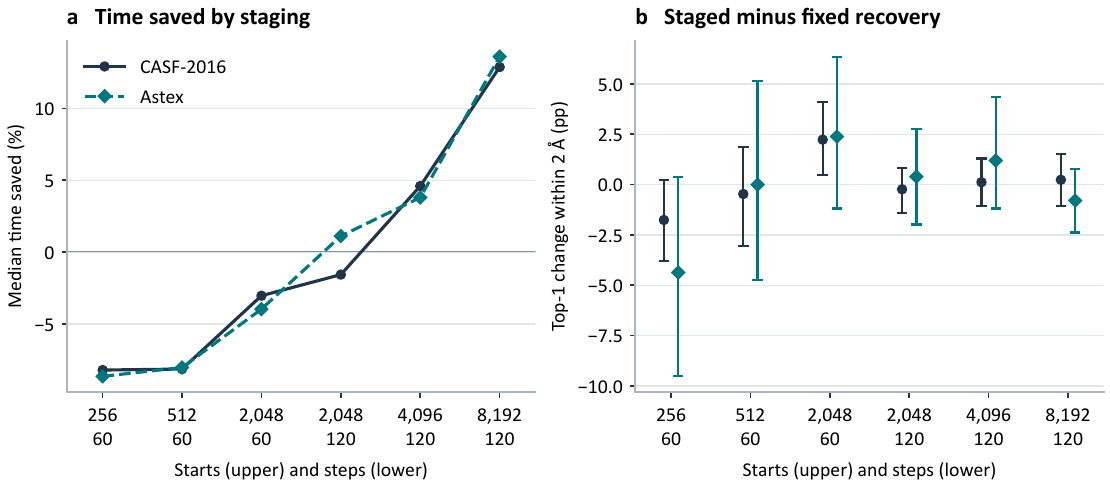}
\shoalfigurestyle
\caption{\textbf{Staged and fixed refinement at matched search budgets.}
Both schedules used the same complexes and seeds.
\textbf{a}, Percentage reduction in median time per ligand with
receptor grids loaded. Negative values indicate longer runs.
\textbf{b}, Paired change in top-1 recovery within 2~\AA, in
percentage points (pp). Error bars show 95\% bootstrap intervals
from resampling protein groups for CASF-2016 and complexes for Astex.}
\label{fig:staged-refinement}
\end{figure}

Staged refinement reduces the number of gradient updates but
requires additional time to select poses for further refinement.
To measure this trade-off, we
compared both schedules with receptor grids loaded across
852 CASF-2016 and 252 Astex trials per setting. The latter
represent 84 dockable complexes. The main Astex analysis also
counts three failures for 1YV3. With 2,048 starts, increasing
fixed refinement from 60 to 120 steps raised median time per
ligand from 13.0 to 15.7~ms on CASF-2016 and from 12.2 to
14.8~ms on Astex. Top-1 recovery rose from 63.8\% to 66.4\%
and from 65.5\% to 67.1\%, respectively.

At 256 starts and 60 steps, staging increased median time by
8.2\% on CASF-2016 and 8.6\% on Astex
(Fig.~\ref{fig:staged-refinement}). Top-three recovery on
CASF-2016 fell by 3.8 percentage points (95\% interval for the
change, $-6.2$ to $-1.5$). At 8,192 starts and 120 steps,
staging reduced median times by 12.9\% and 13.6\%, respectively.
Top-1 recovery changed by $+0.2$ percentage points on CASF-2016
(95\% interval, $-1.1$ to $+1.5$) and $-0.8$ points on Astex
(95\% interval, $-2.4$ to $+0.8$).

With 2,048 starts and 120 steps, automatic staging selected
two-pass refinement on all three DUD-E subsets (11,106 ligands).
This reduced wall time by 13.8--17.6\% and peak GPU memory by
20--24~MiB (Table~\ref{tab:staging-screening}). The largest
absolute changes in ROC-AUC and BEDROC were 0.008 and 0.005,
respectively. EF$_{1\%}$ fell for ADRB2 and rose for CDK2 and THRB.

\begin{table}[!htbp]
\centering
\caption{\textbf{End-to-end screening with fixed and automatic staging.}
Arrows run from fixed refinement to automatic staging.
Wall time is the median of two runs per configuration.
Peak memory is the highest device-memory sample across the two runs.
Each run produced a pose for every ligand. BEDROC uses $\alpha=20$.}
\label{tab:staging-screening}
\small
\setlength{\tabcolsep}{6pt}
\begin{tabular}{@{}lrrrrrr@{}}
\toprule
Target & Ligands & Wall time (s) & Peak memory (MiB) & ROC-AUC & BEDROC & EF$_{1\%}$ \\
\midrule
ADRB2 & 3{,}447 & 47.78 $\to$ 40.83 & 396 $\to$ 374 & 0.745 $\to$ 0.743 & 0.367 $\to$ 0.362 & 3.40 $\to$ 2.95 \\
CDK2 & 3{,}798 & 48.10 $\to$ 41.44 & 392 $\to$ 372 & 0.709 $\to$ 0.713 & 0.555 $\to$ 0.559 & 3.88 $\to$ 4.01 \\
THRB & 3{,}861 & 56.93 $\to$ 46.91 & 402 $\to$ 378 & 0.729 $\to$ 0.737 & 0.426 $\to$ 0.429 & 0.92 $\to$ 1.15 \\
\bottomrule
\end{tabular}
\end{table}

\newcommand{\AllocationRedockingRows}{
256 & 60 & 54.8 $\to$ 56.2 & 10.2 $\to$ 10.6 & 58.3 $\to$ 57.9 & 10.0 $\to$ 10.4 \\
512 & 60 & 60.6 $\to$ 61.9 & 10.9 $\to$ 11.3 & 64.7 $\to$ 63.1 & 10.7 $\to$ 11.1 \\
2{,}048 & 60 & 66.1 $\to$ 64.2 & 12.9 $\to$ 13.5 & 67.9 $\to$ 68.3 & 12.9 $\to$ 13.3 \\
2{,}048 & 120 & 66.2 $\to$ 65.7 & 15.3 $\to$ 15.8 & 67.5 $\to$ 67.1 & 14.9 $\to$ 15.3 \\
8{,}192 & 120 & 67.7 $\to$ 67.7 & 27.3 $\to$ 28.2 & 67.9 $\to$ 67.9 & 27.0 $\to$ 27.8 \\
}
\newcommand{\AllocationScreeningRows}{
ADRB2 & 3.18 & 17.40 & 3.40 & 44.59 & 3.18 & 29.48 & 3.18 & 29.85 \\
CDK2 & 4.01 & 17.23 & 3.88 & 43.29 & 3.88 & 29.95 & 3.88 & 30.43 \\
THRB & 0.46 & 18.85 & 0.92 & 52.78 & 0.57 & 32.40 & 0.57 & 32.75 \\
}
\newcommand{\CasfAllocationChange}{$-0.5$}
\newcommand{\CasfAllocationInterval}{$-1.8$ to $+0.8$}
\newcommand{\AstexAllocationChange}{$-0.4$}
\newcommand{\AstexAllocationInterval}{$-2.0$ to $+1.2$}

We also tested whether late score improvement could help choose which
poses to continue during staged refinement and which ligands to
advance in a two-pass screen. With receptor grids already loaded,
progress-aware staging increased median docking time by 2.7--4.5\%
relative to standard staging across five redocking budgets and
both datasets
(Table~\ref{tab:search-allocation}(a) in Appendix~\ref{app:allocation}).
At 2,048 starts and 120 steps, the changes in top-1 recovery were \CasfAllocationChange\
percentage points on CASF-2016 (95\% paired interval,
\CasfAllocationInterval) and \AstexAllocationChange\
points on Astex (95\% paired interval, \AstexAllocationInterval). At 8,192 starts and 120 steps,
top-1 recovery was unchanged on both datasets.

In the three DUD-E subsets, advancing 15\% of ligands by first-pass score reduced wall time by 31--39\% relative to running the deep search on every ligand (Table~\ref{tab:search-allocation}(b)). The progress-aware shortlist replaced 23--33 ligands per target relative to the score-only shortlist. Both policies yielded the same EF$_{1\%}$ on all three targets.

\FloatBarrier

\section{Screening time, processor energy and cloud costs}
\label{sec:screening-cost}

For a single GPU processing $r$ ligands per second, a screen
of $N$ prepared ligands requires $H=N/(3600r)$ GPU-hours.
With $G$ identical GPUs sustaining that rate, elapsed time
falls to $H/G$ hours. For a single CPU core the same calculation
gives core-hours. We use the measured time and an explicit
power model to estimate energy (Fig.~\ref{fig:billion}a).
Cloud charges are a separate projection, $pH$, where $p$ is
the hourly price of a single-GPU VM including the host.
These projections exclude ligand preparation, storage charges
and data transfer fees. For the full-library screen against
2BM2 (Fig.~\ref{fig:screening-performance}a), we used Google Cloud Spot
list prices for Iowa (\texttt{us-central1}) on 21 November
2026~\cite{googlecloudspot2026}.
\begin{table}[!ht]
\centering
\caption{\textbf{Projected GPU-hours and Spot charges for a billion dockings against 2BM2.}
Single-GPU rates are for the \shoal\ high-throughput search
(2,048 starts, 120 steps) and Uni-Dock fast (exhaustiveness 128, 20 steps). Prices are for Iowa
(\texttt{us-central1}) on 21 November 2026. The hourly rate covers
one GPU plus its host VM. The T4 uses \texttt{n1-standard-8}
with an attached GPU. The L4 and A100 use \texttt{g2-standard-8}
and \texttt{a2-highgpu-1g}, respectively. All prices are in US dollars.}
\label{tab:screening-cost}
\small
\setlength{\tabcolsep}{9pt}
\begin{tabular}{@{}lrrrrr@{}}
\toprule
& & \multicolumn{2}{c}{GPU-hours} & \multicolumn{2}{c}{Compute charge (US\$)} \\
\cmidrule(lr){3-4}\cmidrule(l){5-6}
GPU & Rate (US\$/h) & \shoal & Uni-Dock fast & \shoal & Uni-Dock fast \\
\midrule
T4 & 0.391970 & 2,884 & 17,398 & 1,130 & 6,820 \\
L4 & 0.510832 & 1,018 & 5,964 & 520 & 3,046 \\
A100 & 2.078625 & 558 & 5,676 & 1,160 & 11,798 \\
\bottomrule
\end{tabular}
\end{table}

At 2,048 starts and 120 steps, \shoal\ required 82.9--90.2\%
fewer GPU-hours than Uni-Dock fast across the three GPU models
(Table~\ref{tab:screening-cost}). The A100 required the fewest
GPU-hours, whereas the L4 had the lowest projected charge.
On the T4, an additional 10--20\% of billable time for provisioning
and interruptions would raise the estimate to US\$1,244--1,357.
At 256 starts and 60 steps, one L4 processed 2,018.8 ligands per
second (Fig.~\ref{fig:screening-performance}a), equivalent to
138~GPU-hours and US\$70 per billion inputs.

For the 60-step comparison (Table~\ref{tab:spot-worker-concurrency}), we screened
a separate set of 10,000 prepared ZINC ligands against 2BM2 using \shoal\ v1.2.0 at
1,024 starts and v1.1.1 at the other budgets. Each VM had one T4
(\texttt{n1-standard-8}), L4 (\texttt{g2-standard-8}), A100
(\texttt{a2-highgpu-1g}) or RTX PRO 6000 Blackwell (\texttt{g4-standard-48}).
For each GPU and budget, we tested high-throughput search with checkpointing
at 1--20 streams and batch caps of 16, 32 and 64 ligands. At 2,048 starts
on the T4, memory limited the largest batches to 16 streams.
We timed the first 2,048 ligands at 512 starts and the first 1,024 otherwise.
After two retests of the three fastest layouts, we selected the layout with the lowest median
time and screened all 10,000 ligands five times in fresh processes on the
same VM. At 256 and 512 starts, we paired each run with a standard search
without stream overlap (batch cap 32), alternating the order.

At all four budgets the RTX PRO~6000 gave the shortest projected
runtime and the L4 the lowest charge. At 512 starts, a billion
inputs would require 49.3~GPU-hours on the RTX PRO~6000 and
185~GPU-hours on the L4. On 100 identical GPUs, these times
correspond to 29.6 and 111~min, respectively. The L4 estimate
of US\$95 for 2BM2 differs from the three-target estimate of
US\$92 because the screens used different inputs and timings.

\textbf{Processor energy model.}
For each protocol we multiplied the projected time $H$ in hours
by a reference power $P$ in watts to estimate $PH/1000$~kWh per
billion inputs. Following the per-core allocation approach of
Green Algorithms~\cite{lannelongue2021green}, we divided the
Intel Core i9-13900K's 125~W base power across 24 physical
cores~\cite{intel13900k}. This accounting convention assigns
5.21~W to one CPU job. It gives the same weight to performance
and efficiency cores even though our jobs used performance
cores. Allocating the same power to the eight performance cores
alone would triple every CPU estimate, taking pyDOCK from
438 to 1,313~kWh, for example.

To set the L4 reference power, we analyzed 40 separate
\shoal\ runs on two single-L4 VMs with 10,000 prepared ligands per
run, 512 starts, 60 steps, five streams and a batch cap of 64.
The runs covered two ligand sets and two checkpoint formats,
with eight runs against 2BM2 and 16 each against 1IEP and 7RPZ.
We integrated \texttt{nvidia-smi} board-power samples at approximately
250~ms intervals by the trapezoidal rule, interpolating at process
launch and exit. Total energy of 16.31~kJ over 251.71~s gave a
time-weighted mean of 64.8~W. The 400,000 dockings in this
calibration used 40.8~mJ of board energy per input. We used
65~W for all seven L4
protocols in Fig.~\ref{fig:billion}a. This common reference
isolates differences in elapsed time. The comparison runs
did not record engine-specific power.

\begin{table}[!htbp]
\centering
\caption{\textbf{Measured throughput and projected GPU-hours, elapsed time and charges for a billion inputs.}
Each trial used one process to screen 10,000 ligands against 2BM2 at 60 steps. Layout gives the number of CUDA streams
(S) or the control without stream overlap (1P), followed by the batch cap.
A superscript H denotes high-throughput search. Unmarked rows use standard search.
The RTX PRO 6000 ran in \texttt{us-west3} at 1,024 starts and
in \texttt{us-east5} otherwise.
Wall times are means (sample s.d.) of five runs. Throughput
is 50,000 ligands divided by their summed wall time. We sampled
memory and GPU activity every 200~ms. Peak memory covers the
entire run. Mean GPU utilization averages five per-run means
starting at 1~s, giving as few as two samples for the shortest
runs. Projections use unrounded throughput and regional Spot
prices for one GPU and its host VM on 29 December
2026~\cite{googlecloudspot2026}.}
\label{tab:spot-worker-concurrency}
\small
\setlength{\tabcolsep}{2.6pt}
\renewcommand{\arraystretch}{0.97}

\begin{tabular*}{\linewidth}{@{\extracolsep{\fill}}lrrrrrrrrrr@{}}
\toprule
 & & & \multicolumn{4}{c}{Measured per GPU} & & \multicolumn{3}{c}{One billion inputs} \\
\cmidrule(lr){4-7}\cmidrule(l){9-11}
\shortstack[l]{GPU and\\region} & Starts & \shortstack{Layout\\and cap}
 & \shortstack{Time (s)\\mean (s.d.)} & \shortstack{Ligands\\per s}
 & \shortstack{GPU use\\(\%)} & \shortstack{VRAM\\(MiB)}
 & \shortstack{Spot rate\\(US\$/VM-h)}
 & \shortstack{GPU-\\hours} & \shortstack{100 GPUs\\(h)} & \shortstack{Cost\\(US\$)} \\
\midrule
T4 & 256 & 1P/32 & 57.12 (1.63) & 175.1 & 41.5 & 159 & 0.423780 & 1,586.6 & 15.87 & 672 \\
\texttt{us-central1} & 256\textsuperscript{H} & 4S/32 & 11.00 (0.06) & 908.9 & 97.3 & 211 & 0.423780 & 305.6 & 3.06 & 130 \\
 & 512 & 1P/32 & 78.94 (1.42) & 126.7 & 54.7 & 175 & 0.423780 & 2,192.7 & 21.93 & 929 \\
 & 512\textsuperscript{H} & 2S/16 & 19.35 (0.68) & 516.7 & 97.7 & 195 & 0.423780 & 537.6 & 5.38 & 228 \\
 & 1,024\textsuperscript{H} & 2S/32 & 30.86 (0.12) & 324.0 & 98.1 & 275 & 0.423780 & 857.3 & 8.57 & 363 \\
 & 2,048\textsuperscript{H} & 2S/16 & 63.87 (0.11) & 156.6 & 99.5 & 281 & 0.423780 & 1,774.2 & 17.74 & 752 \\
\addlinespace[4pt]
L4 & 256 & 1P/32 & 43.06 (0.89) & 232.2 & 22.0 & 248 & 0.510832 & 1,196.1 & 11.96 & 611 \\
\texttt{us-west1} & 256\textsuperscript{H} & 3S/64 & 4.45 (0.03) & 2,245.1 & 88.6 & 348 & 0.510832 & 123.7 & 1.24 & 63 \\
 & 512 & 1P/32 & 51.50 (0.48) & 194.2 & 31.2 & 264 & 0.510832 & 1,430.6 & 14.31 & 731 \\
 & 512\textsuperscript{H} & 5S/32 & 6.66 (0.03) & 1,501.5 & 93.2 & 408 & 0.510832 & 185.0 & 1.85 & 95 \\
 & 1,024\textsuperscript{H} & 6S/32 & 10.68 (0.02) & 936.3 & 96.3 & 536 & 0.510832 & 296.7 & 2.97 & 152 \\
 & 2,048\textsuperscript{H} & 4S/16 & 19.11 (0.05) & 523.3 & 97.2 & 458 & 0.510832 & 530.8 & 5.31 & 271 \\
\addlinespace[4pt]
A100 & 256 & 1P/32 & 42.80 (0.41) & 233.6 & 23.6 & 482 & 2.204010 & 1,189.0 & 11.89 & 2,620 \\
\texttt{us-central1} & 256\textsuperscript{H} & 2S/64 & 3.45 (0.03) & 2,896.9 & 75.7 & 530 & 2.204010 & 95.9 & 0.96 & 211 \\
 & 512 & 1P/32 & 48.97 (0.22) & 204.2 & 28.2 & 498 & 2.204010 & 1,360.2 & 13.60 & 2,998 \\
 & 512\textsuperscript{H} & 7S/64 & 4.12 (0.06) & 2,425.2 & 92.4 & 838 & 2.204010 & 114.5 & 1.15 & 252 \\
 & 1,024\textsuperscript{H} & 9S/64 & 6.30 (0.03) & 1,587.5 & 94.0 & 1,374 & 2.204010 & 175.0 & 1.75 & 386 \\
 & 2,048\textsuperscript{H} & 7S/64 & 10.88 (0.02) & 919.0 & 96.9 & 1,766 & 2.204010 & 302.3 & 3.02 & 666 \\
\addlinespace[4pt]
RTX PRO 6000 & 256 & 1P/32 & 16.13 (0.25) & 620.0 & 32.1 & 613 & 2.434800 & 448.0 & 4.48 & 1,091 \\
\texttt{us-east5} & 256\textsuperscript{H} & 2S/64 & 1.55 (0.03) & 6,467.7 & 77.6 & 663 & 2.434800 & 42.9 & 0.43 & 105 \\
 & 512 & 1P/32 & 19.28 (0.24) & 518.7 & 39.1 & 629 & 2.434800 & 535.6 & 5.36 & 1,304 \\
 & 512\textsuperscript{H} & 7S/64 & 1.78 (0.02) & 5,629.7 & 83.0 & 967 & 2.434800 & 49.3 & 0.49 & 120 \\
\texttt{us-west3} & 1,024\textsuperscript{H} & 15S/32 & 2.82 ($<0.01$) & 3,548.6 & 87.8 & 1,435 & 2.224080 & 78.3 & 0.78 & 174 \\
\texttt{us-east5} & 2,048\textsuperscript{H} & 10S/16 & 4.87 ($<0.01$) & 2,052.9 & 97.0 & 1,183 & 2.434800 & 135.3 & 1.35 & 329 \\
\bottomrule
\end{tabular*}
\end{table}

\FloatBarrier
\phantomsection
\label{sec:day-challenge}
\textbf{Criteria for the billion-in-a-day challenge.}
The goal is to screen one billion prepared compounds against
a specified receptor on a single NVIDIA L4 within 24~h.
Each input must receive a score and an individually optimized
three-dimensional pose. Failures and compounds with only a
preliminary score remain in the denominator. Coverage must
reach 100\%. The required sustained throughput is
$10^9/86{,}400 \simeq 11{,}574$ completed dockings per second.
At 65~W, 24~h corresponds to 1.56~kWh of board energy.
The time limit applies regardless of actual power draw.

Time runs from first process launch to last exit and includes
all input, grid construction, search and writing of poses and
scores. Report the host configuration, inputs, settings,
completed poses and elapsed time, with one-time ligand preparation
and indexing reported separately. Only a complete run establishes
that the goal has been met. Projections from smaller screens
assume sustained throughput.

Use the same search settings for timing, ranking and redocking.
Mean ROC-AUC must reach at least 0.624 across the six DUD-E
targets in Appendix~\ref{sec:pydock}, weighting targets equally
and tying unscored compounds for last place. Compare top-ranked
pose recovery within 2~\AA\ of the crystal pose by symmetry-corrected
heavy-atom RMSD with \shoal's 512/60 high-throughput reference
rates of 61.4\% on CASF-2016 and 65.9\% on Astex
(Table~\ref{tab:redocking-detail}(B)).
\clearpage
\textbf{Local comparison of docking engines.}
We sampled 1,000 distinct ligand records without replacement from the
10,000 prepared ZINC250k ligands (random seed 20261229). Each run screened
all 1,000 inputs. Every program used the same
compound identifiers and the same binding site in 2BM2. We removed
waters and bound ligands. The Vina-family searches used the same
PDBQT files and a 25~\AA\ cube centered at $(40.415,110.986,82.673)$~\AA.
The UCSF programs used matching spheres at the corresponding site.

\begin{table}[!htbp]
\centering
\caption{\textbf{Screening time and modeled energy per billion inputs.}
\textbf{A}, The 13 protocols in Fig.~\ref{fig:billion}a, ordered by
estimated processor energy. CPU times are medians (ranges) of three
1,000-ligand screens on one Intel Core i9-13900K performance core.
L4 times cover three 10,000-ligand screens (Fig.~\ref{fig:frontier}).
Coverage counts scored inputs or poses per CPU screen and usable top
poses across the L4 screens. Hours are CPU core-hours or GPU-hours.
Energy assumes $125/24$~W per core or 65~W per L4 board.
Illustrative prices are US\$0.01 per core-hour and
US\$0.510832 per L4 VM-hour including the host.
\textbf{B}, Additional workstation tests on one RTX~4090 at
US\$0.50 per GPU-hour including the host. All projections use
unrounded times and count every submitted input. $E$ denotes exhaustiveness.}
\label{tab:pricing-history}
\small
\renewcommand{\arraystretch}{1.08}
\setlength{\tabcolsep}{2.3pt}
\begin{tabular*}{\linewidth}{@{\extracolsep{\fill}}lllrrrrr@{}}
\toprule
\multicolumn{5}{@{}l}{\textbf{A. CPU and L4 benchmarks}} & \multicolumn{3}{c}{Per billion inputs}\\
\cmidrule(l){6-8}
Protocol & Device & Settings & Coverage & ms/input & Hours & kWh & US\$\\
\midrule
\shoal & L4 & 512 starts, 60 steps & 30,000 & 0.645 & 179 & 11.7 & 92 \\
Uni-Dock fast & L4 & $E=128$, 20 steps & 29,997 & 22.11 & 6,141 & 399 & 3,137 \\
pyDOCK 0.9.0~\cite{mawaldi2026pydock} & CPU & Numba, DB2 & 995 & 303 (291--323) & 84,048 & 438 & 840 \\
DOCK 6.13.1 & CPU & Hier., 1,000 orient. & 992 & 471 (458--474) & 130,789 & 681 & 1,310 \\
DOCK 3.8~\cite{tingle2023cloud} & CPU & Fortran, DB2 & 995 & 771 (754--797) & 214,287 & 1,120 & 2,140 \\
DOCK 6.13.1~\cite{balius2024dock6} & CPU & A\&G, 50 orient. & 999 & 1,570 (1,564--1,577) & 436,190 & 2,270 & 4,360 \\
QuickVina 2.1~\cite{alhossary2015quickvina2} & CPU & $E=1$, single & 1,000 & 2,234 (2,194--2,288) & 620,524 & 3,230 & 6,210 \\
AutoDock Vina 1.2.7~\cite{eberhardt2021vina12} & CPU & $E=1$, batch & 1,000 & 2,948 (2,888--3,038) & 818,874 & 4,260 & 8,190 \\
AutoDock-GPU & L4 & Fig.~\ref{fig:frontier} & 30,000 & 561.62 & 156,006 & 10,100 & 79,693 \\
Vina-GPU 2.1 & L4 & Fig.~\ref{fig:frontier} & 30,000 & 561.68 & 156,021 & 10,100 & 79,701 \\
Vina-GPU+ & L4 & Fig.~\ref{fig:frontier} & 30,000 & 568.05 & 157,792 & 10,300 & 80,605 \\
Vina-CUDA & L4 & Fig.~\ref{fig:frontier} & 30,000 & 984.16 & 273,379 & 17,800 & 139,651 \\
QuickVina2-GPU & L4 & Fig.~\ref{fig:frontier} & 29,999 & 2,126.28 & 590,633 & 38,400 & 301,714 \\
\bottomrule
\end{tabular*}

\smallskip
\begin{tabular*}{\linewidth}{@{\extracolsep{\fill}}llrrrr@{}}
\toprule
\multicolumn{4}{@{}l}{\textbf{B. Additional RTX 4090 timings}} & \multicolumn{2}{c}{Per billion inputs}\\
\cmidrule(l){5-6}
Protocol & Settings & Coverage & ms/input & GPU-hours & US\$\\
\midrule
QuickVina2-GPU~\cite{quickvina2gpu2022software} & 1,000 lanes, single & 1,000 & 1,654 (1,494--1,671) & 459,350 & 230,000 \\
Vina-GPU 2.2~\cite{ding2023vinagpu20} & 8,000 lanes, batch & 1,000 & 360 (326--388) & 99,974 & 50,000 \\
Uni-Dock 1.2.0~\cite{yu2023unidock} & Fast, $E=128$, 20 steps & 999 & 20.0 (19.3--20.6) & 5,546 & 2,770 \\
\shoal\ 1.2.0 & CUDA, 512 starts, 60 steps & 1,000 & 1.10 (1.06--1.19) & 305 & 152 \\
\bottomrule
\end{tabular*}
\end{table}
DOCK~3.8, pyDOCK and hierarchical DOCK~6 used 2,510 DB2 conformer
records for the 1,000 inputs, generated from SMILES with the pyDOCK
ligand builder (\texttt{--as-is})~\cite{mawaldi2026pydock,lam2026molsanitizer}.
We timed all records and counted each compound once. Both pyDOCK
backends used the same grids and 1,000 starting placements per
record. For DOCK~6 anchor-and-grow we used Meeko, RDKit and Open
Babel~\cite{santosmartins2025meeko,rdkitsoftware,oboyle2011openbabel}
to generate MOL2 files. Both DOCK~6 protocols used 0.5~\AA\ grids.

On Windows, one GPU job could overlap with up to seven CPU jobs,
each on a separate performance core with one hardware thread.
Each pass processed all 1,000 ligands in one invocation where supported.
For QuickVina~2 and QuickVina2-GPU we summed 1,000 serial launches.
Vina-family programs used seed 42 and returned one pose per successful
input. Both OpenCL programs selected search depth automatically.
\shoal\ used eight CUDA streams and a batch cap of 64.

We ran each protocol three times, except for \shoal\ and Uni-Dock
fast, which we ran four times each in alternating order. We divided
each protocol's median wall time by 1,000 to obtain the time per input.
GPU Monte Carlo search accounted for 507~s of the 1,654~s median
QuickVina2-GPU screen. Hierarchical DOCK~6 ran 3.3 times as fast as
anchor-and-grow (A\&G)~\cite{balius2024dock6}. DOCK~3.8 and pyDOCK
took 771 and 303~ms per input. Figure~\ref{fig:pydock}c in
Appendix~\ref{sec:pydock} compares 32-thread pyDOCK with \shoal\
on an RTX~4090.

For each L4 protocol, we divided 30,000 inputs by the sum of three
target times. For \shoal, the medians of two runs per target after
tuning summed to 19.36~s. Figure~\ref{fig:frontier} counts usable poses per second.
Figure~\ref{fig:billion} counts all inputs. We used the \texttt{us-west1}
L4 rate in Table~\ref{tab:spot-worker-concurrency}.

\textbf{Sensitivity to power assumptions.} Assigning 20~W to Uni-Dock fast would reduce
its estimate from 399 to 123~kWh. Assigning the L4's rated
72~W~\cite{nvidial4brief} to \shoal\ would increase its estimate
from 11.7 to 12.9~kWh. These scenarios illustrate the effect
of the power assumptions on the estimates. The step curve in
Fig.~\ref{fig:billion}a depends on the reference powers and the
protocols included. Years indicate studies or software releases.
The CPU and GPU screens differed in size and target composition.
Estimates cover the assigned CPU core or GPU board only,
excluding the GPU host, system memory, storage and cooling.
A whole-system comparison would require metering each
machine over the same input-to-output interval~\cite{tschand2025power}.

For Fig.~\ref{fig:billion}b we calculated the mean and sample standard deviation
of the six target ROC-AUCs in Appendix~\ref{sec:pydock}, weighting targets equally.
A protocol lies on the Pareto frontier if no other protocol matches or exceeds both its
throughput and its mean ROC-AUC while improving at least one. We used unrounded point estimates
to identify the frontier. Error bars describe variation across targets.

\FloatBarrier

\Needspace{12\baselineskip}
\section{Operating guidance}
\label{app:operating-guidance}

Table~\ref{tab:settings} separates the controls that change the
search from those that govern execution and file handling.
The command-line interface defaults to standard search on
OpenCL. On CUDA, \shoal\ selects high-throughput search
automatically for eligible screens. Use \texttt{--standard}
to force standard search or \texttt{--throughput} to require
an eligible high-throughput configuration.

\begin{table}[!htbp]
\centering
\caption{\textbf{Search and execution options in \shoal v1.4.0.}
Paired defaults list conventional execution first and automatic
high-throughput CUDA screening second. Figure~\ref{fig:main}b
illustrates standard search with 512 starts. Section~\ref{sec:architecture}
compares the two modes at this search budget.}
\label{tab:settings}
\small
\newcommand{\optlabel}[1]{\parbox[t]{.222\textwidth}{\raggedright #1}}
\newcommand{\controlrole}[1]{\parbox[t]{.203\textwidth}{\raggedright #1}}
\newcommand{\controlevidence}[1]{\parbox[t]{.399\textwidth}{\raggedright #1}}
\begin{tabular}{@{}l@{\quad}l@{\quad}l@{\quad}l@{}}
\toprule
Option & Default & What it controls & Evidence and guidance \\
\midrule
\multicolumn{4}{@{}l}{\textbf{Search and output}}\\[2pt]
\optlabel{\texttt{--standard}, \texttt{--throughput}} & Auto & \controlrole{Search mode.} & \controlevidence{Force standard search or require high-throughput search for an eligible screen.} \\\addlinespace[3.0pt]
\optlabel{\texttt{--num-modes}} & 9 & \controlrole{Maximum poses returned per ligand.} & \controlevidence{Request one pose for high-throughput CUDA screening. Multiple poses require standard search.} \\\addlinespace[3.0pt]
\optlabel{\texttt{--starts}} & 2{,}048 & \controlrole{Initial population and reseeding budget.} & \controlevidence{At 2,048 starts and 120 steps, top-1 recovery was 66.4\% on CASF-2016 and 66.3\% on Astex.} \\\addlinespace[3.0pt]
\optlabel{\texttt{--steps}} & 60 & \controlrole{Grid updates per refinement pass.} & \controlevidence{In the fixed-refinement trials of Appendix~\ref{app:staging}, increasing from 60 to 120 steps at 2,048 starts improved recovery on both datasets and took about one fifth longer.} \\\addlinespace[3.0pt]
\optlabel{\texttt{--rounds}} & 3 & \controlrole{Reseeding rounds.} & \controlevidence{The initial pass precedes these rounds.} \\\addlinespace[3.0pt]
\optlabel{\texttt{--finalists}} & 48 & \controlrole{Parent and finalist cap.} & \controlevidence{Applies at each reseeding round and before final refinement.} \\\addlinespace[3.0pt]
\optlabel{\texttt{--refine-steps}} & 54 & \controlrole{Final updates per pose.} & \controlevidence{This budget is separate from grid refinement.} \\\addlinespace[3.0pt]
\optlabel{\texttt{--staged}, \texttt{--auto-stage}} & Off & \controlrole{Two-pass refinement.} & \controlevidence{Force staging or let the first batch determine the choice. High-throughput search uses fixed refinement.} \\\addlinespace[3.0pt]
\optlabel{\texttt{--seed}} & 42 & \controlrole{Random draws.} & \controlevidence{Record the seed and search mode for repeat runs.} \\\addlinespace[3.0pt]
\optlabel{\texttt{--scoring}} & \texttt{vina} & \controlrole{Scoring function.} & \controlevidence{Table~\ref{tab:scoring-options} lists the options for rigid and flexible docking.} \\\addlinespace[3.0pt]
\optlabel{\texttt{--flex}} & Off & \controlrole{Movable side chains.} & \controlevidence{Supply a flexible-residue PDBQT file paired with the fixed receptor. This uses standard search.} \\\addlinespace[3.0pt]
\optlabel{\texttt{--spacing}} & 0.375~\AA & \controlrole{Grid spacing.} & \controlevidence{Finer grids require more memory.} \\\addlinespace[3.0pt]
\midrule
\multicolumn{4}{@{}l}{\textbf{GPU execution}}\\[2pt]
\optlabel{\texttt{--backend}} & \texttt{opencl} & \controlrole{GPU backend.} & \controlevidence{Select CUDA explicitly for automatic high-throughput screening on compatible NVIDIA GPUs.} \\\addlinespace[3.0pt]
\optlabel{\texttt{--workers}} & 7 or 1 & \controlrole{Processes per GPU.} & \controlevidence{Multiple streams run inside one process.} \\\addlinespace[3.0pt]
\optlabel{\texttt{--streams}} & Auto & \controlrole{CUDA streams or OpenCL queues.} & \controlevidence{Use 1--20 streams or queues, or 0 for conventional execution. Tune for the target GPU and workload.} \\\addlinespace[3.0pt]
\optlabel{\texttt{--batch}} & 16 or 32 & \controlrole{Active ligand cap.} & \controlevidence{Applies per worker or per stream. Larger caps require more memory.} \\\addlinespace[3.0pt]
\optlabel{\texttt{--warp-reduce}} & Off or on & \controlrole{NVIDIA warp reduction.} & \controlevidence{Enabled by automatic CUDA scheduling. Set explicitly when specifying CUDA streams.} \\\addlinespace[3.0pt]
\optlabel{\texttt{--share-receptor-maps}} & Auto & \controlrole{Grid sharing.} & \controlevidence{Compatible OpenCL workers on NVIDIA GPUs can reuse a single set of receptor grids.} \\\addlinespace[3.0pt]
\optlabel{\texttt{--no-shapes}, \texttt{--no-sort-batches}} & Off & \controlrole{Kernel sizing and batch grouping.} & \controlevidence{The first forces full-size kernels. The second preserves input order. Leave both flags unset for streamed searches.} \\\addlinespace[3.0pt]
\midrule
\multicolumn{4}{@{}l}{\textbf{Library input, storage and recovery}}\\[2pt]
\optlabel{\texttt{--ligand-dir}, \texttt{--ligand-index}} & None & \controlrole{Prepared ligand input.} & \controlevidence{A directory is indexed automatically. A user-supplied path list requires standard search.} \\\addlinespace[3.0pt]
\optlabel{\texttt{--local-scratch}, \texttt{--ligand-archive}} & Off & \controlrole{Node-local staging.} & \controlevidence{Stage a directory or a flat ZIP of prepared ligands on local storage for a CUDA high-throughput screen.} \\\addlinespace[3.0pt]
\optlabel{\texttt{--scratch-chunk-size}} & 10{,}000 & \controlrole{Ligands per output archive.} & \controlevidence{Controls the transfer interval independently of the GPU batch size.} \\\addlinespace[3.0pt]
\optlabel{\texttt{--resume}} & Off & \controlrole{Checkpoint recovery.} & \controlevidence{Resume a high-throughput screen with the same inputs, executable, settings and output directory.} \\\addlinespace[3.0pt]
\bottomrule
\end{tabular}
\end{table}

Record the release (\texttt{--version}) and choose a GPU
(\texttt{--device}) from \texttt{--list-devices} for the selected
backend. For a single docking, supply PDBQT files for
\texttt{--receptor} and \texttt{--ligand}, specify the search
box with \texttt{--config} or with \texttt{--center} and
\texttt{--size}, and set the output file with \texttt{--out}.
For redocking, we used standard search with fixed refinement
and up to nine output poses. Figure~\ref{fig:qv-guide} compares
search budgets with QuickVina at two exhaustiveness settings.
The comparisons concern top-ranked pose recovery on the two
redocking datasets.

For library screening, a fixed receptor and search box let
successive batches reuse the same grids. Both DUD-E screens
used a batch cap of 32 ligands. In the ZINC250k sweep, we
selected the cap for each GPU and search budget. Larger batches
do not always improve throughput. In a separate test, a single
conventional CUDA process on Linux screened 10,000 ligands
against 2BM2 with 2,048 starts, 120 fixed steps and caps of
32, 64 and 128 ligands. Increasing the cap from 32 to 128
raised peak memory use on all three GPUs. Wall time rose by
3.2\% on the T4 and 4.4\% on the L4 and fell by 0.7\% on
the A100. Each cap was tested once on the T4 and L4 and twice
on the A100, for which we report the median.

For a rapid first pass on 2BM2, we used one CUDA process,
512 starts, 60 steps and warp reduction (Sec.~\ref{sec:gpu-portability}).
At 2,048 starts and 120 steps, we used high-throughput search
for the 2BM2 sweep and standard search for the comparison with
Uni-Dock detailed on DUD-E. Both used fixed refinement. Automatic
staging shortened runs on three DUD-E subsets, but the effect
on enrichment varied by target (Appendix~\ref{app:staging}).
Test enrichment on known binders and decoys before selecting a
budget. Record the batch cap because the first batch can affect
automatic staging.

Conventional execution defaults to seven workers and a batch
cap of 16. On Windows and Linux x86-64 with the native helper,
\shoal\ automatically selects high-throughput screening on CUDA for
a directory of ligands screened against a rigid receptor with
one requested pose per ligand, default Vina weights,
fixed refinement, three rounds, 48 finalists and 54 final steps.
Supported budgets are 128, 256, 512, 1,024 or 2,048 starts at 60 steps
and 2,048 or 8,192 starts at 120 steps. This mode defaults to one
worker and a batch cap of 32. At this cap, \shoal\ uses three
streams for up to 2,048 starts and one stream for 8,192 starts.
Flexible-receptor and multiple-pose jobs use standard search.
When the stream count is set explicitly, the batch cap defaults
to 64 if omitted.

For the standard search,
\texttt{autotune} with \texttt{--standard} and \texttt{--tune-streams}
compares streaming and conventional execution against a
single-worker reference. The \texttt{--worker-counts} option
chooses the process counts to test. Use \texttt{--no-tune-streams}
to test conventional workers alone.
For the high-throughput search, \texttt{autotune} with
\texttt{--throughput} tests one to twenty CUDA streams at batch caps
of 16, 32 and 64. The default sample is 2,048 ligands. Testing
all 60 combinations requires at least 1,280 distinct ligands to
fill 20 streams of 64 ligands each. Use \texttt{--sample-size},
\texttt{--stream-counts} and \texttt{--batch-sizes} to adjust
the pilot. The tuner checks scores and poses against the first
successful layout, repeats the three fastest layouts twice
and recommends the one with the highest median throughput.
Apply the recommended settings to the full screen. The optional
\texttt{--report} file records the measurements for reference. Repeat the
pilot when the GPU, receptor, library or search budget changes.
For the seven-engine comparison we selected the stream count
and batch cap separately for each target--GPU pair
(Table~\ref{tab:backend-comparison}(B)).

\texttt{--ligand-dir} automatically
indexes the prepared ligand paths and refreshes the index when
filenames change. Coordinates remain in the PDBQT files. Standard
screens can redirect the score table with \texttt{--summary} and
replace existing output with \texttt{--overwrite}. The
\texttt{--quiet} flag suppresses per-ligand progress messages.

\FloatBarrier
High-throughput screening requires a new output directory
or a matching checkpoint. On clusters, \texttt{--local-scratch} stages inputs
on the compute node and transfers verified archives to
\texttt{--out-dir}. If the job stops, \texttt{--resume} can reuse
committed batches on surviving local storage. If that storage
is lost, \shoal\ verifies the transferred archives and recomputes
any chunks missing from the output directory.

On compatible NVIDIA GPUs under Windows and Linux, OpenCL
workers share one set of receptor grids by default. The
\texttt{--no-share-receptor-maps} option gives each worker
a private copy. Table~\ref{tab:process-shared-maps} compares
memory use and throughput for both layouts.

\begin{table}[!htbp]
\centering
\caption{\textbf{Sharing receptor grids across seven OpenCL workers.}
Each run screened 10,000 ZINC250k ligands against 2BM2 with
a batch cap of 16 per worker. We report the median throughput
and median of the run-averaged GPU utilization values across
two runs per layout. Peak GPU memory spans the two observed
peaks, sampled every 200~ms on the RTX~4090 and every second
on the L4.}
\label{tab:process-shared-maps}
\small
\setlength{\tabcolsep}{7pt}
\begin{tabular}{@{}llrrr@{}}
\toprule
Search budget & Receptor maps & Ligands~s$^{-1}$ & Peak GPU memory (MiB) & Mean GPU utilization (\%) \\
\midrule
\multicolumn{5}{@{}l}{\textit{RTX~4090, Windows}} \\[2pt]
512 starts, 60 steps & Seven private & 256.0 & 2,572--2,576 & 72.0 \\
 & One shared & 253.5 & 2,444 & 75.1 \\
2,048 starts, 120 steps & Seven private & 139.8 & 2,590--2,592 & 86.8 \\
 & One shared & 133.8 & 2,460--2,470 & 86.2 \\
\midrule
\multicolumn{5}{@{}l}{\textit{L4, Linux}} \\[2pt]
512 starts, 60 steps & Seven private & 246.7 & 1,557--1,561 & 86.1 \\
 & One shared & 243.4 & 1,431--1,433 & 85.0 \\
2,048 starts, 120 steps & Seven private & 91.4 & 1,581--1,589 & 94.8 \\
 & One shared & 91.6 & 1,449--1,453 & 94.3 \\
\bottomrule
\end{tabular}
\end{table}

\FloatBarrier

\begin{table}[!htbp]
\centering
\caption{\textbf{Built-in scoring functions in \shoal.}
All 13 support rigid receptors on OpenCL and CUDA, and ten also allow side chains to move. Each case-sensitive \texttt{--scoring} option links to the corresponding software repository.}
\label{tab:scoring-options}
\small

\setlength{\tabcolsep}{5pt}
\renewcommand{\arraystretch}{1.16}
\newcommand{\scoredesc}[1]{\parbox[t]{0.676\linewidth}{\raggedright #1}}
\begin{tabular}{@{}llc@{}}
\toprule
Option & Scoring model and distinguishing features & Flexible side chains \\
\midrule
\href{https://github.com/forlilab/AutoDock-Vina/blob/v1.2.7/src/lib/scoring_function.h}{\texttt{vina}} & \scoredesc{AutoDock Vina (default). Combines steric, hydrophobic and hydrogen-bond interactions with a ligand flexibility penalty~\cite{trott2010vina,eberhardt2021vina12}.} & Yes \\[3pt]
\href{https://github.com/sontungngo/mvina}{\texttt{mvina}} & \scoredesc{mVina. Adjusts the weights of the Vina interaction terms and the penalty for rotatable bonds~\cite{pham2022mvina}.} & Yes \\[3pt]
\href{https://github.com/forlilab/AutoDock-Vina/blob/v1.2.7/src/lib/scoring_function.h}{\texttt{vinardo}} & \scoredesc{Vinardo with the atom types and radii used in AutoDock Vina~\cite{quiroga2016vinardo,eberhardt2021vina12}.} & Yes \\[3pt]
\href{https://github.com/mwojcikowski/smina/blob/2a4feb4afdc9c9fe289b54cd7e651aa583ffaf15/src/lib/builtinscoring.cpp}{\texttt{vinardo\_smina}} & \scoredesc{The \textit{smina} variant of Vinardo changes atom typing and the way rotatable bonds are counted~\cite{quiroga2016vinardo,koes2013smina}.} & Yes \\[3pt]
\href{https://github.com/cyangNYU/Lin_F9_test}{\texttt{lin\_f9}} & \scoredesc{Lin\_F9 accounts for longer-range contacts and metal coordination~\cite{yang2021linf9}.} & Yes \\[3pt]
\midrule
\href{https://github.com/ccsb-scripps/AutoDock4}{\texttt{ad4}} & \scoredesc{AutoDock4 uses precomputed AutoGrid maps for atom-specific interactions, electrostatics and desolvation~\cite{morris2009autodock4,eberhardt2021vina12}.} & Yes \\[3pt]
\href{https://github.com/mwojcikowski/smina/blob/2a4feb4afdc9c9fe289b54cd7e651aa583ffaf15/src/lib/builtinscoring.cpp}{\texttt{dkoes\_scoring}} & \scoredesc{The \textit{smina} preset combines van der Waals and hydrogen-bond interactions with charge-dependent solvation and a torsional penalty~\cite{koes2013smina}.} & Yes \\[3pt]
\href{https://github.com/mwojcikowski/smina/blob/2a4feb4afdc9c9fe289b54cd7e651aa583ffaf15/src/lib/builtinscoring.cpp}{\texttt{dkoes\_fast}} & \scoredesc{A simplified \textit{smina} preset omits the solvation term and reweights the remaining contributions~\cite{koes2013smina}.} & Yes \\[3pt]
\midrule
\href{https://github.com/sirimullalab/vinaXB}{\texttt{vina\_xb}} & \scoredesc{VinaXB models directional halogen bonds involving Cl, Br or I~\cite{koebel2016vinaxb}.} & No \\[3pt]
\href{https://github.com/ssirimulla/vinaSH}{\texttt{vinaSH}} & \scoredesc{VinaSH models directional contacts between sulfur and oxygen or nitrogen~\cite{koebel2016vinash}.} & No \\[3pt]
\href{https://github.com/CinarogluLab/VinaVerse}{\texttt{vina\_xbsh}} & \scoredesc{\shoal\ combines the halogen and sulfur terms in a single Vina score~\cite{koebel2016vinaxb,koebel2016vinash}.} & No \\[3pt]
\midrule
\href{https://github.com/GLYCAM-Web/vina_carb}{\texttt{vina\_carb}} & \scoredesc{Vina-Carb accounts for preferred torsion angles at glycosidic linkages~\cite{nivedha2016vinacarb}.} & Yes \\[3pt]
\href{https://github.com/EricBoittier/GlycoTorch-Vina}{\texttt{glycotorch}} & \scoredesc{GlycoTorch Vina models glycosaminoglycan torsion angles~\cite{boittier2020glycotorch}.} & Yes \\[3pt]
\bottomrule
\end{tabular}
\par\smallskip
\begin{minipage}{\linewidth}
\footnotesize\raggedright
The \href{https://github.com/mwojcikowski/smina/blob/2a4feb4afdc9c9fe289b54cd7e651aa583ffaf15/src/lib/builtinscoring.cpp}{\textit{smina} presets} follow the published software definitions. For recognized glycosidic linkages, the carbohydrate models include torsional energies in pose selection and ranking while using Vina gradients for local refinement.
Streamed searches require default Vina weights, a rigid
receptor and one output pose per ligand. In standard, non-streamed
searches, \texttt{--vina-weights} sets the two Gaussian, repulsion,
hydrophobic and hydrogen-bond weights. The \texttt{--maps} option
supplies precomputed AutoGrid maps for AutoDock4. After docking, a separately installed copy of
\href{https://github.com/gnina/gnina}{GNINA}~\cite{mcnutt2021gnina}
can rerank the retained poses by CNNscore (\texttt{--gnina-rescore}).
Users can select a model with \texttt{--gnina-model} and supply receptor
coordinates with \texttt{--gnina-receptor} when docking with maps.
\end{minipage}
\end{table}

\FloatBarrier

\section{Exploratory search allocation}
\label{app:allocation}

We tested whether recent improvements in docking score help
predict which ligands benefit from further search. On each
of the three DUD-E subsets, both policies screened all ligands
at 256 starts and 60 steps, then advanced 15\% to 2,048 starts
and 120 steps. The score-only policy advanced ligands in order
of first-pass affinity. The progress-aware policy filled half
of the shortlist in the same way. For the remaining places,
we adjusted each ligand's affinity by subtracting a bonus for
late improvement. We calculated the median improvement after
step 40 among the eight leading poses in the final grid round,
multiplied it by three to extrapolate from 20 to 60 steps
and capped the bonus at 1.5~kcal~mol$^{-1}$. Both passes used
the same receptor grids. For each shortlisted ligand, we
retained the lower-scoring pose from the two passes.

\begin{table}[!htbp]
\centering
\caption{\textbf{Late score improvement and search allocation.}
(a) Each pair gives standard and progress-aware staging. Recovery is
top-1 within 2~\AA. We report median docking times with receptor grids
already loaded for 852 CASF-2016 and 252 Astex trials per setting. (b) Both shortlist policies advance 15\% of ligands
to the deeper search. Wall time is the median of two fresh runs.}
\label{tab:search-allocation}
\small
\setlength{\tabcolsep}{7pt}
\begin{tabular}{@{}rrrrrr@{}}
\multicolumn{6}{@{}l}{\textbf{(a) Pose recovery and docking time with receptor grids already loaded}} \\
\addlinespace[3pt]
\toprule
 & & \multicolumn{2}{c}{CASF-2016} & \multicolumn{2}{c}{Astex Diverse Set} \\
\cmidrule(lr){3-4}\cmidrule(lr){5-6}
Starts & Steps & Recovery (\%) & Time (ms) & Recovery (\%) & Time (ms) \\
\midrule
\AllocationRedockingRows
\bottomrule
\end{tabular}

\vspace{0.8em}
\begin{tabular}{@{}lrrrrrrrr@{}}
\multicolumn{9}{@{}l}{\textbf{(b) Early enrichment and end-to-end time by screening policy}} \\
\addlinespace[3pt]
\toprule
 & \multicolumn{2}{c}{Shallow search} & \multicolumn{2}{c}{Deep search}
 & \multicolumn{2}{c}{Score-only shortlist} & \multicolumn{2}{c}{Progress-aware shortlist} \\
\cmidrule(lr){2-3}\cmidrule(lr){4-5}\cmidrule(lr){6-7}\cmidrule(lr){8-9}
Target & EF$_{1\%}$ & Time (s) & EF$_{1\%}$ & Time (s)
       & EF$_{1\%}$ & Time (s) & EF$_{1\%}$ & Time (s) \\
\midrule
\AllocationScreeningRows
\bottomrule
\end{tabular}
\end{table}

\FloatBarrier
\Needspace{.38\textheight}
\section{Concurrent Uni-Dock processes}
\label{app:unidock-concurrency}

We first screened 1,024 ligands against 2BM2 with one, two,
three, four or six Uni-Dock fast processes on a single GPU.
We then compared one process with the two fastest concurrent
configurations on 2,048 ligands drawn from the ZINC library
in Fig.~\ref{fig:frontier}. Each process received a disjoint
subset. We increased the number of ligands per invocation
where device memory allowed, using separate VMs of the same
type for the larger T4 tests. All runs used Uni-Dock~1.2.0,
exhaustiveness 128, at most 20 search steps, Vina scoring,
seed 42 and one output pose per ligand.

On all three GPUs, a single process achieved the highest
throughput among configurations that returned a pose for every
ligand. Two processes ranked second
(Table~\ref{tab:unidock-concurrency}). We excluded one three-process
configuration that returned 2,047 of 2,048 poses on each GPU.

\begin{table}[!htbp]
\centering
\caption{\textbf{Throughput of one and two Uni-Dock fast processes on a single GPU.}
Each run screened the same 2,048 ligands against 2BM2. For two
processes, we report the highest-throughput configuration on each
device and its maximum ligand count per invocation. The single
process received all 2,048 ligands in one invocation. Utilization and peak VRAM give the mean GPU activity
and maximum device memory use sampled during each run.}
\label{tab:unidock-concurrency}
\small
\begin{tabular*}{\linewidth}{@{\extracolsep{\fill}}lrrrrrrr@{}}
\toprule
 & \shortstack{Two-process\\ligand cap} &
 \multicolumn{2}{c}{Throughput (ligands~s$^{-1}$)} &
 \multicolumn{2}{c}{GPU utilization (\%)} &
 \multicolumn{2}{c}{Peak VRAM (MiB)} \\
\cmidrule(lr){3-4}\cmidrule(lr){5-6}\cmidrule(l){7-8}
GPU & & One & Two & One & Two & One & Two \\
\midrule
T4 & 710 & 14.83 & 14.63 & 81.3 & 90.7 & 9,023 & 13,643 \\
L4 & 512 & 38.39 & 36.62 & 53.3 & 73.9 & 13,616 & 9,958 \\
A100 & 512 & 38.72 & 30.94 & 45.8 & 77.3 & 19,654 & 10,423 \\
\bottomrule
\end{tabular*}
\end{table}

\FloatBarrier
\clearpage
\section{Screening 18.4 million ligand states on the H100 and RTX PRO 6000}
\label{app:h100-shoal-unidock}

We screened the same 18,380,157 prepared Enamine REAL ligand states
against KRAS G12D (PDB~7RPZ) with \shoal\ and Uni-Dock fast.
On each GPU model, \shoal\ ran on one device using the high-throughput
CUDA pipeline with 512 starts, 60 steps, eight concurrent streams
and batches of 64 ligands. Timings included ligand input and pose
output. To compare runs with different numbers of GPUs, we summed
the time each device spent docking and divided the number of poses
returned by the total active GPU time in seconds.

On the H100, Uni-Dock fast used 92.64~GPU-hours and \shoal\ used
1.03~GPU-hours. Dividing the Uni-Dock total by eight gives a
projected wall time of 11.58~h under ideal linear scaling, or
$11.2\times$ the time measured for \shoal\ on one H100. On the
RTX PRO~6000, Uni-Dock fast used 89.82~GPU-hours across eight
devices. The measured wall time was 11.47~h, $12.0\times$ the
0.96~h required by \shoal\ on one device. Per active GPU,
\shoal\ processed 4,943 ligand states per second on the H100
and 5,342 on the RTX PRO~6000, compared with 55.12 and 56.85
for Uni-Dock fast (Fig.~\ref{fig:benchmark-h100}).

\par\vskip14pt
\noindent\begin{minipage}{\textwidth}
\makeatletter\def\@captype{figure}\makeatother
\centering
\includegraphics[width=\textwidth]{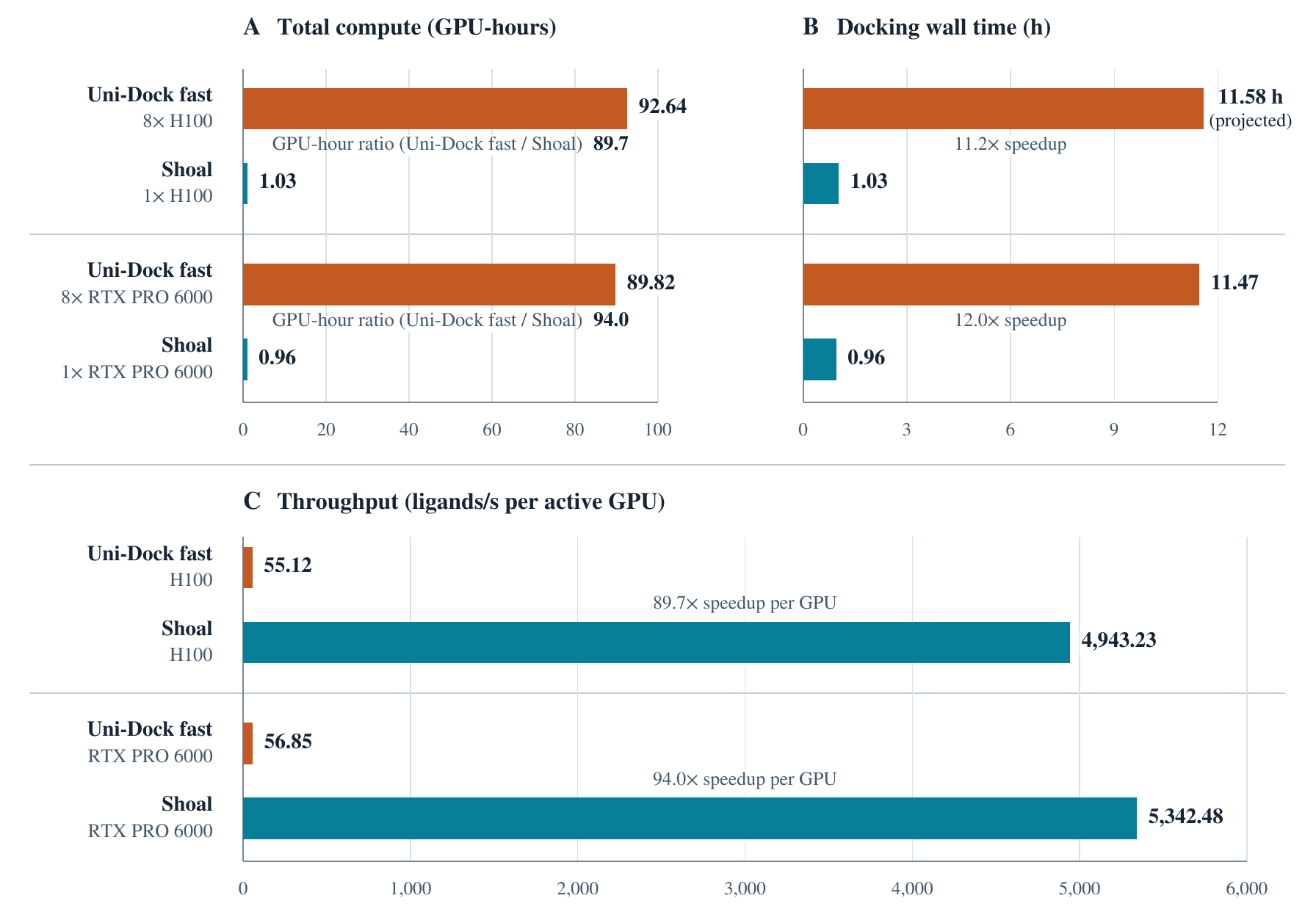}
\shoalfigurestyle
\caption{\textbf{\shoal\ and Uni-Dock fast on the 18.4-million-state KRAS G12D screen.}
\textbf{a}, Total docking time summed across active GPUs. Ratios use
unrounded GPU-hours.
\textbf{b}, Elapsed time for \shoal\ on one GPU and Uni-Dock fast on
eight GPUs. The eight-H100 time for Uni-Dock fast is projected from
the recorded GPU-hours assuming linear scaling. The other three
wall times were measured.
\textbf{c}, Throughput per active GPU. \shoal\ returned
$89.7\times$ as many poses per GPU-second as Uni-Dock fast on the
H100 and $94.0\times$ as many on the RTX PRO~6000.}
\label{fig:benchmark-h100}
\end{minipage}\par
\vskip12pt

\clearpage
\section{Optimizing poses as receptor flexibility increases}
\label{sec:flex-results}

In flexible docking, selected side chains move during the search, allowing
the binding site to adapt to the ligand~\cite{lexa2012flexibility}.
Every movable bond adds another angle to the search, and the
possible combinations of ligand poses and receptor conformations grow
quickly~\cite{ravindranath2015autodockfr,wong2021gwovina}.
VirtualFlow incorporated GWOVina for flexible docking on distributed
CPU clusters~\cite{gorgulla2020virtualflowflex}. The choice of movable
residues can affect both pose recovery~\cite{armen2009flex} and, in
VEGFR-2, agreement between predicted scores and measured
inhibition~\cite{abreu2012flex}.
\shoal\ scores and refines the ligand and its surrounding side
chains together on the GPU. AutoDock-GPU and DSDPFlex also support
GPU-based flexible docking~\cite{autodockgpu2021flexres,dong2024dsdpflex}.
Uni-Dock~1.2.0, which we used for rigid-receptor screening, supports
up to one flexible receptor torsion in GPU mode~\cite{unidock120release}.
To examine larger sets of movable residues, we compared \shoal\ on
an RTX~4090 with QuickVina~2.1 on the CPU using two kinases,
Abl1 and CDK2.

\par\medskip\noindent\begin{minipage}{\textwidth}
\makeatletter\def\@captype{figure}\makeatother
\centering
\includegraphics[width=0.99\textwidth]{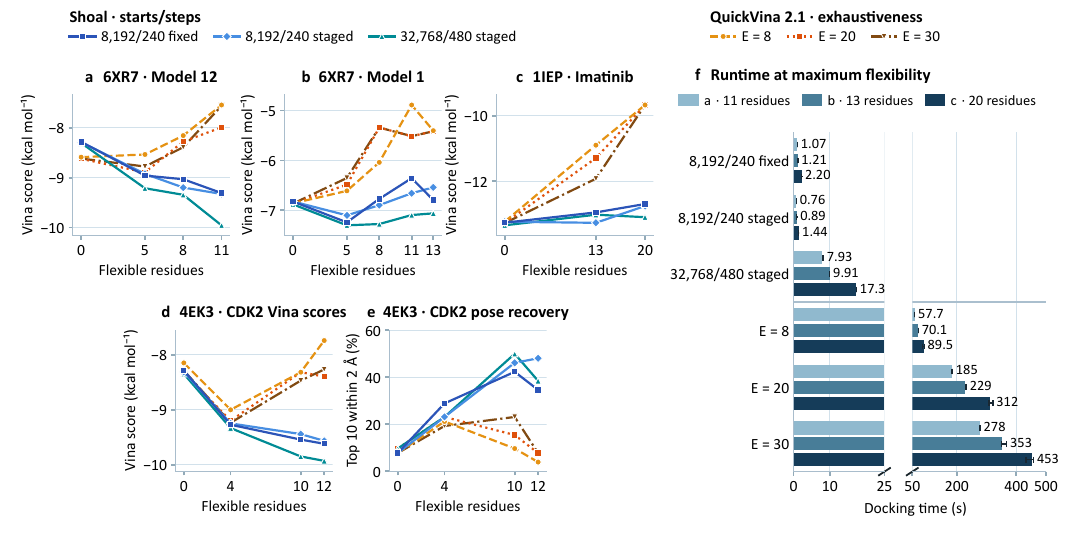}
\shoalfigurestyle
\caption{\textbf{Docking with increasing receptor flexibility in
Abl1 and CDK2.} \textbf{a--c}, Median Vina score of the top-ranked pose
across five seeds per Abl1 case. Both engines' poses were rescored
with the same Vina implementation. Lower scores are more favorable.
Panels \textbf{a} and \textbf{b} use the same flexible test ligand.
Panel \textbf{c} shows imatinib redocking. The largest residue
sets in \textbf{a--c} add 32, 40 and 46 side-chain torsions, respectively.
\textbf{d}, Median Vina score of the top-ranked poses for 52 ligands
docked into ligand-free CDK2 (4EK3) with one seed per condition.
\textbf{e}, Percentage of these ligands
with at least one of the ten highest-ranked poses within 2~\AA\
of the experimental pose by symmetry-corrected heavy-atom RMSD.
\textbf{f}, Median docking time across five seeds for the largest set of
movable residues in each Abl1 system (\textbf{a--c}). Whiskers span
the interquartile range. \shoal~v1.4.0 ran on one RTX~4090
and QuickVina~2.1 used one CPU thread per job. Labels give
starts and steps for \shoal\ and exhaustiveness $E$ for
QuickVina. \hyperref[sec:methods-flex]{Appendix~\ref*{sec:experiments}}
describes the CUDA session and CPU process timings, search
settings and test ligand.}
\label{fig:flexible-receptor}
\end{minipage}\par\medskip

We used two complementary tests in Abl1 to distinguish score
optimization from recovery of a known binding geometry.
For the first, we docked a test ligand with ten active torsions
into two human Abl1 preparations that most closely match
models 12 and 1 of the 6XR7 NMR ensemble~\cite{xie2020ablstates}.
These preparations probe different regions of the protein.
After superposition, the box centers were 18.9~\AA\ apart and
the selected residues did not overlap. The ligand served solely
as a test of search performance. For the second test, we
redocked imatinib into its crystal structure with mouse Abl1
(1IEP)~\cite{nagar2002abl}. The largest sets of movable residues
comprised 11, 13 and 20 side chains, respectively. We rescored
the top poses from both engines with the same Vina implementation
(\hyperref[sec:methods-flex]{Appendix~\ref*{sec:experiments}}).

\Needspace{14\baselineskip}
In all three Abl1 tests, QuickVina at exhaustiveness~30
returned a less favorable median score at maximum flexibility
than with a rigid receptor (Fig.~\ref{fig:flexible-receptor}a--c).
At maximum flexibility, \shoal\ with 8,192 starts and 240 fixed
steps returned a lower Vina score than QuickVina in all 15 paired runs.
The median paired difference (QuickVina minus \shoal) was
$1.89$~kcal~mol$^{-1}$. For imatinib, the median paired change in
\shoal's score from a rigid receptor to 20 movable residues was
$0.58$~kcal~mol$^{-1}$. With a rigid receptor, the top-ranked imatinib
pose was within 2~\AA\ of the crystal pose in all five runs for
both engines. With 13 movable residues, \shoal\ met this criterion
in two of five runs and QuickVina in none. With 20 movable
residues, neither engine met the criterion.
Across the three systems at maximum flexibility, median docking times
ranged from 1.07 to 2.20~s for \shoal\ and from 278 to 453~s
for QuickVina (Fig.~\ref{fig:flexible-receptor}f).

At maximum flexibility, the staged search with 32,768 starts and 480 steps
yielded a lower Vina score than the fixed 8,192-start search
in eight of nine held-out Abl1 comparisons. Across all residue
counts and seeds, increasing the budget further to 65,536 starts
and 512 steps took a median of 2.5 times as long and improved
the score in 30 of 60 paired trials. At this largest budget,
\shoal's top-ranked imatinib pose was within 2~\AA\ of the
crystal pose in 5/5 trials with a rigid receptor, 1/5 with
13 movable residues and 2/5 with 20.

To examine the relationship between scores and pose recovery
across a larger set of ligands, we docked 52 compounds from the AutoDockFR
benchmark~\cite{ravindranath2015autodockfr} into ligand-free CDK2
(PDB 4EK3)~\cite{pdb4ek3}, allowing 0, 4, 10, or 12 residues
to move. The twelve-residue setting introduced 27 side-chain
torsions. With 32,768 starts, \shoal's median Vina score
changed from $-8.34$~kcal~mol$^{-1}$ with the receptor fixed to
$-9.93$~kcal~mol$^{-1}$ with twelve movable residues
(Fig.~\ref{fig:flexible-receptor}d). From ten to twelve movable
residues, the median score fell by 0.08~kcal~mol$^{-1}$. At these two
settings, \shoal\ recovered a near-native pose among the top ten
for 26 and 20 of 52 ligands, respectively
(Fig.~\ref{fig:flexible-receptor}e). QuickVina at exhaustiveness~30
did so for 12 and 4 ligands and achieved its most favorable
median score with 4 movable residues. With twelve movable residues,
\shoal\ ranked a near-native pose first for 5 of 52 ligands
and QuickVina did so for 0 of 52.

Thus, allowing two additional side chains to move in CDK2
improved the median score but reduced top-ten recovery.
These results illustrate why the choice of flexible residues
should be evaluated against experimental poses as well as
docking scores.

\FloatBarrier

\clearpage
\section{Screening speed, coverage and ranking across docking engines}
\label{sec:pydock}

We evaluated ranking and pose coverage on separate ligand
sets for six targets. For each DUD-E target~\cite{mysinger2012dude},
we sampled 20 actives and 80 decoys independently of docking
scores. We also screened the same 1,000 ZINC compounds against
each receptor. All 14 protocols used the same receptor heavy-atom
coordinates and ligand-defined sites. For each compound we kept
the lowest native score across conformer records. DOCK~6 used
the Vina box centers and 0.5~\AA\ grid spacing for both
anchor-and-grow (A\&G) and hierarchical (hier.) screening.

Ten protocols used the workstation settings in
Table~\ref{tab:pricing-history}(A,B). The other four GPU programs
ran on L4s with the settings in Fig.~\ref{fig:frontier}.
\shoal\ used 512 starts and 60 steps. Figure~\ref{fig:billion}
uses L4 timings for all GPU energy estimates, so it covers
13 protocols. Vina-GPU~2.2 was timed only on the workstation.
For \shoal, Uni-Dock fast and QuickVina2-GPU,
Fig.~\ref{fig:billion}b pairs workstation ranking measurements
with L4 throughput.

\begin{figure}[!htb]
\centering
\includegraphics[width=\linewidth]{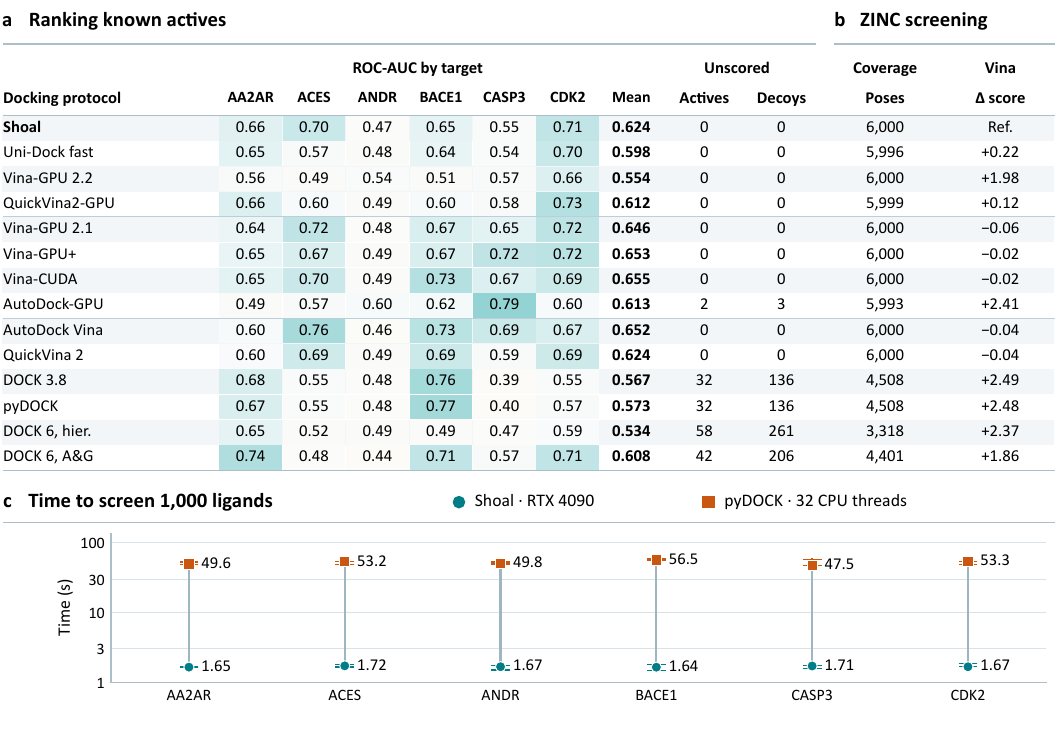}
\shoalfigurestyle
\caption{\textbf{Active ranking, pose coverage and runtime on six targets.}
\textbf{a}, ROC-AUC compares all 1,600 active--decoy pairs per target using native scores.
Unscored compounds tie for last place. Teal and orange indicate values above and below chance (0.5). The mean weights targets equally.
Unscored counts are out of 120 actives and 480 decoys.
\textbf{b}, Pose counts are out of 6,000 ZINC ligand--target pairs.
$\Delta$ score is the median across targets of the median paired Vina score difference
(engine minus \shoal, kcal~mol$^{-1}$). Positive values favor \shoal.
\textbf{c}, Median and range of three wall times per target for 1,000 ZINC ligands
with pyDOCK on 32 CPU threads and \shoal\ on one RTX~4090 (log scale).}
\label{fig:pydock}
\end{figure}
\FloatBarrier

ROC-AUC counts the fraction of active--decoy pairs in which
the active ranks higher, with half credit for a tie. Compounds
without scores shared the lowest rank, including two ANDR
actives that failed DB2 preparation. This treatment matters
when coverage is low. On ACES, for example, pyDOCK scored
four actives and nine decoys. Its ROC-AUC was 0.750 on those
13 compounds and 0.549 on all 100. Across the six targets,
the corresponding means were 0.600 and 0.573
(Table~\ref{tab:screen-coverage}).

\clearpage
For the ZINC timing comparison in Fig.~\ref{fig:pydock}c,
\shoal\ used eight CUDA streams
with a batch cap of 64. We ran pyDOCK on an Intel Core
i9-13900K with one Numba worker per target or 32 workers
assigned to one target at a time. With one worker per target, the targets ran concurrently
on separate performance cores.
Median times per 1,000 ligands ranged from 290.3 to 444.3~s
with one worker and from 47.5 to 56.5~s with 32 workers,
a 5.4--7.9-fold speedup. Both schedules gave the same scores
and pose coverage. \shoal\ screened the same ligands in
1.64--1.72~s on one RTX~4090.

We rescored the top poses with Vina~1.2.7~\cite{eberhardt2021vina12}, keeping coordinates fixed
and restoring the original ligand atom types and torsion tree. Each comparison uses the inputs
for which the two poses could be matched to the same ligand and rescored. QuickVina2-GPU returned no pose for one ACES ligand,
leaving 5,999 of 6,000 pairs for rescoring. On all six targets,
the median paired difference favored \shoal\ over Uni-Dock fast by 0.13--0.29~kcal~mol$^{-1}$.
AutoDock Vina, QuickVina~2 and Vina-GPU~2.1 each scored slightly better than \shoal,
by at most 0.10~kcal~mol$^{-1}$ on this measure (Fig.~\ref{fig:pydock}b). Because \shoal\
optimizes the Vina score, a lower score alone cannot establish that the
predicted pose is more accurate. Lower scores also did not consistently
predict better ranking of active compounds. \shoal\ obtained lower Vina
scores than pyDOCK for 4,502 of 4,508 paired ZINC inputs, yet each engine
achieved the higher ROC-AUC on three of the six DUD-E targets.
The target-specific median differences ranged from 1.84 to 4.26~kcal~mol$^{-1}$ and narrowed
to 0.71--2.33~kcal~mol$^{-1}$ after local Vina refinement of both poses for up to 60 steps.

\begin{table}[!htb]
\centering
\caption{\textbf{Effect of missing scores on active ranking and the scope of pose comparisons.}
The primary ROC-AUC uses all 100 DUD-E compounds per target. The sensitivity analysis
uses only scored compounds, so the evaluated set varies by protocol.
The top-ten column gives the mean number of actives among ten selections, with fractional
credit for ties across the cutoff. Random selection would recover two actives on average.
The ZINC columns count pose pairs successfully rescored with Vina and give the range of
the six target-specific median differences from \shoal\ in kcal~mol$^{-1}$ (Fig.~\ref{fig:pydock}b).}
\label{tab:screen-coverage}
\small

\setlength{\tabcolsep}{2pt}
\renewcommand{\arraystretch}{1.1}
\begin{tabular*}{\linewidth}{@{\extracolsep{\fill}}lrrrrrr@{}}
\toprule
& \multicolumn{4}{c}{DUD-E} & \multicolumn{2}{c}{ZINC} \\
\cmidrule(lr){2-5}\cmidrule(l){6-7}
Protocol & Scored & All & Scored only & Actives & Pairs & Median $\Delta$ score\\
 & (of 600) & ROC-AUC & ROC-AUC & in top 10 & (of 6,000) & range (kcal~mol$^{-1}$)\\
\midrule
\shoal & 600 & 0.624 & 0.624 & 3.67 & 6,000 & Reference \\
Uni-Dock fast & 600 & 0.598 & 0.598 & 3.33 & 5,996 & $+0.13$ to $+0.29$ \\
Vina-GPU 2.2 & 600 & 0.554 & 0.554 & 2.39 & 6,000 & $+1.47$ to $+2.44$ \\
QuickVina2-GPU & 600 & 0.612 & 0.612 & 3.14 & 5,999 & $+0.03$ to $+0.33$ \\
Vina-GPU 2.1 & 600 & 0.646 & 0.646 & 3.28 & 6,000 & $-0.09$ to $-0.04$ \\
Vina-GPU+ & 600 & 0.653 & 0.653 & 3.17 & 6,000 & $-0.04$ to $+0.03$ \\
Vina-CUDA & 600 & 0.655 & 0.655 & 3.73 & 6,000 & $-0.04$ to $0.00$ \\
AutoDock-GPU & 595 & 0.613 & 0.622 & 4.17 & 5,993 & $+1.27$ to $+2.82$ \\
AutoDock Vina & 600 & 0.652 & 0.652 & 3.50 & 6,000 & $-0.10$ to $-0.01$ \\
QuickVina 2 & 600 & 0.624 & 0.624 & 3.58 & 6,000 & $-0.07$ to $-0.02$ \\
DOCK 3.8 & 432 & 0.567 & 0.588 & 3.33 & 4,508 & $+1.92$ to $+4.32$ \\
pyDOCK & 432 & 0.573 & 0.600 & 3.17 & 4,508 & $+1.84$ to $+4.26$ \\
DOCK 6, hier. & 281 & 0.534 & 0.478 & 2.86 & 3,318 & $+1.17$ to $+4.10$ \\
DOCK 6, A\&G & 352 & 0.608 & 0.612 & 3.00 & 4,401 & $+1.46$ to $+2.35$ \\
\bottomrule
\end{tabular*}
\end{table}
\FloatBarrier

To place a ligand, pyDOCK matched four points on its rigid core to
four points in the pocket~\cite{coleman2013sampling,bender2021practical,mawaldi2026pydock}. Five ligands had only two matching points and failed on all six targets (30 pairs). For the other 1,462 pairs without a pose, pyDOCK recorded
steric rejection (\texttt{bump}). Neither outcome establishes inactivity.
To examine the effect of search effort on coverage, we retested
20 randomly selected failures from each of ACES and ANDR.
Raising the target number of starting placements per conformer record
(\texttt{match\_goal}) from the pyDOCK default of 1,000 to 2,500, 5,000 or 10,000 recovered 4, 6 or 8 of
40 poses, respectively. Doubling both steric cutoffs from 10 to 20 recovered
5 poses at 1,000 and 10 at 2,500. Raising both to 100 at the default search effort
yielded 24 scores and 21 poses. Changing only the output score limit recovered no poses. Figure~\ref{fig:pydock} reports the default pyDOCK settings.

\end{document}